\documentclass[aps,prl,reprint,amsmath,amssymb,longbibliography,nofootinbib,floatfix]{revtex4-2}

\usepackage{amsthm}
\usepackage{mathtools}
\usepackage{graphicx}
\usepackage{xcolor}
\definecolor{DarkRed}{RGB}{139,0,0}

\usepackage[colorlinks=true,linkcolor=blue,citecolor=blue,urlcolor=blue]{hyperref}
\usepackage{orcidlink}

\newtheorem{theorem}{Theorem}
\newtheorem{lemma}[theorem]{Lemma}
\newtheorem{remark}{Remark}[theorem]
\newtheorem{corollary}{Corollary}[theorem]

\newcommand{\sectionprl}[1]{\par\textit{#1.---}}
\newcounter{endmatterapp}
\renewcommand{\theendmatterapp}{\Alph{endmatterapp}}

\begin{document}

\title{Dipole Constraints on Dynamical Locality in Stark Fermion Chains}

\author{Cheng Shang\,\orcidlink{0000-0001-8393-2329}$^{1,\S}$}
\email[Contact author: ]{cheng.shang@riken.jp}

\author{Donghoon Kim\,\orcidlink{0009-0002-8358-5253}$^{1,\S}$}
\email[Contact author: ]{donghoon.kim@riken.jp}

\author{Tomotaka Kuwahara\,\orcidlink{0000-0002-1612-3940}$^{1,2}$}
\email[Contact author: ]{tomotaka.kuwahara@riken.jp}

\affiliation{$^{1}$Analytical Quantum Complexity RIKEN Hakubi Research Team, RIKEN Center for Quantum Computing (RQC), Wako, Saitama 351-0198, Japan}

\affiliation{$^{2}$RIKEN Pioneering Research Institute (PRI), Wako, Saitama 351-0198, Japan}

\begin{abstract}

A static linear potential can suppress particle transport, yet particle confinement alone does not imply information localization. In this Letter, we establish rigorous dynamical bounds for spinless-fermion Stark chains by distinguishing dipole-changing from dipole-preserving processes. We first prove that, in a monotone power-law potential, every single-particle eigenstate has exponentially decaying spatial tails outside its resonant region. For finitely many interacting fermions on a half-line, we then establish one-sided confinement at all times for states initially supported in a finite region. In the standard nearest-neighbor Stark chain with density–density interactions, we further establish a doubly projected logarithmic commutator bound for initially well-separated particles at fixed particle number, valid below the initial separation scale. By contrast, in a model with local pair hopping that conserves the total dipole, we prove an algebraic commutator lower bound at times proportional to distance, ruling out Lieb--Robinson-type bounds with a logarithmic light cone even at arbitrarily strong fields.
Our results rigorously demonstrate that particle confinement can coexist with information propagation under dipole constraints.
Whether information remains localized also depends on the detailed structure of the couplings that permit local particle rearrangements.

\end{abstract}

\maketitle

\begingroup
\renewcommand{\thefootnote}{\(\S\)}
\footnotetext{C. S. and D. K. contributed equally to this work.}
\endgroup

\sectionprl{Introduction}
Localization is an important phenomenon in condensed-matter and statistical physics, characterized at the single-particle level by eigenstates whose amplitudes decay away from a localization center~\cite{Anderson1958}.
It provides a microscopic mechanism for macroscopic insulating behavior and plays a central role in metal--insulator transitions~\cite{AbrahamsAndersonLicciardelloRamakrishnan1979}.
In interacting systems, localization also raises fundamental questions about ergodicity and thermalization~\cite{NandkishoreHuse2015}. 
Beyond characterizing its signatures, a central task is to identify the physical mechanisms underlying localization and determine which dynamical processes they constrain.

Anderson localization demonstrates that disorder can localize noninteracting particles~\cite{Anderson1958}.
Whether this localization survives interactions is a central question in many-body localization (MBL)~\cite{GornyiMirlinPolyakov2005,BaskoAleinerAltshuler2006}.
This question also arises in disorder-free systems, where a uniform
static electric field induces Wannier--Stark localization in a noninteracting tight-binding chain~\cite{Wannier1962}.
Its extension to interacting clean systems has motivated proposals of Stark MBL, supported by numerical studies of transport and spectral statistics, together with semiclassical estimates of entanglement growth~\cite{SchulzHooleyMoessnerPollmann2019,
vanNieuwenburgBaumRefael2019}.
Experiments in trapped-ion simulators and tilted Fermi--Hubbard chains have observed inhibited relaxation and long-lived memory of initial conditions~\cite{MorongEtAl2021,SchergEtAl2021}. Complementary symmetry-based arguments have also shown the absence of Stark MBL in the infinite-time limit for a class of finite interacting tilted chains~\cite{KlossHalimehLazaridesBarLev2023}.
Recent analytical results include bounds on changes in the expectation value of the total dipole moment~\cite{NandyEtAl2024} and rigorous spectral localization at fixed finite particle number for bounded pair potentials that decay with separation~\cite{DeRoeckHannaniLeroseVandenbosch2026}. Yet these global and spectral constraints alone do not provide a rigorous understanding of dynamical locality: they yield neither explicit, time-uniform exponential bounds on particle leakage nor local commutator bounds on information propagation.

Quantitative bounds on particle transport and information propagation capture distinct aspects of dynamical locality~\cite{FriesdorfEtAl2015}. Lieb--Robinson (LR) bounds serve as a powerful tool for characterizing dynamical locality in quantum many-body systems~\cite{LiebRobinson1972,NachtergaeleSims2006}.
In disordered chains reducible to free fermions, single-particle dynamical localization yields zero-velocity LR bounds after disorder averaging~\cite{HamzaSimsStolz2012}. For interacting disordered systems, suitable exponential-locality assumptions on local integrals of motion provide a sufficient condition for disorder-averaged LR bounds with logarithmic light cones~\cite{KimChandranAbanin2014}.
Recent rigorous advances have also established logarithmic propagation bounds for the interacting random XXZ chain in fixed low-energy windows~\cite{ElgartKlein2026} and multiparticle Anderson models with sparse interactions~\cite{TonioloBose2025}.
Local nonresonance conditions have also been exploited to obtain nonperturbatively small LR velocities~\cite{McDonoughLemmLucas2025}.

However, these routes to slow propagation do not directly carry over to interacting Stark chains. The technical difficulty is that standard LR estimates are insensitive to field-induced oscillations. Although the operator norms of the on-site Stark terms are not uniformly bounded in position, an on-site gauge transformation removes the linear potential and transfers the field dependence to time-dependent phases in the intersite
couplings~\cite{ZislingKennesBarLev2022,NachtergaeleSimsYoung2019}. This transformation preserves the spatial support and operator norm of each coupling term, so a direct application of standard LR estimates yields a field-independent linear light cone that does not capture field-induced suppression of propagation. Physically, the obstacle is more fundamental: a strong Stark field alone does not detune all collective motion and is therefore insufficient to guarantee local nonresonance. Since the field couples to the total dipole, compensating particle displacements allow nontrivial dynamics at fixed
Stark energy~\cite{MoudgalyaEtAl2021}, as shown by OTOCs in quantum circuits~\cite{FeldmeierKnap2021}.

In this Letter, we establish rigorous bounds on particle and information propagation to characterize dynamical locality in interacting Stark chains of spinless fermions.
We rigorously demonstrate a mechanism that separates particle confinement from information localization. A Stark field can suppress dipole-changing motion, yet local rearrangements can redistribute particles without changing the total dipole. All occupation patterns with a given total dipole are degenerate with respect to the Stark term. In Theorem~\ref{thm:no_go}, we demonstrate that such rearrangements can carry information in a pair-hopping chain. Within an invariant subspace with one particle per dimer, neighboring dimers exchange their polarizations without transferring particles between them.

\sectionprl{Setup}
We first consider a spinless fermion chain on a finite interval $\Lambda\subset\mathbb{Z}$ with open boundary conditions.
Let $c_x$ denote the fermion annihilation operator at site $x$ and $n_x=c_x^\dagger c_x$ the local occupation operator.
We set $\hbar=1$ and the lattice spacing to unity. The Hamiltonian takes the form
\begin{equation}
H_\Lambda=\sum_{x\in\Lambda}W_x n_x+K_\Lambda,
\label{eq:general_H}
\end{equation}
where $W_x\in\mathbb R$ is the on-site potential and $K_\Lambda$ contains finite-range hopping and interaction terms that conserve particle number.
For the linear potential $W_x=Fx$, with Stark gradient $F>0$, the potential term is $FD_\Lambda$, where $D_\Lambda=\sum_{x\in\Lambda}x n_x$ is the total dipole, i.e., the occupation-weighted sum of site positions. See the Supplemental Material (SM)~\cite{SM} for further details.

\begin{figure}[t]
  \centering
  \includegraphics[width=\columnwidth]{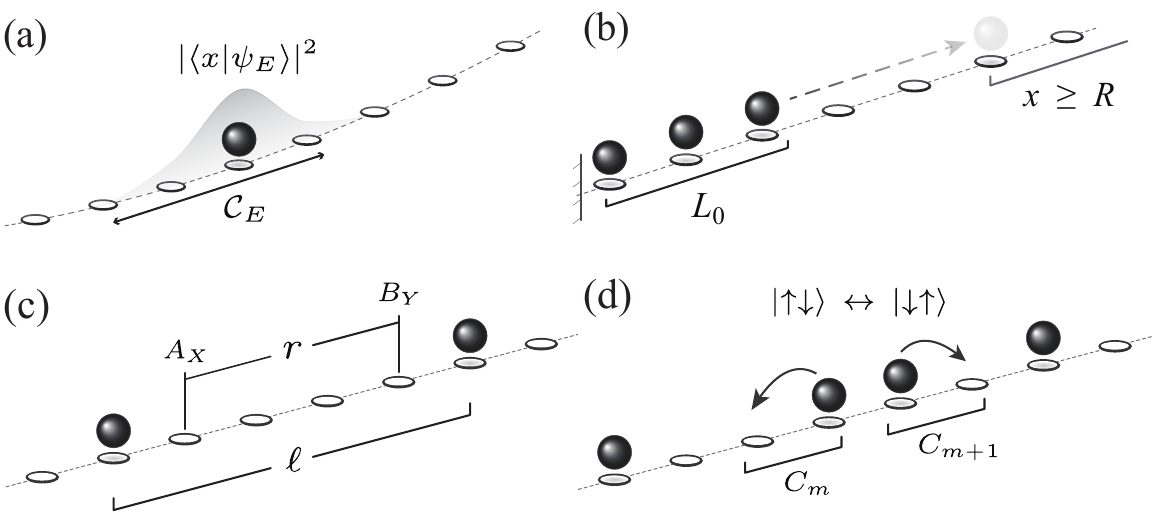}
\caption{How dipole constraints shape dynamical locality in Stark chains: from single-particle localization to a \textit{many-body mechanism} separating particle confinement from information localization.
(a) In a monotone potential, the eigenstate probability distribution $\lvert\langle x|\psi_E\rangle\rvert^2$ (shaded) has exponentially decaying tails outside the resonant interval $\mathcal C_E$ (Lemma~\ref{lem:generalized_WS}).
(b) For finitely many interacting particles initially in $0\le x<L_0$ on the half-line, the probability of finding a particle in the region $x\ge R$ (dashed arrow and faded sphere) remains exponentially small in $R$ at all times (Theorem~\ref{thm:particle_confinement}).~(c) At fixed particle number, the doubly projected commutator of the time-evolved observable $A_X$ with $B_Y$ obeys a logarithmic LR-type bound over a range of probe separations $r$ limited by the initial particle spacing $\ell$ (Theorem~\ref{thm:low_density_stability} and Corollary~\ref{cor:projected_logarithmic_locality}).
(d) Pair hopping exchanges the polarizations of neighboring singly occupied dimers $C_m$ and $C_{m+1}$, allowing information to propagate along the chain at fixed total dipole (Theorem~\ref{thm:no_go}).}
\label{fig:Overview}
\end{figure}

\sectionprl{Single-particle results}
We begin with the single-particle setting illustrated in Fig.~\ref{fig:Overview}(a). On $\Lambda_L=\{1,\ldots,L\}$, consider the nearest-neighbor Hamiltonian
\begin{equation}
\begin{aligned}
h_L={}
\sum_{x=1}^{L-1}
\left(J_x|x+1\rangle\langle x|+\mathrm{H.c.}\right) +\sum_{x=1}^{L}W_x|x\rangle\langle x|,
\end{aligned}
\label{eq:single_particle_H}
\end{equation}
where $|x\rangle$ denotes the state localized at site $x$ and $J_x$ is the hopping amplitude from site $x$ to $x+1$. We assume $W_{x+1}>W_x$ and $|J_x|\le\bar J$, with $\bar J>0$ independent of position and chain length.

For an eigenvalue $E$ of $h_L$, define the resonant region
\begin{equation}
\mathcal C_E=
\{x\in\Lambda_L:|W_x-E|\le4\bar J\}.
\label{eq:resonant_region}
\end{equation}
This nonempty interval contains the sites whose on-site energies are close to $E$ on the hopping scale.

\begin{lemma}[Generalized Wannier--Stark localization]
\label{lem:generalized_WS}
Under the assumptions above, every normalized eigenstate $|\psi_E\rangle$ of $h_L$ with energy $E$ satisfies
\begin{equation}
|\langle x|\psi_E\rangle|
\le 2^{-\operatorname{dist}(x,\mathcal C_E)},
\quad x\in\Lambda_L,
\nonumber
\end{equation}
where
$\operatorname{dist}(x,\mathcal C_E)
\coloneqq \min_{y\in\mathcal C_E}|x-y|$.
For the power-law potential $W_x=Fx^\eta$, with $F>0$ and $\eta>0$, the number of sites in the resonant region obeys
\begin{equation}
|\mathcal C_E|
\le
1+\frac{8\bar J}{F\eta}
\begin{cases}
1, & \eta\ge1,\\
L^{1-\eta}, & 0<\eta<1.
\end{cases}
\label{eq:resonant_width}
\end{equation}
\end{lemma}

The energy mismatch outside $\mathcal C_E$ causes the eigenstate tails to decay exponentially, without requiring a strong field. For $\eta\ge1$, Eq.~\eqref{eq:resonant_width} also bounds the size of the resonant region uniformly over all eigenstates and chain lengths.
The linear Stark potential ($\eta=1$) is the marginal case for this width estimate.
For $0<\eta<1$, the exponential tail estimate remains valid, but the stated upper bound on the resonant-region size grows with $L$.

These eigenstate bounds provide a starting point for controlling dynamics.
For the linear potential with uniform hopping, an additional argument yields an exponential spatial-decay bound on the single-particle propagator that holds uniformly in time and chain length.
This bound underlies the low-density interacting result below.
The proof of Lemma~\ref{lem:generalized_WS}, sharper eigenstate-tail estimates, and the single-particle propagator bound are provided in the SM~\cite{SM}.

\sectionprl{Interacting particle confinement}
We now turn to interacting fermions and ask when a linear potential confines particle motion at all times.
We consider a fixed number $N\ge1$ of fermions on the half-line $\mathbb{N}_0=\{0,1,\ldots\}$, as illustrated in Fig.~\ref{fig:Overview}(b).
On this geometry, a particle far from the left boundary necessarily entails a large total dipole.
This observation allows bounds on dipole transfer to be converted into spatial confinement.

Let $D_N=\sum_{x\ge0}x n_x$ denote the total dipole restricted to the $N$-particle sector.
Since each site can host at most one fermion, its minimum is $N(N-1)/2$, attained by occupying sites $0,\ldots,N-1$.
We therefore define the excess dipole as $\mathcal D_N\coloneqq D_N-N(N-1)\mathbb{I}/2\ge0$.
Up to an additive energy constant, the Hamiltonian in this sector takes the form
\begin{equation}
H_N=F\mathcal D_N+K_N,
\label{eq:halfline_H}
\end{equation}
where $K_N$ contains the hopping and interaction terms and is assumed to be bounded and self-adjoint.

We distinguish local processes by the amount of dipole they transfer and assume that $K_N$ admits the finite decomposition
\begin{equation}
\begin{aligned}
K_N=\sum_{|q|\le q_{\max}}K_N^{(q)},\quad
[\mathcal D_N,K_N^{(q)}]=qK_N^{(q)},
\end{aligned}
\label{eq:dipole_transfer}
\end{equation}
where $q\in\mathbb{Z}$ is the change in the total dipole, and $q_{\max}$ bounds the allowed transfer. The commutator relation is understood on finite linear
combinations of occupation-number states.
The operators satisfy $(K_N^{(q)})^\dagger=K_N^{(-q)}$ and have finite operator norms
$\kappa_{N,q}\coloneqq\|K_N^{(q)}\|$.
At fixed $N$, these norms and $q_{\max}$ are independent of any finite-volume cutoff.
Thus, $q\ne0$ describes dipole-changing processes, whereas $q=0$ describes processes that preserve the total dipole.
For example, nearest-neighbor hopping has $q=\pm1$, while density--density interactions have $q=0$.

To quantify confinement, let $P_{N,\le M_0}\coloneqq\mathbf{1}_{[0,M_0]}(\mathcal D_N)$ be the spectral projector onto excess dipoles not exceeding $M_0\ge0$, where $\mathbf{1}$ denotes the indicator function. We consider initial states in its range.
For $R\in\mathbb{N}_0$, let $Q_R$ project onto configurations with at least one particle at a site $x\ge R$.
The squared norm $\|Q_R e^{-itH_N}P_{N,\le M_0}\|^2$ is therefore the largest probability of finding a particle at or beyond $R$, over all normalized initial states in this subspace.
The half-line geometry ensures that every configuration detected by $Q_R$ has excess dipole at least $R-(N-1)$.

To state the bounds, define
\begin{equation}
\Gamma_N(s)\coloneqq
\exp\left[
\int_0^s du\,
\sum_{|q|\le q_{\max}}e^{Fqu}\kappa_{N,q}
\right],
\quad s>0,
\label{eq:confinement_prefactor}
\end{equation}
where $s$ is an auxiliary parameter. For fixed $N$, $\Gamma_N(s)$ is finite and independent of the spatial cutoff.

\begin{theorem}[Multiparticle Stark confinement]
\label{thm:particle_confinement}
Under the assumptions above, the following dipole-transfer bound holds
for all $s>0$ and $0\le M_0<M_1$:
\begin{equation}
\begin{aligned}[b]
&\sup_{t\in\mathbb{R}}
\bigl\|
\mathbf{1}_{[M_1,\infty)}(\mathcal D_N)
e^{-itH_N}P_{N,\le M_0}
\bigr\|\\
&\qquad\le
\min\bigl\{
1,\,
2\Gamma_N(s)e^{-sF(M_1-M_0)/2}
\bigr\}.
\end{aligned}\label{eq:alltime_dipole_transfer}
\end{equation}
Consequently, for $R\in\mathbb{N}_0$ with $R>N-1+M_0$, we have
\begin{equation}
\begin{aligned}[b]
&\sup_{t\in\mathbb{R}}
\bigl\|
Q_R e^{-itH_N}P_{N,\le M_0}
\bigr\|^2\\
&\qquad\le
\min\bigl\{
1,\,
4\Gamma_N(s)^2e^{-sF[R-(N-1)-M_0]}
\bigr\}.
\end{aligned}
\label{eq:alltime_particle_confinement}
\end{equation}
\end{theorem}
Equation~\eqref{eq:alltime_particle_confinement} gives an upper bound on rightward particle leakage that decays exponentially with distance and holds uniformly in time.
For any initial state with all $N$ particles supported in $\{0,\ldots,L_0-1\}$, where $L_0\ge N$, the bound applies with $M_0=N(L_0-N)$. 

Notably, the bound holds for every $F>0$ without a strong-field assumption. A proof sketch of Theorem~\ref{thm:particle_confinement} is given in Appendix~\ref{app:particle_confinement} of the End Matter, with full details in the SM~\cite{SM}.

\begin{remark}
\normalfont
Theorem~\ref{thm:particle_confinement} uses the half-line geometry to derive particle confinement from dipole constraints, while spectral localization yields qualitative confinement on the full line at fixed $N$~\cite{DeRoeckHannaniLeroseVandenbosch2026}.
Neither confinement result alone establishes information localization.
\end{remark}

\sectionprl{Information locality at low density}
We next examine information propagation in the standard Stark chain with nearest-neighbor hopping and density--density interactions.
For a fixed number of initially well-separated particles [Fig.~\ref{fig:Overview}(c)], we first quantify how closely the interacting evolution follows the noninteracting Stark dynamics.
Combining this stability estimate with the locality of the noninteracting dynamics yields a doubly projected commutator bound with a logarithmic light cone below the initial particle-separation scale.

On the open chain $\Lambda_L=\{1,\ldots,L\}$, consider
\begin{equation}
\begin{aligned}
H_L&=H_{0,L}+V\sum_{x=1}^{L-1}n_xn_{x+1},\\
H_{0,L}&=-J\sum_{x=1}^{L-1}
\left(c_{x+1}^\dagger c_x+\mathrm{H.c.}\right)
+F\sum_{x=1}^{L}xn_x,
\end{aligned}
\label{eq:low_density_H}
\end{equation}
where $J,V\in\mathbb R$ are the hopping amplitude and interaction strength, respectively.
We write $U_L(t)=e^{-itH_L}$ and $U_{0,L}(t)=e^{-itH_{0,L}}$ for the interacting and
noninteracting time evolutions, respectively. For a fixed particle number $1\le N\le L$ and an integer $\ell\ge2$, let $P_{N,L}^{(\ell)}$ project onto the subspace spanned by occupation-number states whose ordered occupied sites satisfy $1\le x_1<\cdots<x_N\le L$ and $x_{j+1}-x_j\ge\ell$ for $j=1,\ldots,N-1$.
We consider initial states in this subspace, so that low density is specified by a minimum initial particle separation of at least $\ell$. The subsequent evolution is generated by $H_L$ without enforcing this separation.

Combining the spatial localization of the noninteracting Stark dynamics with Duhamel's formula yields the following stability bound.

\begin{theorem}[Low-density stability of Stark dynamics]
\label{thm:low_density_stability}
There exist constants $C_{\mathrm{st}},c_{\mathrm{st}}>0$, depending only on $F$ and $J$, such that for all $t\in\mathbb R$ and integers $L,N,\ell$ satisfying
$L\ge N\ge1$ and $\ell\ge2$, we have
\begin{equation}
\begin{aligned}[b]
&\bigl\|
\bigl(U_L(t)-U_{0,L}(t)\bigr)P_{N,L}^{(\ell)}
\bigr\|\\
&\qquad\le
\min\bigl\{
2,\,
C_{\mathrm{st}}|V|\,|t|\sqrt{N(N-1)}
e^{-c_{\mathrm{st}}\ell}
\bigr\}.
\end{aligned}
\label{eq:low_density_stability}
\end{equation}
\end{theorem}
At fixed particle number and model parameters, the noninteracting Stark dynamics approximate the interacting evolution to any prescribed accuracy for times that grow exponentially with the initial separation $\ell$. This stability follows from the spatial localization of the noninteracting dynamics, which suppresses the amplitudes for initially separated particles to occupy neighboring sites, where the interaction acts.

\begin{remark}
\normalfont
The prefactor $\sqrt{N(N-1)}$ in Eq.~\eqref{eq:low_density_stability} grows at most linearly with $N$.
For the same free-propagator bound, estimating each particle pair separately gives a quadratic prefactor $\binom{N}{2}$ but faster exponential decay as the initial separation
$\ell$ increases.
The pairwise bound is given in the SM~\cite{SM}.
\end{remark}

To quantify information propagation, let $A_X$ and $B_Y$ be bounded local observables that conserve total particle number, supported on disjoint nonempty sets $X,Y\subset\Lambda_L$. Write $\tau_t^L(A)=U_L(t)^\dagger A U_L(t)$ for the Heisenberg evolution.
Let $r=\min_{x\in X,y\in Y}|x-y|$ be the distance between the supports and $b_Y=\max_{y,y'\in Y}|y-y'|$ the diameter of $Y$. When $\ell>b_Y$, applying $B_Y$ to an initially separated state can reduce the minimum particle separation by at most $b_Y$.
Combining this observation with Theorem~\ref{thm:low_density_stability} and the locality
of the noninteracting dynamics gives the following bound.

\begin{corollary}[Projected logarithmic locality]
\label{cor:projected_logarithmic_locality}
There exist constants $C_{\mathrm{loc}},c_{\mathrm{loc}}>0$, depending only on $F$, $J$, and the relative positions of sites within each support.
For $\ell-b_Y\ge2$ and all $t\in\mathbb R$, we have
\begin{equation}
\begin{aligned}[b]
\bigl\|
&P_{N,L}^{(\ell)}
[\tau_t^L(A_X),B_Y]
P_{N,L}^{(\ell)}
\bigr\|\le
C_{\mathrm{loc}}\|A_X\|\|B_Y\|
\\&\times\bigl[1+|V|\,|t|\sqrt{N(N-1)}\bigr]\times
e^{-c_{\mathrm{loc}}\min\{r,\ell-b_Y-1\}}.
\end{aligned}
\label{eq:projected_logarithmic_locality}
\end{equation}
The constants are independent of $L,N,\ell,t$ and the absolute positions of $X$ and $Y$.
\end{corollary}

For $r\le\ell-b_Y-1$, the bound in Eq.~\eqref{eq:projected_logarithmic_locality} decays exponentially with the distance $r$ between the supports, with a prefactor growing at most linearly in $|t|$.
At fixed $N$ and model parameters, this yields an LR-type bound with a logarithmic light cone within this distance range. For larger $r$, the exponent is set by $\ell-b_Y-1$, so the estimate gives no further decay with $r$.
The projections on both sides restrict this control to commutator matrix elements between states in the subspace of initially well-separated particles. Proof sketches of Theorem~\ref{thm:low_density_stability} and Corollary~\ref{cor:projected_logarithmic_locality} appear in Appendices~\ref{app:low_density_locality} and~\ref{app:projected_logarithmic_locality} of the End Matter, respectively. For full proofs, see the SM~\cite{SM}.

\sectionprl{Information propagation within a fixed-dipole sector}
We finally show that a strong Stark field alone does not guarantee a logarithmic LR bound.
To this end, we consider a model with pair hopping whose local rearrangements preserve the total dipole.
We pair neighboring sites to form dimers and identify an invariant subspace with exactly one particle per dimer.
Within a fixed-dipole sector of this subspace, information propagates through polarization transfer between dimers [Fig.~\ref{fig:Overview}(d)].

For integer $M\ge1$, the Hamiltonian on the open chain $\Lambda_M^{\mathrm p}=\{-2M,\ldots,2M+1\}$ is
\begin{equation}
\begin{aligned}[b]
\!H_M^{\mathrm p}={}FD_M
+J_{\mathrm p}\!\!\sum_{x=-2M}^{2M-2}
\left(
c_x^\dagger c_{x+3}^\dagger c_{x+2}c_{x+1}
+\mathrm{H.c.}
\right),\!
\end{aligned}
\label{eq:pair_hopping_H}
\end{equation}
where $D_M=\sum_{x\in\Lambda_M^{\mathrm p}}xn_x$ is the total dipole and $J_{\mathrm p}$ is a nonzero real hopping amplitude.
Each hopping term exchanges the configurations $|0110\rangle$ and $|1001\rangle$ on four consecutive sites, moving two particles in opposite directions by one site each.
The total dipole is therefore conserved, $[H_M^{\mathrm p},D_M]=0$.
Within a fixed-dipole sector, the Stark term contributes only a global phase to the time evolution.

Label the dimers by $C_m=\{2m,2m+1\}$, with $m=-M,\ldots,M$, and let $\mathcal K_M$ denote the subspace with exactly one particle per dimer.
We represent the two local states by
$\lvert\uparrow\rangle_m=|01\rangle_{C_m}$ and
$\lvert \downarrow\rangle_m=|10\rangle_{C_m}$, corresponding to occupation of the right and left sites, respectively.
For configurations in $\mathcal K_M$, the only allowed hop is $\lvert\uparrow\downarrow\rangle \leftrightarrow
 \lvert\downarrow\uparrow\rangle$ on neighboring dimers.
This exchange preserves single occupancy of each dimer, so $\mathcal K_M$ is invariant.
The restricted Hamiltonian takes the XX form~\cite{BergholtzKarlhede2005,MoudgalyaEtAl2021}
\begin{equation}
\begin{aligned}[b]
H_M^{\mathrm p}\big|_{\mathcal K_M}
={}F N_\uparrow
+J_{\mathrm p}\sum_{m=-M}^{M-1}
\left(\tau_m^+\tau_{m+1}^-+\mathrm{H.c.}\right),
\end{aligned}
\label{eq:pair_hopping_XX}
\end{equation}
where $\tau_m^+=\lvert \uparrow\rangle_m\langle\downarrow\rvert$, $\tau_m^-=(\tau_m^+)^\dagger$, and $N_\uparrow=\sum_m\lvert\uparrow\rangle_m\langle\uparrow\rvert$ counts dimers in the $\uparrow$ state.
Since $D_M|_{\mathcal K_M}=N_\uparrow$, a fixed total dipole constrains only the number of dimers in the $\uparrow$ state. The second term in Eq.~\eqref{eq:pair_hopping_XX} can change their arrangement by transferring polarization between neighboring dimers.

To track polarization transfer, we restrict to the invariant subspace $\mathcal K_{M,1}\subset\mathcal K_M$ with $N_\uparrow=1$.
We label each basis state $\lvert m\rangle$ by the position $m$ of the only up-polarized dimer among the $2M+1$ singly occupied dimers.
The exchange term in Eq.~\eqref{eq:pair_hopping_XX} moves this polarization excitation between neighboring dimers with hopping amplitude $J_{\mathrm p}$, while the Stark term reduces to $F\mathbb I$.
The local projector $A_m=({\mathbb{I}}-n_{2m})n_{2m+1}$ is supported on $C_m$ and has norm one. On $\mathcal K_{M,1}$, it reduces to $\lvert m\rangle\langle m\rvert$ and thus detects the excitation at dimer $m$. To quantify its spread, we derive the following lower bound
on the norm of the commutator between the time-evolved $A_0$ and $A_r$.

\begin{theorem}[No-go for logarithmic LR bounds]
\label{thm:no_go}
For fixed $J_{\mathrm p}\ne0$, set $M=2r$ and $t_r=r/(2|J_{\mathrm p}|)$. There exist $c>0$ and $r_0\ge1$, both independent of $F$, such that the following bound holds for all $F>0$ and integers $r\ge r_0$:
\begin{equation}
\bigl\|
\bigl[
e^{it_rH_{2r}^{\mathrm p}}A_0e^{-it_rH_{2r}^{\mathrm p}},
A_r
\bigr]
\bigr\|
\ge c\,r^{-1/3}.
\label{eq:no_go_commutator_lower_bound}
\end{equation}
Consequently, no LR bound with a logarithmic light cone holds uniformly in $M$ for the family $\{H_M^{\mathrm p}\}_{M\ge1}$.
\end{theorem}

The supports of $A_0$ and $A_r$ are $2r-1$ lattice spacings apart, so $t_r$ grows linearly with their separation. At this time, Eq.~\eqref{eq:no_go_commutator_lower_bound}
gives the algebraic lower bound $c r^{-1/3}$ on the commutator norm. This lower bound is independent of $F$ because polarization transfer between dimers in the fixed-dipole sector
$\mathcal K_{2r,1}$ leaves the Stark energy unchanged. It therefore rules out a volume-uniform logarithmic LR bound for this family of chains, even at arbitrarily large field
strengths. See Appendix~\ref{app:no_go} for a proof sketch of
Theorem~\ref{thm:no_go} and the SM~\cite{SM} for the full proof.

\begin{remark}
\normalfont
In Theorem~\ref{thm:no_go}, pair hopping exchanges $\lvert\uparrow\downarrow\rangle$ and $\lvert\downarrow\uparrow\rangle$ on neighboring dimers. Consider instead a Stark chain with one particle per dimer and hopping only within each dimer, $\lvert10\rangle\leftrightarrow\lvert01\rangle$.
Although each particle is confined to its own dimer, the density--density interaction couples neighboring dimers when their particles occupy adjacent sites.
In this sector, the Hamiltonian maps exactly to an Ising chain with transverse and longitudinal fields. Its dynamics therefore obey a standard LR bound with a linear light cone (see the SM~\cite{SM}).
Whereas pair hopping transfers polarization between dimers, the Ising coupling lets one dimer influence its neighbor by shifting the energy cost of a local polarization flip.
\end{remark}

\sectionprl{Conclusions and outlook}
We have developed a rigorous framework for dynamical locality in Stark spinless fermion chains that clarifies how dipole constraints can confine particles and how local couplings and the initial particle arrangement shape the propagation of information. We first established generalized Wannier--Stark localization for a monotone power-law potential. For interacting fermions at fixed particle number, we then showed that dipole control yields all-time one-sided confinement on a half-line for finitely supported initial states. In the standard nearest-neighbor Stark chain, we proved
that the interacting evolution remains close to the free evolution for initially well-separated particles over times exponential in their minimum separation. Combined with the time-uniform locality of free Stark dynamics, this stability estimate yields a doubly projected commutator bound with a logarithmic light cone below the initial
separation scale. By contrast, pair hopping carries information between dimers by exchanging their polarizations without changing the total dipole. The resulting algebraic lower bound on the commutator norm rules out a logarithmic light cone for this model family. Our results show that field-suppressed dipole transfer can confine particles without precluding information propagation.

Our results leave open the question of how a Stark field affects information propagation in the standard interacting chain at fixed positive particle density. Our low-density stability bound does not control this limit, as its prefactor grows with particle number and its exponential suppression relies on large initial particle separations. A related question is whether temporal modulation of the Stark field can suppress interaction-induced resonant propagation sufficiently to yield a logarithmic light cone, particularly when the field strength remains bounded. Another direction is to investigate whether our no-go result extends to dimerized pair-hopping chains. Alternating the polarization-exchange amplitudes between successive dimers yields an effective Su--Schrieffer--Heeger chain in the invariant sector with one polarization excitation. This provides a setting to examine how dimerization and topology affect information propagation.

\sectionprl{Acknowledgments}
This work was supported by the RIKEN Hakubi Fellows Program.
C. S. thanks MPI-PKS for supporting the presentation of this work at QMBSOE26.
D. K. was supported by the RIKEN Special Postdoctoral Researcher Program and JSPS KAKENHI Grant Number JP26K17060. 
T. K. was supported by the Japan Science and Technology Agency through its Exploratory Research for Advanced Technology program (JST ERATO Grant Number JPMJER2302) and by JSPS KAKENHI Grant Numbers JP23K25796, JP25K24674, JP26K00019, JP26K00020, and JP26H02015. 
This research was supervised by T. K.

The research project, central questions, and main results were developed by the authors without AI assistance between 2024 and early 2026.
LLMs were subsequently used to assist in refining mathematical arguments, proofreading the manuscript, and improving its clarity and presentation.
The authors take full responsibility for the content of the manuscript.

\sectionprl{Data availability}
Numerical simulations are provided in the SM.
The code and data are available from the corresponding authors upon reasonable request.

\bibliography{bibfile}

\counterwithin*{equation}{endmatterapp}
\renewcommand{\theequation}{\theendmatterapp\arabic{equation}}
\renewcommand{\theHequation}{EndMatter.\arabic{endmatterapp}.\arabic{equation}}

\onecolumngrid
\begin{center}
{\large\bfseries {End Matter}}
\end{center}
\twocolumngrid

Here we outline the key steps in the proofs of our dynamical results.
Full proofs, supporting estimates, and additional technical details are provided in the SM~\cite{SM}.

\par
\refstepcounter{endmatterapp}
\label{app:particle_confinement}
\sectionprl{Appendix~\theendmatterapp: Proof sketch of
Theorem~\ref{thm:particle_confinement}}
The proof has three steps.
First, we bound the overlaps between energy and dipole spectral subspaces at a finite spatial cutoff $L$.
Second, we combine these estimates with energy conservation to obtain a dipole-transfer bound that holds uniformly in time.
Finally, we take the limit $L\to\infty$ and use the half-line geometry to convert dipole control into particle confinement.

\emph{Step 1: Energy--dipole comparison.---}
Let $\Pi_L$ project onto configurations with all $N$ particles in $\{0,\ldots,L-1\}$, where $L\ge N$.
On this finite-dimensional subspace, the Hamiltonian takes the form $H=F\mathcal D+K$, with $\mathcal D=\Pi_L\mathcal D_N\Pi_L$ and $K=\Pi_LK_N\Pi_L$.
Projecting the decomposition in Eq.~\eqref{eq:dipole_transfer} onto the finite chain gives $K=\sum_{|q|\le q_{\max}}K^{(q)}$, where $K^{(q)}=\Pi_L K_N^{(q)}\Pi_L$.
Since $\Pi_L$ commutes with $\mathcal D_N$, projection preserves $[\mathcal D,K^{(q)}]=qK^{(q)}$ and gives $\|K^{(q)}\|\le\|K_N^{(q)}\|=\kappa_{N,q}$. 

To compare the spectral subspaces of $H$ and $\mathcal D$, set $G(s)=e^{sH}e^{-sF\mathcal D}$ for $s\ge0$.
The dipole-transfer relation $[\mathcal D,K^{(q)}]=qK^{(q)}$ gives
$\widetilde K(s)\coloneqq e^{sF\mathcal D}Ke^{-sF\mathcal D}
=\sum_{|q|\le q_{\max}}e^{Fqs}K^{(q)}$. Differentiating $G(s)$ and its inverse gives
$G'(s)=G(s)\widetilde K(s)$ and $(G^{-1})'(s)=-\widetilde K(s)G(s)^{-1}$.
With $\|K^{(q)}\|\le\kappa_{N,q}$ and $G(0)=G(0)^{-1}=\mathbb{I}$, Gr\"onwall's inequality yields
\begin{equation}
\max\bigl\{\|G(s)\|,\|G(s)^{-1}\|\bigr\}
\le\Gamma_N(s),
\label{eq:app_conf_comparison}
\end{equation}
where $\Gamma_N(s)$ is given by Eq.~\eqref{eq:confinement_prefactor} and does not depend on the cutoff $L$. 

To obtain spectral-overlap bounds, let $P_0=\mathbf{1}_{[0,M_0]}(\mathcal D)$ and
$P_1=\mathbf{1}_{[M_1,\infty)}(\mathcal D)$ project onto excess dipoles at most $M_0$ and at least $M_1$, respectively, with $0\le M_0<M_1$.
For an energy threshold $E\in\mathbb R$, let $\Pi_E=\mathbf{1}_{(-\infty,E]}(H)$ project onto energies not exceeding $E$.

For $(\mathbb{I}-\Pi_E)P_0$, insert $\mathbb{I}=e^{-sH}G(s)e^{sF\mathcal D}$ between the projectors.
For $P_1\Pi_E$, use $\mathbb{I}=e^{-sF\mathcal D}G(s)^{-1}e^{sH}$ instead.
The spectral theorem and Eq.~\eqref{eq:app_conf_comparison} give
\begin{equation}
\begin{aligned}[b]
\|(\mathbb{I}-\Pi_E)P_0\|
&\le\Gamma_N(s)e^{-s(E-FM_0)},\\
\|P_1\Pi_E\|
&\le\Gamma_N(s)e^{-s(FM_1-E)}.
\end{aligned}
\label{eq:app_conf_overlap}
\end{equation}
The first estimate controls the high-energy component of a low-dipole state, while the second bounds the high-dipole component of a low-energy state.

\emph{Step 2: Bounding dipole transfer uniformly in time.---}
Since $\Pi_E$ commutes with $e^{-itH}$, decomposing the evolution into low- and high-energy sectors and using unitarity gives $\|P_1e^{-itH}P_0\|
\le \|(\mathbb{I}-\Pi_E)P_0\|+\|P_1\Pi_E\|$. Choosing $E=F(M_0+M_1)/2$ equalizes the two exponents in Eq.~\eqref{eq:app_conf_overlap} and bounds the right-hand side by $2\Gamma_N(s)\exp[-sF(M_1-M_0)/2]$.
Combining this estimate with $\|P_1e^{-itH}P_0\|\le1$ gives the dipole-transfer bound in Eq.~\eqref{eq:alltime_dipole_transfer} for the finite chain.

\emph{Step 3: Half-line geometry and particle confinement.---}
For each fixed $N$-particle configuration, all occupied sites lie in $\{0,\ldots,L-1\}$ once $L$ is large enough. Thus $\Pi_L$ converges strongly to the identity and, by boundedness of $K_N$, $\Pi_L K_N\Pi_L$ converges strongly to $K_N$.
The operator $F\mathcal D_N+\Pi_L K_N\Pi_L$ agrees with $H$ on the cutoff space. Comparing its evolution with that of $H_N$ via Duhamel's formula gives $e^{-itH}\Pi_L\to e^{-itH_N}$ strongly for each fixed $t$. On the finite-dimensional range of $P_{N,\le M_0}$, this convergence holds in operator norm. The finite-chain estimate therefore passes to the half-line with the same time-independent bound. Taking the supremum over $t$ gives Eq.~\eqref{eq:alltime_dipole_transfer}.
To convert this bound into particle confinement, consider
a configuration detected by $Q_R$.
One particle contributes at least $R$ to the total dipole,
while Pauli exclusion forces the remaining $N-1$ particles
to contribute at least $(N-1)(N-2)/2$.
Subtracting the minimum total dipole $N(N-1)/2$ gives an
excess dipole of at least $R-(N-1)$, hence
$Q_R\le
\mathbf{1}_{[R-(N-1),\infty)}(\mathcal D_N)$.
Taking $M_1=R-(N-1)>M_0$ in Eq.~\eqref{eq:alltime_dipole_transfer} and squaring the resulting norm estimate gives Eq.~\eqref{eq:alltime_particle_confinement}.

\par
\refstepcounter{endmatterapp}
\label{app:low_density_locality}
\sectionprl{Appendix~\theendmatterapp: Proof sketch of
Theorem~\ref{thm:low_density_stability}}
The proof proceeds in two steps.
First, free Stark localization suppresses the expected number of occupied nearest-neighbor bonds for initially separated particles.
Second, we convert this suppression into an interaction-norm bound and use Duhamel's formula to control the difference between interacting and free evolutions.

\emph{Step 1: Free localization and neighboring pairs.---}
Each pair of particles on adjacent sites contributes $V$ to the interaction energy. Thus $H_L-H_{0,L}=V\mathcal B_L$, where $\mathcal B_L=\sum_{x=1}^{L-1}n_xn_{x+1}$ counts such pairs.
We estimate this pair count under the free dynamics for initial states in the range of $P=P_{N,L}^{(\ell)}$. Under the free Stark dynamics, the annihilation operator at site $x$ evolves as $U_{0,L}(t)^\dagger c_x U_{0,L}(t)=\sum_{y\in\Lambda_L}u^{(L)}_{xy}(t)c_y$, where $u^{(L)}_{xy}(t)$ is the single-particle propagation amplitude from $y$ to $x$. The free-propagator estimate proved in the SM~\cite{SM} gives $|u^{(L)}_{xy}(t)|\le C_0e^{-\mu|x-y|}$ for all $t$ and $L$, with $C_0,\mu>0$ depending only on $F$ and $J$.

Set $R_\ell=\lfloor(\ell-2)/2\rfloor$ and truncate each evolved annihilator to sites within distance $R_\ell$ of $x$. The omitted part is $d_x(t)=\sum_{y\in\Lambda_L:\,|x-y|>R_\ell}u^{(L)}_{xy}(t)c_y$.
The truncated annihilators centered at $x$ and $x+1$ have a combined support of diameter at most $2R_\ell+1<\ell$.
Their product annihilates $P$, since every allowed initial configuration contains at most one particle in their combined support.
For every normalized $\psi\in\operatorname{Ran}P$, the fermionic anticommutation relations give
$\|c_{x+1}c_x U_{0,L}(t)\psi\|
\le \|d_x(t)\psi\|+\|d_{x+1}(t)\psi\|$.
Here, we used the fact that the full and truncated annihilators have operator norms at most 1. Squaring and summing over $x$ bounds the expected number of neighboring pairs by $4\sum_{x=1}^{L}\|d_x(t)\psi\|^2$.
By the free-propagator estimate above, the coefficient matrix of $(d_x(t))_x$ has absolute row and column sums bounded by $O(e^{-\mu R_\ell})$, and hence so is its operator norm.
Applying this matrix to $(c_y\psi)_y$ and using $\sum_y\|c_y\psi\|^2=N$ gives
\begin{equation}
\langle U_{0,L}(t)\psi,\mathcal B_LU_{0,L}(t)\psi\rangle
\le C_{\mathrm{st}}^2 N e^{-2c_{\mathrm{st}}\ell},
\label{eq:app_ld_neighboring_pairs}
\end{equation}
for suitable $C_{\mathrm{st}},c_{\mathrm{st}}>0$ depending only on $F$ and $J$.

\emph{Step 2: Bounding interaction effects.---}
An $N$-particle configuration has at most $N-1$ occupied nearest-neighbor bonds.
Hence $\mathcal B_L^2\le(N-1)\mathcal B_L$ on the $N$-particle sector.
Combining this inequality with Eq.~\eqref{eq:app_ld_neighboring_pairs} yields
\begin{equation}
\|\mathcal B_LU_{0,L}(t)P\|
\le C_{\mathrm{st}}\sqrt{N(N-1)}
e^{-c_{\mathrm{st}}\ell}.
\label{eq:app_ld_interaction_norm}
\end{equation}
Duhamel's formula and unitarity then bound the evolution error by $|V|\,|t|\sup_{s\in\mathbb R}\|\mathcal B_LU_{0,L}(s)P\|$. By combining Eq.~\eqref{eq:app_ld_interaction_norm} with this error estimate and $\|(U_L(t)-U_{0,L}(t))P\|\le2$, we obtain Eq.~\eqref{eq:low_density_stability}.

\par
\refstepcounter{endmatterapp}
\label{app:projected_logarithmic_locality}
\sectionprl{Appendix~\theendmatterapp: Proof sketch of
Corollary~\ref{cor:projected_logarithmic_locality}}
The proof consists of three steps. First, we bound the extent to which a local observable can reduce the minimum distance between particles.
Second, Theorem~\ref{thm:low_density_stability} controls the difference between the projected interacting and free commutators.
Finally, we combine this comparison with the spatial locality of the free Stark dynamics.

\emph{Step 1: Local observables and particle separation.---}
Write $P=P_{N,L}^{(\ell)}$ and assume $\ell-b_Y\ge2$. Then $Y$ initially contains at most one particle. Since $B_Y$ conserves particle number and acts only within $Y$, it can reduce the minimum separation by at most $b_Y$. Thus, $P_{N,L}^{(\ell-b_Y)}B_YP=B_YP$, and likewise for $B_Y^\dagger$.

\emph{Step 2: Comparing projected commutators.---}
Define the Heisenberg evolution of $A$ under the free Hamiltonian by $\tau_{0,t}^L(A)=U_{0,L}(t)^\dagger A U_{0,L}(t)$.
For normalized $\phi,\psi\in\operatorname{Ran}P$, the matrix elements of the projected commutator involve the evolutions of $\phi$, $\psi$, $B_Y\psi$, and $B_Y^\dagger\phi$.
By Step 1, Theorem~\ref{thm:low_density_stability} applies with initial separation $\ell$ to $\phi,\psi$ and with $\ell-b_Y$ to $B_Y\psi,B_Y^\dagger\phi$. Thus, the theorem controls the error in replacing these evolutions by their free counterparts.
Taking the supremum over normalized $\phi,\psi\in\operatorname{Ran}P$ gives
\begin{equation}
\begin{aligned}
&\|P[\tau_t^L(A_X)-\tau_{0,t}^L(A_X),B_Y]P\|\\
& \ \le
4C_{\mathrm{st}}\|A_X\|\|B_Y\|
|V|\,|t|\sqrt{N(N-1)}e^{-c_{\mathrm{st}}(\ell-b_Y)}.
\end{aligned}
\label{eq:app_proj_comparison}
\end{equation}
The two projections ensure that the stability estimate applies to both sides of each matrix element.

\emph{Step 3: Combining spatial decay and stability.---}
Expanding $A_X$ in fermionic operators and truncating their free evolutions to sites within distance $r-1$ of $X$ gives a number-conserving approximation supported outside $Y$. It commutes with $B_Y$ because both operators are even and have disjoint supports.
Only the truncation error contributes to the commutator.
The free-propagator estimate in Appendix~\ref{app:low_density_locality} therefore gives $\|[\tau_{0,t}^L(A_X),B_Y]\|
\le C_{\mathrm f}\|A_X\|\|B_Y\|e^{-c_{\mathrm f}r}$, where $C_{\mathrm f},c_{\mathrm f}>0$ depend only on $F$, $J$, and the internal geometry of the supports.

Combining this free-commutator bound with the interaction-dependent error from Step 2, and choosing $c_{\mathrm{loc}}=\min\{c_{\mathrm f},c_{\mathrm{st}}\}$, we obtain Eq.~\eqref{eq:projected_logarithmic_locality} after absorbing the prefactors into $C_{\mathrm{loc}}$.
The spatial decay is thus controlled by the smaller of the observable separation and the remaining initial particle-separation scale.

\par
\refstepcounter{endmatterapp}
\label{app:no_go}
\sectionprl{Appendix~\theendmatterapp: Proof sketch of
Theorem~\ref{thm:no_go}}
The proof contains three steps.
First, we relate the commutator norm to a propagation amplitude within the fixed-dipole subspace.
Second, we estimate this amplitude at times that are proportional to the distance and control the finite-chain boundary error.
Finally, we show that the resulting lower bound is incompatible with a volume-uniform logarithmic LR bound.

\emph{Step 1: The commutator norm.---}
Set $M=2r$, as in Theorem~\ref{thm:no_go}.
Within $\mathcal K_{2r,1}$, Eq.~\eqref{eq:pair_hopping_XX} describes nearest-neighbor
hopping of a single polarization excitation, together with the scalar Stark term $F\mathbb{I}$.
This scalar contributes only a common phase, which cancels from the Heisenberg evolution.
Let $a_r=|\langle r|e^{it_rH_{2r}^{\mathrm p}}|0\rangle|$.
On this subspace, the evolved $A_0$ and $A_r$ are rank-one projectors whose defining states have overlap of modulus $a_r$.
Computing their commutator in the span of these states gives the norm $a_r\sqrt{1-a_r^2}$.
The full commutator norm is at least this value, which is independent of $F$.

\emph{Step 2: Finite-chain propagation.---}
For the corresponding hopping problem on $\mathbb Z$, Fourier transformation gives a propagation amplitude of modulus $|J_r(2J_{\mathrm p}t)|$, where $J_r$ denotes the Bessel function of the first kind.
At $t=t_r$, this becomes $|J_r(r)|$.
The finite dimer chain has labels $-2r,\ldots,2r$.
The shortest path from $0$ to $r$ that leaves this interval passes through $2r+1$ and requires $(2r+1)+(r+1)=3r+2$ hops.
After removing the common Stark phase, the finite- and infinite-chain expansions therefore agree through order $3r+1$.
The hopping operators have norms at most $2|J_{\mathrm p}|$, and $2|J_{\mathrm p}|t_r=r$, so $\bigl|a_r-|J_r(r)|\bigr|\le 2\sum_{k\ge 3r+2}r^k/k!\le 3(e/3)^{3r+2}$.
The exponentially small boundary correction and the asymptotic $J_r(r)\sim c_{\mathrm B}r^{-1/3}$ with $c_{\mathrm B}>0$~\cite{SM} give $a_r\sim c_{\mathrm B}r^{-1/3}$. Thus $\sqrt{1-a_r^2}\to1$, and Step~1 yields Eq.~\eqref{eq:no_go_commutator_lower_bound} with $c$ and $r_0$ independent of $F$.

\emph{Step 3: Excluding a logarithmic LR bound.---}
The supports of $A_0$ and $A_r$ are separated by $2r-1$.
For fixed $F$ and $J_{\mathrm p}$, a volume-uniform logarithmic LR bound would bound this commutator norm by $C(1+|t|/t_0)^p\exp[-\mu(2r-1)]$, with $C,\mu,t_0>0$ and finite $p\ge0$ independent of the chain length.
At $t=t_r$, the time-dependent factor grows only polynomially with $r$, so this upper bound decays exponentially with $r$.
It contradicts the algebraic lower bound from Step 2, ruling out such a logarithmic LR bound for every $F>0$.

\end{document}


\title{Supplemental Material for\texorpdfstring{\\}{ }
``Dipole Constraints on Dynamical Locality in Stark Fermion Chains''}

\author{Cheng Shang\,\orcidlink{0000-0001-8393-2329}\textsuperscript{\S}}
\email[Contact author: ]{cheng.shang@riken.jp}
\affiliation{Analytical Quantum Complexity RIKEN Hakubi Research Team,
RIKEN Center for Quantum Computing (RQC), Wako, Saitama 351-0198, Japan}

\author{Donghoon Kim\,\orcidlink{0009-0002-8358-5253}\textsuperscript{\S}}
\email[Contact author: ]{donghoon.kim@riken.jp}
\affiliation{Analytical Quantum Complexity RIKEN Hakubi Research Team,
RIKEN Center for Quantum Computing (RQC), Wako, Saitama 351-0198, Japan}

\author{Tomotaka Kuwahara\,\orcidlink{0000-0002-1612-3940}}
\email[Contact author: ]{tomotaka.kuwahara@riken.jp}
\affiliation{Analytical Quantum Complexity RIKEN Hakubi Research Team,
RIKEN Center for Quantum Computing (RQC), Wako, Saitama 351-0198, Japan}
\affiliation{RIKEN Pioneering Research Institute (PRI), Wako, Saitama 351-0198, Japan}

\maketitle

\begingroup
\renewcommand{\thefootnote}{\S}
\footnotetext{C. S. and D. K. contributed equally to this work.}
\endgroup

This Supplemental Material provides detailed proofs and supporting analyses, progressing from single-particle localization to interacting-particle confinement and restricted information locality at low density, and finally to information propagation while particle motion remains constrained. It also expands on Remarks~3.1 and 4.1 and presents numerical simulations that complement the analytical results and illustrate the underlying physical mechanisms.

\tableofcontents

\section{Overview and notation}
\label{sec:sm_overview}

In Sec.~\ref{sec:sm_single_particle}, we first establish single-particle localization in a monotone potential. For a linear Stark potential with uniform hopping, we also derive a spatial decay bound on the free propagator that holds uniformly in time and chain length.
We then turn to interacting fermions. Section~\ref{sec:sm_confinement} uses dipole control to prove one-sided confinement at all times for finitely many particles initially supported in a finite region on a half-line. 

To quantify information propagation, Sec.~\ref{sec:sm_low_density} uses the free-propagator bound to establish low-density stability for a fixed number of initially well-separated particles in the standard nearest-neighbor Stark chain. Combined with free Stark localization, this stability yields a doubly projected commutator bound with a logarithmic light cone below the initial particle separation scale. The section also provides the pairwise stability bound of Remark~3.1.

Finally, Sec.~\ref{sec:sm_no_go} demonstrates that information can propagate even when each particle is confined to its own dimer. For a model with pair hopping that conserves the total dipole, we derive an algebraic commutator lower bound at times proportional to probe separation, ruling out a logarithmic Lieb--Robinson (LR) bound uniform in chain length.
We also provide numerical simulations of ballistic commutator propagation in this model.
For comparison, Sec.~\ref{sec:sm_no_go} also considers the model of Remark~4.1, in which particles hop only within dimers. Its exact Ising mapping shows that the dynamics obey a standard LR bound with a linear light cone.

\begin{table}[!htbp]
\centering
\small
\setlength{\tabcolsep}{5pt}
\renewcommand{\arraystretch}{1.12}
\begin{tabular}{
p{0.15\linewidth}|
p{\dimexpr0.75\linewidth-4\tabcolsep-\arrayrulewidth\relax}
}
Symbol & Meaning \\
\hline\hline

$\mathcal C_E$
& Resonant region associated with eigenvalue $E$. \\

$u_{xy}^{(L)}(t)$
& Free single-particle propagation amplitude from site $y$ to site $x$. \\

$D_N,\;\mathcal D_N$
& Total and excess dipole in the $N$-particle sector, with $\mathcal D_N=D_N-N(N-1)\mathbb{I}/2$. \\

$K_N^{(q)},\;\kappa_{N,q}$
& Component of $K_N$ that changes the total dipole by $q$, and its operator norm $\kappa_{N,q}=\|K_N^{(q)}\|$. \\

$\Gamma_N(s)$
& Cutoff-independent factor in Eq.~(7) of the main text, used in the dipole-transfer bound. \\

$P_{N,\le M_0},\;Q_R$
& Projectors onto states with excess dipole at most $M_0$ and onto configurations with at least one particle at $x\ge R$, respectively. \\

$\ell,\;P_{N,L}^{(\ell)}$
& Lower bound on initial particle separation and the projector onto the subspace spanned by $N$-particle configurations with all particle separations at least $\ell$. \\

$\mathcal B_L$
& Operator counting particle pairs on neighboring sites, $\mathcal B_L=\sum_{x=1}^{L-1}n_xn_{x+1}$. \\

$r,\;b_Y$
& In Corollary~3.1, $r$ is the distance between the supports $X$ and $Y$ of the two observables, and $b_Y$ is the diameter of $Y$. In Theorem~4, $r$ measures the separation in dimer spacings, while the supports of $A_0$ and $A_r$ are $2r-1$ lattice spacings apart. \\

$\mathcal K_M,\;\mathcal K_{M,1}$
& Subspace with one fermion per dimer and its sector with a single up-polarized dimer.\\

$C_m,\;A_m$
& Dimer $C_m=\{2m,2m+1\}$ and its local polarization projector $A_m=({\mathbb{I}}-n_{2m})n_{2m+1}$. \\

\hline\hline
\end{tabular}
\caption{Summary of frequently used notation.}
\label{tab:SM_notation}
\end{table}

\section{Single-particle localization and dynamics}
\label{sec:sm_single_particle}

We first prove the eigenstate localization bounds stated in Lemma~1 of the main text.
We then derive sharper bounds on the eigenstate tails and establish a spatial decay bound on the single-particle propagator for a linear Stark potential with uniform hopping.
The latter bound holds uniformly in time and chain length and provides the basis for the low-density stability analysis in Sec.~\ref{sec:sm_low_density}.

\begin{figure}[t]
    \centering
    \includegraphics[width=0.9\linewidth]{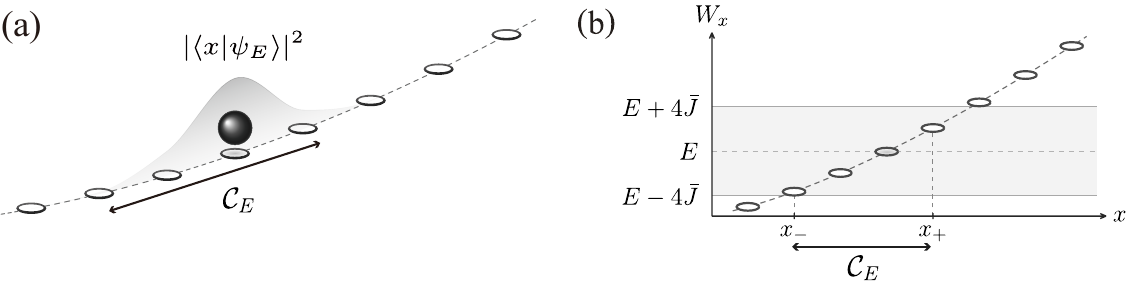}
    \caption{Single-particle localization in a monotone potential.
    (a) The eigenstate probability distribution $|\langle x|\psi_E\rangle|^2$ (shaded) has exponentially decaying tails outside the resonant region $\mathcal C_E$ (reproduced from Fig.~1(a) of the main text).
    (b) The energy window $[E-4\bar J,E+4\bar J]$ selects a contiguous interval of lattice sites, defining the resonant region $\mathcal C_E$ with endpoints $x_-$ and $x_+$. Its spatial extent depends on how rapidly the on-site potential $W_x$ increases with position.}
    \label{fig:sm_single_particle}
\end{figure}

Following Eq.~(2) of the main text, we consider the single-particle Hamiltonian on the open chain $\Lambda_L=\{1,\ldots,L\}$,
\begin{equation}
    h_L
    =
    \sum_{x=1}^{L-1}
    \left(
        J_x |x+1\rangle\langle x|+\mathrm{H.c.}
    \right)
    +
    \sum_{x=1}^{L}
    W_x |x\rangle\langle x|,
    \label{eq:sm_single_particle_hamiltonian}
\end{equation}
where $|x\rangle$ denotes the state localized at site $x$.
We assume that the on-site potential is strictly increasing and that the hopping amplitudes are uniformly bounded,
\begin{equation}
    W_{x+1}>W_x,
    \quad
    |J_x|\leq \bar J,
    \label{eq:sm_single_particle_assumptions}
\end{equation}
with $\bar J>0$ independent of position and chain length.
For an eigenvalue $E$ of $h_L$, we define the resonant region as in Eq.~(3) of the main text,
\begin{equation}
    \mathcal C_E
    \coloneqq
    \left\{
        x\in\Lambda_L:
        |W_x-E|\leq 4\bar J
    \right\}.
    \label{eq:sm_resonant_region}
\end{equation}
This region contains sites whose on-site energies differ from $E$ by at most $4\bar J$.
The energy mismatch outside $\mathcal C_E$ suppresses the eigenstate amplitudes, while the growth rate of the potential controls its spatial extent.
Figure~\ref{fig:sm_single_particle}(a) illustrates eigenstate localization, while Fig.~\ref{fig:sm_single_particle}(b) shows how the resonant region is determined by the on-site potential.

\subsection{Proof of Lemma 1}

\noindent
\begin{mainlemmaone}[\textbf{Generalized Wannier--Stark localization}]
Under the assumptions above, every normalized eigenstate $|\psi_E\rangle$ of $h_L$ with energy $E$ satisfies
\begin{equation}
    |\langle x|\psi_E\rangle|
    \leq
    2^{-\mathrm{dist}(x,\mathcal C_E)},
    \quad x\in\Lambda_L,
    \label{eq:sm_eigenstate_tail}
\end{equation}
where $\mathrm{dist}(x,\mathcal C_E)\coloneqq \min_{y\in\mathcal C_E}|x-y|$.
For the power-law potential $W_x=Fx^\eta$, with $F>0$ and $\eta>0$, the number of sites in the resonant region obeys
\begin{equation}
    |\mathcal C_E|
    \leq
    1+\frac{8\bar J}{F\eta}
    \begin{cases}
        1, & \eta\geq 1,\\
        L^{1-\eta}, & 0<\eta<1.
    \end{cases}
    \label{eq:sm_resonant_region_width}
\end{equation}
\end{mainlemmaone}

\noindent
\begin{markedproof}{Lemma~1}
Let $\psi_E(x)\coloneqq\langle x|\psi_E\rangle$ denote the amplitude of the normalized eigenstate at site $x$.
The eigenvalue equation $h_L|\psi_E\rangle=E|\psi_E\rangle$ gives
\begin{equation}
    (W_x-E)\psi_E(x)
    +
    J_{x-1}\psi_E(x-1)
    +
    J_x^*\psi_E(x+1)
    =0.
    \label{eq:sm_single_particle_eigenvalue}
\end{equation}
To include the boundary sites in this equation, we set $J_0=J_L=0$ and $\psi_E(0)=\psi_E(L+1)=0$.
Taking the absolute value and using the uniform hopping bound, we obtain
\begin{equation}
    |W_x-E|\,|\psi_E(x)|
    \leq
    \bar J
    \left(
        |\psi_E(x-1)|+|\psi_E(x+1)|
    \right).
    \label{eq:sm_eigenstate_recursion}
\end{equation}

\medskip
\noindent
\textit{Nonemptiness of the resonant region.---}
We first show that $\mathcal C_E$ is nonempty, so that $\mathrm{dist}(x,\mathcal C_E)$ is well defined.
Since $|\psi_E\rangle$ is normalized and $\Lambda_L$ is finite, there exists a site $x_*\in\Lambda_L$ at which $|\psi_E(x)|$ attains its maximum, with $|\psi_E(x_*)|>0$.
Applying Eq.~\eqref{eq:sm_eigenstate_recursion} at $x_*$ gives
\begin{align}
    |W_{x_*}-E|\,|\psi_E(x_*)|
    \leq
    \bar J
    \left(
        |\psi_E(x_*-1)|+|\psi_E(x_*+1)|
    \right)
    \leq
    2\bar J|\psi_E(x_*)|.
\end{align}
Dividing by $|\psi_E(x_*)|$ yields
\begin{equation}
    |W_{x_*}-E|\leq 2\bar J.
\end{equation}
It follows that $x_*\in\mathcal C_E$, proving that the resonant region is nonempty.

Moreover, since $W_x$ is strictly increasing, every site lying between two sites in $\mathcal C_E$ also belongs to $\mathcal C_E$.
Thus, $\mathcal C_E$ forms a contiguous interval of lattice sites.

\medskip
\noindent
\textit{Exponential decay outside the resonant region.---}
For any $x\notin\mathcal C_E$, we have $|W_x-E|>4\bar J$.
Equation~\eqref{eq:sm_eigenstate_recursion} then yields
\begin{equation}
    |\psi_E(x)|
    \leq
    \frac{\bar J}{|W_x-E|}
    \left(
        |\psi_E(x-1)|+|\psi_E(x+1)|
    \right).
    \label{eq:sm_off_resonant_recursion}
\end{equation}
The factor $\bar J/|W_x-E|$ is smaller than $1/4$.
This suppression at each off-resonant site allows us to bound the eigenstate amplitudes recursively as the distance from $\mathcal C_E$ increases.

Based on this observation, we show by induction that, for every nonnegative integer $n$,
\begin{equation}
    |\psi_E(x)|\leq 2^{-n}
    \quad
    \text{whenever} \quad
    \mathrm{dist}(x,\mathcal C_E)\geq n.
    \label{eq:sm_tail_induction}
\end{equation}
For $n=0$, this follows directly from normalization,
\begin{equation}
    \sum_{x\in\Lambda_L}|\psi_E(x)|^2=1.
\end{equation}
Suppose that Eq.~\eqref{eq:sm_tail_induction} holds for some $n\geq 0$.
Consider a site $x$ satisfying $\mathrm{dist}(x,\mathcal C_E)\geq n+1$.
Each nearest neighbor $y$ of $x$ within $\Lambda_L$ then satisfies
\begin{equation}
    \mathrm{dist}(y,\mathcal C_E)
    \geq
    \mathrm{dist}(x,\mathcal C_E)-1
    \geq n.
\end{equation}
The induction hypothesis therefore gives $|\psi_E(y)|\leq 2^{-n}$ for each such neighbor.
At the chain boundaries, the amplitudes outside $\Lambda_L$ are zero and satisfy the same bound.

Since $x\notin\mathcal C_E$, inserting these estimates into Eq.~\eqref{eq:sm_off_resonant_recursion} yields
\begin{align}
    |\psi_E(x)|
    \leq
    \frac{\bar J}{|W_x-E|}
    \left(2^{-n}+2^{-n}\right)
    \leq 2^{-(n+1)}.
\end{align}
This completes the induction.
Taking $n=\mathrm{dist}(x,\mathcal C_E)$ gives the exponential decay bound in Eq.~\eqref{eq:sm_eigenstate_tail}.

\medskip
\noindent
\textit{Width of the resonant region for power-law potentials.---}
We now specialize to $W_x=Fx^\eta$, with $F>0$ and $\eta>0$, and estimate the number of sites in $\mathcal C_E$.
Since $\mathcal C_E$ is a nonempty interval, we define its left and right endpoints by
\begin{equation}
    x_-\coloneqq\min\mathcal C_E,
    \quad
    x_+\coloneqq\max\mathcal C_E.
\end{equation}
Since $\mathcal C_E$ contains all lattice sites from $x_-$ to $x_+$, we have
\begin{equation}
    |\mathcal C_E|=x_+-x_-+1.
    \label{eq:sm_resonant_region_size}
\end{equation}
By the definition of $\mathcal C_E$, both endpoint energies differ from $E$ by at most $4\bar J$. Consequently,
\begin{align}
    F(x_+^\eta-x_-^\eta)
    &=W_{x_+}-W_{x_-}
    \leq |W_{x_+}-E|+|W_{x_-}-E|
    \leq 8\bar J.
    \label{eq:sm_resonant_energy_width}
\end{align}
To convert this energy-width estimate into a spatial-width estimate, we use
\begin{equation}
    x_+^\eta-x_-^\eta
    =
    \eta\int_{x_-}^{x_+}u^{\eta-1}\,du.
    \label{eq:sm_power_law_difference}
\end{equation}
For $\eta\geq 1$, since $u\geq 1$ throughout the integration interval, we have $u^{\eta-1}\geq 1$.
For $0<\eta<1$, the function $u^{\eta-1}$ is decreasing.
Since $u\leq L$, we have $u^{\eta-1}\geq L^{\eta-1}$.
Equation~\eqref{eq:sm_power_law_difference} thus gives
\begin{equation}
    x_+^\eta-x_-^\eta
    \geq
    \eta(x_+-x_-)
    \begin{cases}
        1, & \eta\geq 1,\\
        L^{\eta-1}, & 0<\eta<1.
    \end{cases}
\end{equation}
Combining this lower bound with Eq.~\eqref{eq:sm_resonant_energy_width}, we obtain
\begin{equation}
    x_+-x_-
    \leq
    \frac{8\bar J}{F\eta}
    \begin{cases}
        1, & \eta\geq 1,\\
        L^{1-\eta}, & 0<\eta<1.
    \end{cases}
\end{equation}
Substituting this estimate into Eq.~\eqref{eq:sm_resonant_region_size} proves Eq.~\eqref{eq:sm_resonant_region_width} and completes the proof of Lemma~1.
\end{markedproof}

Notably, neither of the bounds in Lemma~1 requires a strong-field assumption.
While Eq.~\eqref{eq:sm_eigenstate_tail} guarantees exponential decay outside the resonant region, Eq.~\eqref{eq:sm_resonant_region_width} relates the spatial extent of this region to the growth rate of the potential.
For $\eta\geq 1$, the upper bound on the size of the resonant region is independent of the eigenvalue and the chain length.
For $0<\eta<1$, the potential increases more slowly with position.
Although the exponential decay estimate in Eq.~\eqref{eq:sm_eigenstate_tail} remains valid, the upper bound in Eq.~\eqref{eq:sm_resonant_region_width} grows with the chain length.

\subsection{Sharper bounds on eigenstate tails}
\label{sec:sm_sharper_tails}

The exponential bound in Eq.~\eqref{eq:sm_eigenstate_tail} follows from $|W_x-E|>4\bar J$ outside the resonant region, without taking into account how the energy mismatch varies
with position.
Since $W_x$ is strictly increasing, the energy mismatch $|W_x-E|$ increases with the distance from $\mathcal C_E$ along either tail.
By explicitly incorporating this mismatch at each lattice site into the recursion relation in
Eq.~\eqref{eq:sm_eigenstate_recursion}, we obtain sharper bounds on the eigenstate tails.

\begin{proposition}[\textbf{Product bounds on eigenstate tails}]
\label{prop:sm_eigenstate_product}
Under the assumptions of Lemma~1, let $|\psi_E\rangle$ be a normalized eigenstate of $h_L$ with energy $E$.
Denote the endpoints of the resonant region by $x_-=\min\mathcal C_E$ and $x_+=\max\mathcal C_E$.
For $x>x_+$, we have
\begin{equation}
    |\psi_E(x)|
    \leq
    |\psi_E(x_+)|
    \prod_{j=x_++1}^{x}
    \frac{\bar J}{W_j-E-\bar J}.
    \label{eq:sm_right_tail_product}
\end{equation}
Similarly, for $x<x_-$,
\begin{equation}
    |\psi_E(x)|
    \leq
    |\psi_E(x_-)|
    \prod_{j=x}^{x_--1}
    \frac{\bar J}{E-W_j-\bar J}.
    \label{eq:sm_left_tail_product}
\end{equation}
\end{proposition}

\begin{markedproof}{Proposition~S.1}
We use the recursion relation in Eq.~\eqref{eq:sm_eigenstate_recursion} and the open boundary
conditions $\psi_E(0)=\psi_E(L+1)=0$.
The key observation is that the magnitudes of the eigenstate amplitudes are nonincreasing along either tail away from the resonant region.
Starting from the chain boundaries, we establish this monotonicity by induction and derive a bound relating the amplitudes at neighboring sites.
Successive application of this bound yields the desired product bounds.

\medskip
\noindent
\textit{Right tail.---}
Suppose $x_+<L$.
By the definition of $\mathcal C_E$ and the strict monotonicity of $W_x$, we have $W_j-E>4\bar J$ for all $j>x_+$.
We proceed by induction from the right boundary toward the resonant region, starting with
$|\psi_E(L+1)|=0\leq|\psi_E(L)|$.
Assuming that $|\psi_E(j+1)|\leq|\psi_E(j)|$ at a site $j>x_+$, Eq.~\eqref{eq:sm_eigenstate_recursion} then gives
\begin{align}
    \left(W_j-E\right)|\psi_E(j)|
    &\leq
    \bar J\bigl(
        |\psi_E(j-1)|+|\psi_E(j+1)|
    \bigr)\nonumber\\
    &\leq
    \bar J\bigl(
        |\psi_E(j-1)|+|\psi_E(j)|
    \bigr).
\end{align}
It follows that
\begin{equation}
    |\psi_E(j)|
    \leq
    \frac{\bar J}{W_j-E-\bar J}
    |\psi_E(j-1)|.
    \label{eq:sm_right_tail_step}
\end{equation}
Since $W_j-E>4\bar J$, the denominator is positive, and the factor on the right-hand side is smaller than $1/3$.
In particular, $|\psi_E(j)|\leq|\psi_E(j-1)|$, which supplies the induction hypothesis for the next site $j-1$.
Starting at $j=L$ and proceeding to $j=x_++1$, we thus obtain Eq.~\eqref{eq:sm_right_tail_step} at every site of the right tail.
Iterating Eq.~\eqref{eq:sm_right_tail_step} from $x$ to $x_++1$, we obtain the product bound in Eq.~\eqref{eq:sm_right_tail_product}.

\medskip
\noindent
\textit{Left tail.---}
Suppose $x_->1$.
By the definition of $\mathcal C_E$ and the strict monotonicity of $W_x$, we have $E-W_j>4\bar J$ for all $j<x_-$.
Similarly, we proceed by induction from the left boundary toward the resonant region, starting with $|\psi_E(0)|=0\leq|\psi_E(1)|$.
Assuming that $|\psi_E(j-1)|\leq|\psi_E(j)|$ at a site $j<x_-$, Eq.~\eqref{eq:sm_eigenstate_recursion} then gives
\begin{align}
    \left(E-W_j\right)|\psi_E(j)|
    &\leq
    \bar J\bigl(
        |\psi_E(j-1)|+|\psi_E(j+1)|
    \bigr)
    \nonumber\\
    &\leq
    \bar J\bigl(
        |\psi_E(j)|+|\psi_E(j+1)|
    \bigr).
\end{align}
Rearranging this inequality, we obtain
\begin{equation}
    |\psi_E(j)|
    \leq
    \frac{\bar J}{E-W_j-\bar J}
    |\psi_E(j+1)|.
    \label{eq:sm_left_tail_step}
\end{equation}
Again, the factor is smaller than $1/3$, so that $|\psi_E(j)|\leq|\psi_E(j+1)|$.
This supplies the induction hypothesis for the next site $j+1$.
Iterating from $j=1$ to $j=x_--1$ gives Eq.~\eqref{eq:sm_left_tail_step} throughout the left tail.
By repeatedly applying this inequality from $x$ to $x_--1$, we obtain the product bound in Eq.~\eqref{eq:sm_left_tail_product}.
\end{markedproof}

Each factor in Eqs.~\eqref{eq:sm_right_tail_product} and \eqref{eq:sm_left_tail_product} is smaller than $1/3$ and decreases as the energy mismatch increases.
For $x\notin\mathcal C_E$, let $n=\mathrm{dist}(x,\mathcal C_E)$.
Since the corresponding product contains exactly $n$ factors and $|\psi_E(x_\pm)|\leq1$, we obtain $|\psi_E(x)|\leq3^{-n}$, which improves the exponential bound $2^{-n}$ in Eq.~\eqref{eq:sm_eigenstate_tail}.
Importantly, the product bounds retain the increasing energy mismatch along the tails and can
yield decay faster than exponential.

For the power-law potential $W_x=Fx^\eta$ with $F>0$ and $\eta>0$, the same argument used to derive Eq.~\eqref{eq:sm_resonant_region_width} gives a lower bound on the potential difference between neighboring sites:
\begin{equation}
    W_{j+1}-W_j\geq g_L,
    \quad
    g_L\coloneqq F\eta
    \begin{cases}
        1, & \eta\geq1,\\
        L^{\eta-1}, & 0<\eta<1,
    \end{cases}
    \label{eq:sm_min_potential_increment}
\end{equation}
for $1\leq j<L$.
At the first site outside the resonant region, the energy mismatch is already larger than $4\bar J$. It grows by at least $g_L$ at each subsequent site along either tail.
In particular, for $k\geq1$ and sites within $\Lambda_L$,
\begin{align}
    W_{x_++k}-E
    &>4\bar J+(k-1)g_L,\\
    E-W_{x_--k}
    &>4\bar J+(k-1)g_L.
\end{align}
Substituting $W_{x_++k}-E>4\bar J+(k-1)g_L$ and $E-W_{x_--k}>4\bar J+(k-1)g_L$ into Eqs.~\eqref{eq:sm_right_tail_product} and \eqref{eq:sm_left_tail_product}, respectively, and using $|\psi_E(x_\pm)|\leq1$, we obtain, for $n=\mathrm{dist}(x,\mathcal C_E)\geq1$,
\begin{align}
    |\psi_E(x)|
    \leq
    \prod_{k=1}^{n}
    \frac{\bar J}{3\bar J+(k-1)g_L}
    \leq
    \frac{1}{3}
    \prod_{k=2}^{n}
    \frac{\bar J}{(k-1)g_L}
    =
    \frac{1}{3}
    \frac{(\bar J/g_L)^{n-1}}{(n-1)!}.
    \label{eq:sm_factorial_tail}
\end{align}

For $\eta\geq1$, we have $g_L=F\eta$.
The factorial upper bound in Eq.~\eqref{eq:sm_factorial_tail} is therefore independent of the eigenvalue and the chain length.
At fixed $F$, $\eta$, and $\bar J$, Stirling's formula gives $-n\log n+O(n)$ for the logarithm of this upper bound as $n$ increases.
This is faster than exponential decay in the distance from $\mathcal C_E$.
In particular, for the linear Stark potential ($\eta=1$), the factorial bound holds for every $F>0$.
For $0<\eta<1$, the lower bound $g_L$ decreases with increasing chain length.
Although the product bounds remain valid, the present argument does not yield a factorial bound independent of the chain length.

\begin{figure}[t]
    \centering
        \includegraphics[width=0.78\linewidth]{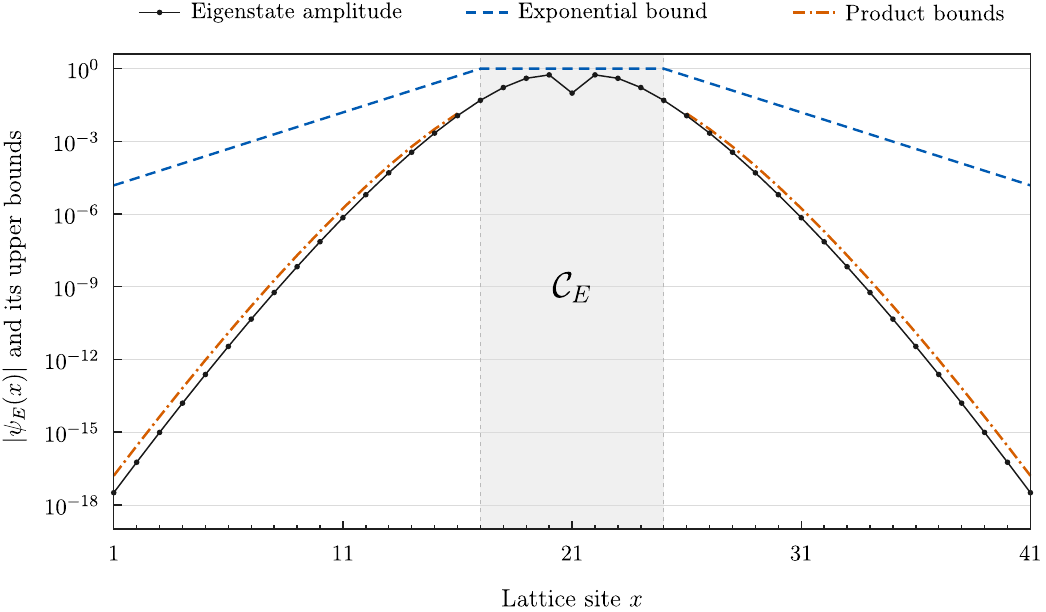}
    \caption{Comparison of the exponential and product bounds on eigenstate tails for an open Stark chain of $L=41$ sites with $W_x=Fx$, uniform hopping $J_x=-J$ ($J=\bar J>0$), and $F/J=0.9$.
    Black circles show the amplitude $|\psi_E(x)|$ of the normalized eigenstate with $E/J=18.9$ on a logarithmic scale.
    The shaded interval marks the resonant region $\mathcal C_E=\{17,\ldots,25\}$.
    The blue dashed line shows the exponential bound $2^{-\operatorname{dist}(x,\mathcal C_E)}$ in Eq.~\eqref{eq:sm_eigenstate_tail}.
    In contrast, the product bounds for the left and right tails [orange dash-dotted lines, Eqs.~\eqref{eq:sm_left_tail_product} and \eqref{eq:sm_right_tail_product}, respectively] provide substantially sharper estimates.}\label{fig:sm_eigenstate_tail_bounds}
\end{figure}

Figure~\ref{fig:sm_eigenstate_tail_bounds} compares the eigenstate amplitude $|\psi_E(x)|=|\langle x|\psi_E\rangle|$ with the exponential bound in Eq.~\eqref{eq:sm_eigenstate_tail} and the product bounds in Eqs.~\eqref{eq:sm_left_tail_product} and \eqref{eq:sm_right_tail_product} for a linear Stark potential.
The product bounds provide substantially tighter estimates of the eigenstate tails, consistent with the factorial upper bound in Eq.~\eqref{eq:sm_factorial_tail}.

We note that the central dip in Fig.~\ref{fig:sm_eigenstate_tail_bounds} reflects the internal structure of the Wannier--Stark eigenstate.
For the corresponding infinite chain, the amplitudes are $\psi_E(x)=\mathrm{J}_{x-21}(2J/F)$, where $\mathrm{J}_n$ is the Bessel function of the first kind.
At $F/J=0.9$, this gives $|\psi_E(21)|\simeq0.098$ and $|\psi_E(20)|=|\psi_E(22)|\simeq0.553$, in agreement with the finite-chain calculation.
Localization constrains the tails outside $\mathcal C_E$ but does not require the amplitude to attain its maximum at the center.

\subsection{Uniform bound on the free Stark propagator}
\label{sec:sm_free_propagator}

Having established the spatial decay of individual eigenstates, we now consider its implications for single-particle dynamics.
For the linear Stark potential with uniform hopping, we show that the propagation amplitude between two sites decays exponentially with their separation, uniformly in time and chain length.

To this end, we specialize Eq.~\eqref{eq:sm_single_particle_hamiltonian} to $W_x=Fx$ and $J_x=-J$, obtaining
\begin{equation}
    h_L
    =
    -J\sum_{x=1}^{L-1}
    \left(
        |x+1\rangle\langle x|+\mathrm{H.c.}
    \right)
    +
    F\sum_{x=1}^{L}
    x|x\rangle\langle x|,
    \label{eq:sm_linear_stark_hamiltonian}
\end{equation}
where $F>0$ and $J\in\mathbb R$.
Here, $h_L$ is the single-particle restriction of the noninteracting Hamiltonian $H_{0,L}$ in Eq.~(10) of the main text. We define the propagation amplitude from site $y$ to site $x$ at time $t$ by
\begin{equation}
    u_{xy}^{(L)}(t)
    \coloneqq
    \langle x|e^{-ith_L}|y\rangle.
    \label{eq:sm_free_propagator}
\end{equation}

\begin{proposition}[\textbf{Uniform bound on the free Stark propagator}]
\label{prop:sm_free_propagator}
For the single-particle Hamiltonian in Eq.~\eqref{eq:sm_linear_stark_hamiltonian}, there exist constants $C_0,\mu>0$ depending only on $F$ and $J$ such that
\begin{equation}
    |u_{xy}^{(L)}(t)|
    \leq
    C_0 e^{-\mu|x-y|}
    \label{eq:sm_free_propagator_bound}
\end{equation}
for all $L\geq1$, $x,y\in\Lambda_L$, and $t\in\mathbb R$.
\end{proposition}

\begin{markedproof}{Proposition~S.2}
For $J=0$, the Hamiltonian is diagonal in the site basis, and $u_{xy}^{(L)}(t)=e^{-iFxt}\delta_{xy}$, so Eq.~\eqref{eq:sm_free_propagator_bound} holds.
In the following, we assume $J\neq0$ and set $\bar J=|J|$ in Lemma~1.

\medskip
\noindent
\textit{Step 1: Relating the eigenvalues to the on-site potential.---}
Let $T_L$ denote the hopping term in Eq.~\eqref{eq:sm_linear_stark_hamiltonian}.
Since
\begin{equation}
    \left\|
        \sum_{x=1}^{L-1}|x+1\rangle\langle x|
    \right\|
    \leq1,
\end{equation}
the operator norm of $T_L$ satisfies
\begin{equation}
    \|T_L\|\leq2|J|.
    \label{eq:sm_stark_hopping_norm}
\end{equation}

Let $E_1\leq E_2\leq\cdots\leq E_L$ denote the eigenvalues of $h_L$, counted with multiplicity.
The corresponding orthonormal eigenstates $\{|\psi_j\rangle\}_{j=1}^{L}$ satisfy $h_L|\psi_j\rangle=E_j|\psi_j\rangle$.

In the absence of hopping, the ordered eigenvalues are $F,2F,\ldots,LF$.
Since $T_L$ is self-adjoint and $\|T_L\|\leq2|J|$, we have
\begin{equation}
    \widehat W_L-2|J|\mathbb{I}
    \leq h_L
    \leq \widehat W_L+2|J|\mathbb{I},
\end{equation}
where $\widehat W_L=F\sum_{x=1}^{L}x|x\rangle\langle x|$.
By the min--max principle, the ordered eigenvalues obey the same inequalities. Thus,
\begin{equation}
    |E_j-Fj|\leq2|J|,
    \quad j=1,\ldots,L,
    \label{eq:sm_stark_spectral_shift}
\end{equation}
which shows that the eigenvalue shifts induced by hopping are bounded independently of the chain length.

\medskip
\noindent
\textit{Step 2: Spatial decay of the eigenstates.---}
By the definition of the resonant region in Eq.~\eqref{eq:sm_resonant_region}, every site
$z\in\mathcal C_{E_j}$ satisfies
\begin{equation}
    |Fz-E_j|\leq4|J|.
\end{equation}
Combining this inequality with Eq.~\eqref{eq:sm_stark_spectral_shift}, we obtain
\begin{align}
    F|z-j|
    =
    |Fz-Fj|
    \leq
    |Fz-E_j|+|E_j-Fj|
    \leq6|J|.
\end{align}
Hence, the resonant region associated with $E_j$ satisfies
\begin{equation}
    \mathcal C_{E_j}
    \subseteq
    \left\{
        z\in\Lambda_L:
        |z-j|\leq\frac{6|J|}{F}
    \right\}.
    \label{eq:sm_stark_resonant_region}
\end{equation}
The resonant region of the $j$-th eigenstate lies within a fixed distance $6|J|/F$ of site $j$.

For any $x\in\Lambda_L$ and $z\in\mathcal C_{E_j}$, the triangle inequality gives
\begin{equation}
    |x-z|
    \geq
    |x-j|-|z-j|
    \geq
    |x-j|-\frac{6|J|}{F}.
\end{equation}
Taking the minimum over $z\in\mathcal C_{E_j}$ yields
\begin{equation}
    \mathrm{dist}(x,\mathcal C_{E_j})
    \geq
    |x-j|-\frac{6|J|}{F}.
    \label{eq:sm_stark_resonant_distance}
\end{equation}

Applying the eigenstate decay estimate in Eq.~\eqref{eq:sm_eigenstate_tail}, we therefore obtain
\begin{align}
    |\langle x|\psi_j\rangle|
    \leq
    2^{-\mathrm{dist}(x,\mathcal C_{E_j})}
    \leq
    2^{\frac{6|J|}{F}}\,2^{-|x-j|}.
    \label{eq:sm_stark_eigenstate_decay}
\end{align}
This estimate controls the spatial decay of each eigenstate away from its associated site $j$.

\medskip
\noindent
\textit{Step 3: Bounding the propagation amplitude.---}
Using the spectral decomposition of $h_L$, we write the propagation amplitude in Eq.~\eqref{eq:sm_free_propagator} as
\begin{equation}
    u_{xy}^{(L)}(t)
    =
    \sum_{j=1}^{L}
    e^{-itE_j}
    \langle x|\psi_j\rangle
    \langle\psi_j|y\rangle.
    \label{eq:sm_propagator_spectral_decomposition}
\end{equation}
Since $|e^{-itE_j}|=1$ for all $t\in\mathbb R$, the triangle inequality gives
\begin{equation}
    |u_{xy}^{(L)}(t)|
    \leq
    \sum_{j=1}^{L}
    |\langle x|\psi_j\rangle|
    |\langle y|\psi_j\rangle|.
    \label{eq:sm_propagator_eigenstate_overlap}
\end{equation}
Substituting Eq.~\eqref{eq:sm_stark_eigenstate_decay} into Eq.~\eqref{eq:sm_propagator_eigenstate_overlap}, we obtain
\begin{equation}
    |u_{xy}^{(L)}(t)|
    \leq
    2^{\frac{12|J|}{F}}
    \sum_{j=1}^{L}
    2^{-|x-j|-|y-j|}.
    \label{eq:sm_propagator_spatial_sum}
\end{equation}

Using the triangle inequality $|x-j|+|y-j|\geq|x-y|$, we extract a spatial decay factor from the sum as follows:
\begin{align}
    \sum_{j=1}^{L}2^{-|x-j|-|y-j|}
    &\leq
    2^{-\frac{|x-y|}{2}}
    \sum_{j=1}^{L}
    2^{-\frac{|x-j|}{2}}
    2^{-\frac{|y-j|}{2}}
    \nonumber\\
    &\leq
    2^{-\frac{|x-y|}{2}}
    \sqrt{\sum_{j=1}^{L}2^{-|x-j|}}
    \sqrt{\sum_{j=1}^{L}2^{-|y-j|}},
    \label{eq:sm_propagator_convolution}
\end{align}
where the last inequality follows from the Cauchy--Schwarz inequality. Both sums in the last line are bounded by the same convergent geometric series.
In particular,
\begin{equation}
    \sum_{j=1}^{L}2^{-|x-j|}
    \leq
    \sum_{m\in\mathbb Z}2^{-|m|}
    =
    1+2\sum_{m=1}^{\infty}2^{-m}
    =
    3,
\end{equation}
and the same bound holds for the sum over $|y-j|$.
Combining these estimates with Eqs.~\eqref{eq:sm_propagator_spatial_sum} and \eqref{eq:sm_propagator_convolution}, we arrive at
\begin{equation}
    |u_{xy}^{(L)}(t)|
    \leq
    3\cdot2^{\frac{12|J|}{F}}
    2^{-\frac{|x-y|}{2}}.
    \label{eq:sm_propagator_explicit_bound}
\end{equation}
This proves Eq.~\eqref{eq:sm_free_propagator_bound} with
\begin{equation}
    C_0=3\cdot2^{\frac{12|J|}{F}},
    \quad
    \mu=\frac{\ln 2}{2},
    \label{eq:sm_free_propagator_constants}
\end{equation}
both independent of $t$, $L$, $x$, and $y$.
\end{markedproof}

Equation~\eqref{eq:sm_free_propagator_bound} establishes dynamical localization in the single-particle setting: the propagation amplitude between distant sites remains exponentially suppressed at all times.
The proof applies directly to finite chains with open boundary conditions and does not require an equally spaced energy spectrum.

Notably, the bound holds for any $F>0$, without a strong-field assumption.
The prefactor $C_0$ in Eq.~\eqref{eq:sm_free_propagator_constants} increases as the field becomes weaker at fixed nonzero $J$. In Sec.~\ref{sec:sm_low_density}, we use Eq.~\eqref{eq:sm_free_propagator_bound} to bound the expected number of occupied nearest-neighbor bonds under the noninteracting dynamics for initially separated fermions, which is a key step in the proof of Theorem~3.

\section{Multiparticle Stark confinement}
\label{sec:sm_confinement}

We now turn to interacting fermions and prove the multiparticle confinement bounds stated in Theorem~2 of the main text.
Unlike the single-particle analysis in Sec.~\ref{sec:sm_single_particle}, our multiparticle treatment relies on the relation between the Stark energy and the total dipole.
This relation, together with the boundedness of the hopping and interaction terms, allows us to establish quantitative bounds on the overlaps between energy and dipole spectral subspaces, provided that the allowed dipole changes are restricted to a finite range.
Energy conservation then enables us to bound dipole transfer uniformly in time.
On the half-line, any configuration with a particle far from the left boundary necessarily has a large total dipole.
This geometric property allows us to translate bounds on dipole transfer into spatial confinement of interacting particles.

\subsection{Hamiltonian and assumptions}
\label{sec:sm_confinement_setup}

We consider a fixed number $N\geq1$ of spinless fermions on the half-line $\mathbb N_0=\{0,1,2,\ldots\}$.
An occupation-number basis state is specified by the ordered particle positions $\boldsymbol{x}=(x_1,\ldots,x_N)$ satisfying
\begin{equation}
    0\leq x_1<x_2<\cdots<x_N.
    \label{eq:sm_ordered_particle_positions}
\end{equation}
The strict inequalities follow from the Pauli exclusion principle, which allows at most one spinless fermion at each site. We define the configuration space
\begin{equation}
    \mathcal X_N
    \coloneqq
    \left\{
        \boldsymbol{x}\in\mathbb N_0^N:
        0\leq x_1<\cdots<x_N
    \right\},
    \label{eq:sm_configuration_space}
\end{equation}
so that the $N$-particle Hilbert space is $\mathcal H_N=\ell^2(\mathcal X_N)$, with orthonormal basis $\{|\boldsymbol{x}\rangle:\boldsymbol{x}\in\mathcal X_N\}$.

We write $c_x$ for the fermion annihilation operator at site $x$, with $n_x=c_x^\dagger c_x$ representing the local occupation.
Following the main text, we define the total dipole restricted to the $N$-particle sector as
\begin{equation}
    D_N=\sum_{x\geq0}x n_x.
    \label{eq:sm_total_dipole}
\end{equation}
Its action on the occupation-number basis is given by
\begin{equation}
    D_N|\boldsymbol{x}\rangle
    =
    \left(\sum_{j=1}^{N}x_j\right)
    |\boldsymbol{x}\rangle.
    \label{eq:sm_dipole_action}
\end{equation}
Thus, $D_N$ is a self-adjoint multiplication operator on $\mathcal H_N$ with domain
\begin{equation}
    \operatorname{Dom}(D_N)
    =
    \left\{
        |\psi\rangle\in\mathcal H_N:
        \sum_{\boldsymbol{x}\in\mathcal X_N}
        \left(\sum_{j=1}^{N}x_j\right)^2
        |\langle\boldsymbol{x}|\psi\rangle|^2
        <\infty
    \right\}.
    \label{eq:sm_dipole_domain}
\end{equation}

Since the particle positions satisfy $x_j\geq j-1$, the minimum
possible value of the total dipole is
\begin{equation}
    \min\sigma(D_N)
    =
    \sum_{j=1}^{N}(j-1)
    =
    \frac{N(N-1)}{2},
    \label{eq:sm_minimum_dipole}
\end{equation}
which is attained when the particles occupy the leftmost $N$ sites, $0,\ldots,N-1$.
To measure the total dipole relative to its minimum value, we introduce the excess dipole
\begin{equation}
    \mathcal D_N
    \coloneqq
    D_N-\frac{N(N-1)}{2}\mathbb{I}
    \geq0.
    \label{eq:sm_excess_dipole}
\end{equation}
The operators $D_N$ and $\mathcal D_N$ have the same domain, and their difference is a scalar multiple of the identity.

For the linear Stark potential $W_x=Fx$ with $F>0$, the Hamiltonian restricted to the $N$-particle sector, after subtracting the constant energy $FN(N-1)/2$, takes the form
\begin{equation}
    H_N=F\mathcal D_N+K_N,
    \label{eq:sm_multiparticle_hamiltonian}
\end{equation}
as in Eq.~(5) of the main text.
Here, $K_N$ contains the hopping and interaction terms and is assumed to be bounded and self-adjoint on $\mathcal H_N$.
Since $K_N$ is a bounded self-adjoint perturbation of $F\mathcal D_N$, the Hamiltonian $H_N$ is self-adjoint on $\operatorname{Dom}(\mathcal D_N)$.
The subtracted energy constant contributes only a global phase to the time evolution and hence does not affect transition probabilities within the $N$-particle sector.

Following Eq.~(6) of the main text, we decompose $K_N$ into components according to the amount of dipole they transfer, assuming that only finitely many dipole changes are allowed:
\begin{equation}
    K_N
    =
    \sum_{|q|\leq q_{\max}}K_N^{(q)},
    \quad
    [\mathcal D_N,K_N^{(q)}]
    =
    qK_N^{(q)},
    \label{eq:sm_dipole_decomposition}
\end{equation}
where $q\in\mathbb Z$ and $q_{\max}$ is a finite nonnegative integer.
The commutator relation is understood on finite linear combinations of occupation-number basis states, which are mapped into $\operatorname{Dom}(\mathcal D_N)$ by each $K_N^{(q)}$.
Each component $K_N^{(q)}$ is bounded and satisfies
\begin{equation}
    \left(K_N^{(q)}\right)^\dagger
    =
    K_N^{(-q)},
    \quad
    \kappa_{N,q}
    \coloneqq
    \left\|K_N^{(q)}\right\|
    <\infty.
    \label{eq:sm_dipole_component_norm}
\end{equation}
At fixed $N$, both $q_{\max}$ and $\kappa_{N,q}$ are independent of the spatial cutoff introduced below.

To clarify the physical meaning of Eq.~\eqref{eq:sm_dipole_decomposition}, we consider a state $|\psi\rangle$ with a definite excess dipole $d$.
Since all particle positions are nonnegative integers, each eigenspace of $\mathcal D_N$ is spanned by finitely many occupation-number basis states.
Consequently, the commutator relation in Eq.~\eqref{eq:sm_dipole_decomposition} applies to every state in this eigenspace.
For $\mathcal D_N|\psi\rangle=d|\psi\rangle$, we have
\begin{align}
    \mathcal D_N K_N^{(q)}|\psi\rangle
    =
    \left(
        K_N^{(q)}\mathcal D_N
        +qK_N^{(q)}
    \right)|\psi\rangle
    =
    (d+q)K_N^{(q)}|\psi\rangle.
    \label{eq:sm_dipole_transfer_action}
\end{align}
Thus, whenever $K_N^{(q)}|\psi\rangle$ is nonzero, it belongs to the sector with excess dipole $d+q$.
Since the Stark energy is proportional to the excess dipole up to an additive constant, such a process changes the Stark energy by $Fq$.
In particular, $q\neq0$ describes processes that change the total dipole, whereas $q=0$ describes processes that preserve it.

For example, in the standard nearest-neighbor Stark chain with density--density interactions, these components are
\begin{align}
    K_N^{(+1)}
    =
    -J\sum_{x\geq0}c_{x+1}^\dagger c_x,
    \quad
    K_N^{(-1)}
    =
    -J\sum_{x\geq0}c_x^\dagger c_{x+1},
    \quad
    K_N^{(0)}
    =
    V\sum_{x\geq0}n_xn_{x+1},
    \label{eq:sm_dipole_components_example}
\end{align}
where all operators are restricted to the $N$-particle sector and $J,V\in\mathbb R$.
A hop by one site to the right or left changes the total
dipole by $+1$ or $-1$, respectively, while the interaction
term leaves all particle positions unchanged.
In the occupation-number basis, each row and column of
$K_N^{(\pm1)}$ contains at most $N$ nonzero matrix elements,
each of magnitude $|J|$.
Moreover, an $N$-particle configuration contains at most
$N-1$ occupied nearest-neighbor bonds.
Applying the Schur test to the hopping terms and using
the diagonal form of the interaction term, we obtain
\begin{equation}
    \kappa_{N,\pm1}\leq N|J|,
    \quad
    \kappa_{N,0}\leq(N-1)|V|.
    \label{eq:sm_dipole_component_norm_example}
\end{equation}
Thus, the standard nearest-neighbor Stark chain satisfies the assumptions in Eqs.~\eqref{eq:sm_dipole_decomposition} and \eqref{eq:sm_dipole_component_norm} with $q_{\max}=1$.

To quantify dipole transfer, we define the spectral projector
\begin{equation}
    P_{N,\leq M_0}
    \coloneqq
    \mathbf 1_{[0,M_0]}(\mathcal D_N),
    \quad M_0\geq0,
    \label{eq:sm_initial_dipole_projector}
\end{equation}
where $\mathbf{1}_{\mathcal{I}}(\mathcal D_N)$ denotes the spectral projector of $\mathcal D_N$ onto an interval $\mathcal{I}\subseteq\mathbb R$.
The range of $P_{N,\leq M_0}$ consists of states supported on configurations whose excess dipole does not exceed $M_0$.
Since only finitely many configurations on the half-line satisfy this constraint, the range of $P_{N,\leq M_0}$ is finite dimensional.

\begin{figure}[t]
    \centering
        \includegraphics[width=0.48\linewidth]{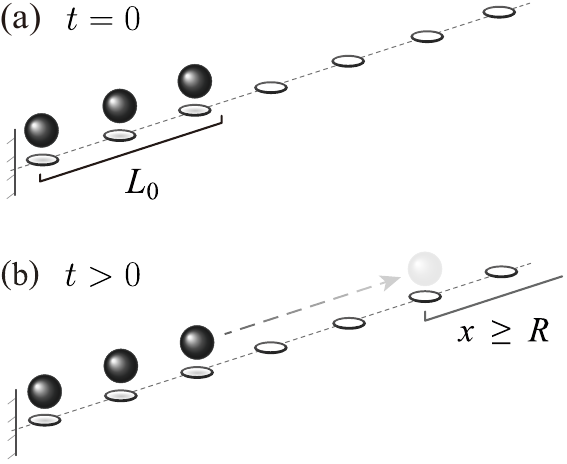}
    \caption{Multiparticle confinement in a linear Stark potential on the half-line.
    (a) At $t=0$, a fixed number $N$ of interacting fermions are supported in $0\le x<L_0$ (three shown).
    (b) The dashed arrow and faded sphere indicate a possible detection in $x\ge R$ at $t>0$.
    The probability of finding at least one fermion in this region is exponentially small for large $R$, uniformly in time [Eq.~\eqref{eq:sm_particle_confinement_bound}].
    For $R\ge N-1$, the minimum excess dipole among configurations with a particle at or beyond $R$ is $R-(N-1)$, attained when one fermion occupies site $R$, and the remaining $N-1$ fermions occupy the leftmost sites. Adapted from Fig.~1(b) of the main text.}
    \label{fig:sm_multiparticle_confinement}
\end{figure}

In particular, if all $N$ particles initially lie in $\{0,\ldots,L_0-1\}$ with $L_0\ge N$ [Fig.~\ref{fig:sm_multiparticle_confinement}(a)], their total dipole is largest when they occupy the $N$ rightmost sites of this interval.
The corresponding maximum excess dipole is
\begin{align}
    \max_{\substack{\boldsymbol{x}\in\mathcal X_N\\x_N<L_0}}
    \left(
        \sum_{j=1}^{N}x_j-\frac{N(N-1)}{2}
    \right)
    =
    \sum_{j=1}^{N}(L_0-N+j-1)
    -\frac{N(N-1)}{2}
    =
    N(L_0-N).
    \label{eq:sm_initial_maximum_excess_dipole}
\end{align}
Thus, for initial states supported on this interval, we may choose $M_0=N(L_0-N)$ in the definition of $P_{N,\leq M_0}$.

To quantify spatial confinement, we introduce the projector $Q_R$ for $R\in\mathbb N_0$:
\begin{equation}
    Q_R
    \coloneqq
    \sum_{\substack{
        \boldsymbol{x}\in\mathcal X_N\\
        x_N\geq R
    }}
    |\boldsymbol{x}\rangle\langle\boldsymbol{x}|,
    \label{eq:sm_particle_leakage_projector}
\end{equation}
where the sum converges in the strong operator topology.
The operator $Q_R$ projects onto configurations with at least one particle at or beyond site $R$.
For a normalized initial state $|\psi\rangle$, the probability of finding at least one particle in this region at time $t$ is $\left\|Q_R e^{-itH_N}|\psi\rangle\right\|^2$.

Maximizing this probability over all normalized initial states in the range of $P_{N,\leq M_0}$ gives
\begin{equation}
    \left\|
        Q_R e^{-itH_N}P_{N,\leq M_0}
    \right\|^2.
    \label{eq:sm_maximum_leakage_probability}
\end{equation}

Finally, following Eq.~(7) of the main text, we define
\begin{equation}
    \Gamma_N(s)
    \coloneqq
    \exp\left[
        \int_0^s du
        \sum_{|q|\leq q_{\max}}
        e^{Fqu}\kappa_{N,q}
    \right],
    \quad s>0,
    \label{eq:sm_gamma_N}
\end{equation}
where $s$ is an auxiliary parameter used to compare the spectral subspaces of $H_N$ and $\mathcal D_N$.
Since $q_{\max}$ and $\kappa_{N,q}$ are finite, $\Gamma_N(s)$ is well defined for every $s>0$ and, at fixed $N$, is independent of the spatial cutoff.
This factor enters both the dipole-transfer bound and the resulting particle-confinement bound in Theorem~2.

\subsection{Proof of Theorem 2}
\label{sec:sm_confinement_proof}

\begin{maintheoremtwo}[\textbf{Multiparticle Stark confinement}]
Under the assumptions in Sec.~\ref{sec:sm_confinement_setup}, the following dipole-transfer bound holds for all $s>0$ and $0\leq M_0<M_1$:
\begin{equation}
    \sup_{t\in\mathbb R}
    \left\|
        \mathbf 1_{[M_1,\infty)}(\mathcal D_N)
        e^{-itH_N}P_{N,\leq M_0}
    \right\|
    \leq
    \min\left\{
        1,\,
        2\Gamma_N(s)
        e^{-\frac{sF(M_1-M_0)}{2}}
    \right\}.
    \label{eq:sm_dipole_transfer_bound}
\end{equation}
Consequently, for $R\in\mathbb N_0$ with $R>N-1+M_0$, we have
\begin{equation}
    \sup_{t\in\mathbb R}
    \left\|
        Q_R e^{-itH_N}P_{N,\leq M_0}
    \right\|^2
    \leq
    \min\left\{
        1,\,
        4\Gamma_N(s)^2
        e^{-sF[R-(N-1)-M_0]}
    \right\}.
    \label{eq:sm_particle_confinement_bound}
\end{equation}
\end{maintheoremtwo}

\begin{markedproof}{Theorem~2}
Following Appendix~A of the End Matter, the proof proceeds in three steps.
First, we establish bounds on the overlaps between energy and dipole spectral subspaces at a finite spatial cutoff.
Next, we combine these bounds with energy conservation to uniformly control dipole transfer over time.
Finally, we remove the spatial cutoff and use the half-line geometry to convert the dipole-transfer bound into the particle-confinement bound.

\subsubsection{Comparing energy and dipole spectral subspaces}
\label{sec:sm_energy_dipole_comparison}

We first restrict the system to a finite interval $\{0,\ldots,L-1\}$ with an integer $L\geq N$.
Let $\Pi_L$ be the orthogonal projector onto configurations with all $N$ particles in this interval,
\begin{equation}
    \Pi_L
    =
    \sum_{\substack{
        \boldsymbol{x}\in\mathcal X_N\\
        x_N<L
    }}
    |\boldsymbol{x}\rangle\langle\boldsymbol{x}|.
    \label{eq:sm_spatial_cutoff}
\end{equation}
On the finite-dimensional range of $\Pi_L$, we define
\begin{equation}
    D=\Pi_L\mathcal D_N\Pi_L,
    \quad
    K=\Pi_LK_N\Pi_L,
    \quad
    H=FD+K.
    \label{eq:sm_finite_confinement_hamiltonian}
\end{equation}
For notational simplicity, the dependence of $D$, $K$, and $H$ on $L$ is left implicit.
Throughout the finite-volume analysis, $\mathbb{I}$ denotes the identity operator on the range of $\Pi_L$.

Projecting the decomposition in Eq.~\eqref{eq:sm_dipole_decomposition} onto this subspace, we obtain
\begin{equation}
    K
    =
    \sum_{|q|\leq q_{\max}}K^{(q)},
    \quad
    K^{(q)}=\Pi_LK_N^{(q)}\Pi_L.
    \label{eq:sm_finite_dipole_decomposition}
\end{equation}
Since $\Pi_L$ and $\mathcal D_N$ are both diagonal in the occupation-number basis, we have $[\Pi_L,\mathcal D_N]=0$.
Moreover, every state in the range of $\Pi_L$ is a finite linear combination of occupation-number basis states.
Thus, the dipole-transfer relation in Eq.~\eqref{eq:sm_dipole_decomposition} is preserved
under the projection:
\begin{align}
    [D,K^{(q)}]
    =
    \Pi_L[\mathcal D_N,K_N^{(q)}]\Pi_L
    =
    qK^{(q)}.
    \label{eq:sm_finite_dipole_commutator}
\end{align}
Furthermore, compression by an orthogonal projector cannot increase the operator norm, so that
\begin{equation}
    \left\|K^{(q)}\right\|
    \leq
    \left\|K_N^{(q)}\right\|
    =
    \kappa_{N,q}.
    \label{eq:sm_finite_dipole_component_norm}
\end{equation}

To compare the spectral subspaces of $H$ and $D$, we introduce the operator
\begin{equation}
    G(s)=e^{sH}e^{-sFD},
    \quad s\geq0.
    \label{eq:sm_energy_dipole_intertwiner}
\end{equation}
Its inverse is given by
\begin{equation}
    G(s)^{-1}=e^{sFD}e^{-sH}.
    \label{eq:sm_energy_dipole_intertwiner_inverse}
\end{equation}
Since the spatial cutoff will eventually be removed, we need bounds on the norms of $G(s)$ and $G(s)^{-1}$ that are independent of $L$.
We establish such bounds without relying on the norms of $H$ and $D$, which grow with $L$.

For this purpose, we define
\begin{equation}
    \widetilde K(s)
    =
    e^{sFD}Ke^{-sFD}.
    \label{eq:sm_transformed_interaction}
\end{equation}
The commutator relation in Eq.~\eqref{eq:sm_finite_dipole_commutator} gives
\begin{align}
    \frac{d}{ds}
    \left(
        e^{sFD}K^{(q)}e^{-sFD}
    \right)
    =
    F e^{sFD}[D,K^{(q)}]e^{-sFD}
    =
    Fq\,e^{sFD}K^{(q)}e^{-sFD}.
    \label{eq:sm_dipole_component_derivative}
\end{align}
Solving this differential equation with the initial value $K^{(q)}$ at $s=0$, we obtain
\begin{equation}
    e^{sFD}K^{(q)}e^{-sFD}
    =
    e^{Fqs}K^{(q)}.
    \label{eq:sm_dipole_component_exponential}
\end{equation}
Substituting Eqs.~\eqref{eq:sm_finite_dipole_decomposition} and \eqref{eq:sm_dipole_component_exponential} into Eq.~\eqref{eq:sm_transformed_interaction} yields
\begin{equation}
    \widetilde K(s)
    =
    \sum_{|q|\leq q_{\max}}
    e^{Fqs}K^{(q)}.
    \label{eq:sm_transformed_interaction_decomposition}
\end{equation}
Using Eq.~\eqref{eq:sm_finite_dipole_component_norm}, we then obtain
\begin{align}
    \left\|\widetilde K(s)\right\|
    \leq
    \sum_{|q|\leq q_{\max}}
    e^{Fqs}\left\|K^{(q)}\right\|
    \leq
    \sum_{|q|\leq q_{\max}}
    e^{Fqs}\kappa_{N,q}.
    \label{eq:sm_transformed_interaction_bound}
\end{align}
Notably, the right-hand side depends on the allowed dipole changes $q$ and the corresponding component norms $\kappa_{N,q}$, but not on the spatial cutoff.

We next differentiate $G(s)$ in Eq.~\eqref{eq:sm_energy_dipole_intertwiner}.
Using $H-FD=K$, we have
\begin{align}
    G'(s)
    =
    e^{sH}(H-FD)e^{-sFD}
    =
    e^{sH}Ke^{-sFD}
    =
    G(s)\widetilde K(s).
    \label{eq:sm_intertwiner_derivative}
\end{align}
Differentiating the identity $G(s)G(s)^{-1}=\mathbb{I}$ and using Eq.~\eqref{eq:sm_intertwiner_derivative}, we similarly obtain
\begin{align}
    \frac{d}{ds}\left(G(s)^{-1}\right)
    =
    -G(s)^{-1}G'(s)G(s)^{-1}
    =
    -\widetilde K(s)G(s)^{-1}.
    \label{eq:sm_inverse_intertwiner_derivative}
\end{align}

Since $G(0)=G(0)^{-1}=\mathbb{I}$, integrating Eqs.~\eqref{eq:sm_intertwiner_derivative}
and \eqref{eq:sm_inverse_intertwiner_derivative} from $0$ to $s$ gives
\begin{align}
    G(s)
    &=
    \mathbb{I}+\int_0^s du\,G(u)\widetilde K(u),
    \label{eq:sm_intertwiner_integral}
    \\
    G(s)^{-1}
    &=
    \mathbb{I}-\int_0^s du\,\widetilde K(u)G(u)^{-1}.
    \label{eq:sm_inverse_intertwiner_integral}
\end{align}
Taking the operator norms and using
$\|AB\|\leq\|A\|\|B\|$, we obtain
\begin{align}
    \|G(s)\|
    &\leq
    1+\int_0^s du\,
    \|G(u)\|\,\|\widetilde K(u)\|,
    \label{eq:sm_intertwiner_integral_bound}
    \\
    \|G(s)^{-1}\|
    &\leq
    1+\int_0^s du\,
    \|\widetilde K(u)\|\,\|G(u)^{-1}\|.
    \label{eq:sm_inverse_intertwiner_integral_bound}
\end{align}
Applying Gr\"onwall's inequality to these two integral inequalities yields
\begin{equation}
    \max\left\{
        \|G(s)\|,\,
        \|G(s)^{-1}\|
    \right\}
    \leq
    \exp\left[
        \int_0^s du\,\|\widetilde K(u)\|
    \right].
    \label{eq:sm_intertwiner_gronwall_bound}
\end{equation}
Combining Eq.~\eqref{eq:sm_intertwiner_gronwall_bound} with Eq.~\eqref{eq:sm_transformed_interaction_bound}, we arrive at
\begin{align}
    \max\left\{
        \|G(s)\|,\,
        \|G(s)^{-1}\|
    \right\}
    \leq
    \exp\left[
        \int_0^s du
        \sum_{|q|\leq q_{\max}}
        e^{Fqu}\kappa_{N,q}
    \right]
    =
    \Gamma_N(s),
    \label{eq:sm_intertwiner_uniform_bound}
\end{align}
where $\Gamma_N(s)$ is defined in Eq.~\eqref{eq:sm_gamma_N}.
This proves the desired norm bounds for $G(s)$ and its inverse for every $s>0$, uniformly in $L$.

We now use Eq.~\eqref{eq:sm_intertwiner_uniform_bound} to control the overlaps between energy and dipole spectral subspaces.
For $0\leq M_0<M_1$, let
\begin{equation}
    P_0=\mathbf 1_{[0,M_0]}(D),
    \quad
    P_1=\mathbf 1_{[M_1,\infty)}(D)
    \label{eq:sm_finite_dipole_projectors}
\end{equation}
be the spectral projectors onto excess dipoles not exceeding $M_0$ and at least $M_1$, respectively.
For an energy threshold $E\in\mathbb R$, we define
\begin{equation}
    \Pi_E=\mathbf 1_{(-\infty,E]}(H),
    \label{eq:sm_energy_projector}
\end{equation}
which projects onto energies not exceeding $E$.
Accordingly, $\mathbb{I}-\Pi_E$ projects onto energies above $E$.

\paragraph*{High-energy component of a low-dipole state.---}
From Eq.~\eqref{eq:sm_energy_dipole_intertwiner}, we have
\begin{equation}
    \mathbb{I}=e^{-sH}G(s)e^{sFD}.
    \label{eq:sm_intertwiner_identity}
\end{equation}
Inserting this identity between $\mathbb{I}-\Pi_E$ and $P_0$, we obtain
\begin{equation}
    (\mathbb{I}-\Pi_E)P_0
    =
    (\mathbb{I}-\Pi_E)e^{-sH}
    G(s)e^{sFD}P_0.
    \label{eq:sm_high_energy_overlap_decomposition}
\end{equation}
Since $\mathbb{I}-\Pi_E$ projects onto energies above $E$ and $P_0$ onto excess dipoles not exceeding $M_0$, we use the spectral theorem, which gives $\|f(A)\|=\max_{\lambda\in\sigma(A)}|f(\lambda)|$ for a self-adjoint operator $A$ acting on a finite-dimensional Hilbert space.
For $s>0$, we thus obtain
\begin{equation}
    \left\|(\mathbb{I}-\Pi_E)e^{-sH}\right\|
    \leq e^{-sE},
    \quad
    \left\|e^{sFD}P_0\right\|
    \leq e^{sFM_0}.
    \label{eq:sm_high_energy_spectral_bounds}
\end{equation}
Taking the operator norm of Eq.~\eqref{eq:sm_high_energy_overlap_decomposition} and using Eqs.~\eqref{eq:sm_intertwiner_uniform_bound} and \eqref{eq:sm_high_energy_spectral_bounds}, we obtain
\begin{align}
    \|(\mathbb{I}-\Pi_E)P_0\|
    &\leq
    \left\|(\mathbb{I}-\Pi_E)e^{-sH}\right\|
    \|G(s)\|
    \left\|e^{sFD}P_0\right\|
    \nonumber\\
    &\leq
    e^{-sE}\Gamma_N(s)e^{sFM_0}
    =
    \Gamma_N(s)e^{-s(E-FM_0)}.
    \label{eq:sm_high_energy_low_dipole_overlap}
\end{align}

\paragraph*{High-dipole component of a low-energy state.---}
Similarly, Eq.~\eqref{eq:sm_energy_dipole_intertwiner_inverse} gives
\begin{equation}
    \mathbb{I}=e^{-sFD}G(s)^{-1}e^{sH}.
    \label{eq:sm_inverse_intertwiner_identity}
\end{equation}
Inserting this identity between $P_1$ and $\Pi_E$ yields
\begin{equation}
    P_1\Pi_E
    =
    P_1e^{-sFD}G(s)^{-1}e^{sH}\Pi_E.
    \label{eq:sm_high_dipole_overlap_decomposition}
\end{equation}
Since $P_1$ projects onto excess dipoles at least $M_1$ and $\Pi_E$ onto energies not exceeding $E$, the spectral theorem gives
\begin{equation}
    \left\|P_1e^{-sFD}\right\|
    \leq e^{-sFM_1},
    \quad
    \left\|e^{sH}\Pi_E\right\|
    \leq e^{sE}.
    \label{eq:sm_high_dipole_spectral_bounds}
\end{equation}
Combining these estimates with Eq.~\eqref{eq:sm_intertwiner_uniform_bound}, we obtain
\begin{align}
    \|P_1\Pi_E\|
    &\leq
    \left\|P_1e^{-sFD}\right\|
    \|G(s)^{-1}\|
    \left\|e^{sH}\Pi_E\right\|
    \nonumber\\
    &\leq
    e^{-sFM_1}\Gamma_N(s)e^{sE}
    =
    \Gamma_N(s)e^{-s(FM_1-E)}.
    \label{eq:sm_high_dipole_low_energy_overlap}
\end{align}

Equations~\eqref{eq:sm_high_energy_low_dipole_overlap} and \eqref{eq:sm_high_dipole_low_energy_overlap} quantify the overlaps between energy and dipole spectral subspaces.
The former bounds the high-energy component of normalized states in the range of $P_0$, while the latter bounds the high-dipole component of normalized states in the range
of $\Pi_E$.
By choosing the energy threshold $E$ between $FM_0$ and $FM_1$, both bounds contain exponentially decaying factors in the corresponding energy differences.
Both bounds are independent of the spatial cutoff.
These estimates, together with energy conservation, allow us to control dipole transfer uniformly in time.

\subsubsection{Bounding dipole transfer at all times}
\label{sec:sm_dipole_transfer}

We now combine the spectral overlap bounds in Eqs.~\eqref{eq:sm_high_energy_low_dipole_overlap} and \eqref{eq:sm_high_dipole_low_energy_overlap} with energy conservation to control dipole transfer under the time evolution generated by $H$.
Energy conservation is reflected in the commutation relation between the energy spectral projector $\Pi_E$ and the time evolution operator:
\begin{equation}
    [\Pi_E,e^{-itH}]=0,
    \quad t\in\mathbb R.
    \label{eq:sm_energy_projector_conservation}
\end{equation}
Thus, the energy spectral subspaces associated with $\Pi_E$ and $\mathbb{I}-\Pi_E$ are invariant under the time evolution.

Inserting the identity $\mathbb{I}=\Pi_E+(\mathbb{I}-\Pi_E)$ between $e^{-itH}$ and $P_0$, we obtain
\begin{align}
    P_1e^{-itH}P_0
    &=
    P_1e^{-itH}(\mathbb{I}-\Pi_E)P_0
    +P_1e^{-itH}\Pi_EP_0
    \nonumber\\
    &=
    P_1e^{-itH}(\mathbb{I}-\Pi_E)P_0
    +P_1\Pi_Ee^{-itH}P_0,
    \label{eq:sm_dipole_transfer_decomposition}
\end{align}
where the second equality follows from Eq.~\eqref{eq:sm_energy_projector_conservation}.
Taking the operator norm and using the unitarity of $e^{-itH}$ together with $\|P_0\|,\|P_1\|\leq1$, we obtain
\begin{align}
    \left\|P_1e^{-itH}P_0\right\|
    &\leq
    \left\|P_1e^{-itH}\right\|
    \left\|(\mathbb{I}-\Pi_E)P_0\right\|
    +
    \left\|P_1\Pi_E\right\|
    \left\|e^{-itH}P_0\right\|
    \nonumber\\
    &\leq
    \left\|(\mathbb{I}-\Pi_E)P_0\right\|
    +
    \left\|P_1\Pi_E\right\|.
    \label{eq:sm_dipole_transfer_overlap_bound}
\end{align}
Substituting Eqs.~\eqref{eq:sm_high_energy_low_dipole_overlap} and \eqref{eq:sm_high_dipole_low_energy_overlap} into Eq.~\eqref{eq:sm_dipole_transfer_overlap_bound} yields
\begin{equation}
    \left\|P_1e^{-itH}P_0\right\|
    \leq
    \Gamma_N(s)
    \left[
        e^{-s(E-FM_0)}
        +
        e^{-s(FM_1-E)}
    \right].
    \label{eq:sm_dipole_transfer_energy_bound}
\end{equation}

To balance the two contributions on the right-hand side of Eq.~\eqref{eq:sm_dipole_transfer_energy_bound}, we choose the energy threshold
\begin{equation}
    E=\frac{F(M_0+M_1)}{2},
    \label{eq:sm_energy_threshold_choice}
\end{equation}
so that
\begin{equation}
    E-FM_0
    =
    FM_1-E
    =
    \frac{F(M_1-M_0)}{2}.
    \label{eq:sm_balanced_energy_differences}
\end{equation}
With this choice, Eq.~\eqref{eq:sm_dipole_transfer_energy_bound} reduces to
\begin{equation}
    \left\|P_1e^{-itH}P_0\right\|
    \leq
    2\Gamma_N(s)e^{-\frac{sF(M_1-M_0)}{2}}.
    \label{eq:sm_finite_dipole_transfer_exponential}
\end{equation}
Since $\|P_1e^{-itH}P_0\|\leq1$, we finally obtain
\begin{equation}
    \sup_{t\in\mathbb R}
    \left\|P_1e^{-itH}P_0\right\|
    \leq
    \min\left\{
        1,\,
        2\Gamma_N(s)e^{-\frac{sF(M_1-M_0)}{2}}
    \right\}.
    \label{eq:sm_finite_dipole_transfer_bound}
\end{equation}
This establishes the dipole-transfer bound for the system with a finite spatial cutoff.
The bound holds for every $s>0$ and is independent of the cutoff length $L$.
This independence is essential for taking the half-line limit in the next step.

\subsubsection{Half-line limit and particle confinement}
\label{sec:sm_half_line_confinement}

We then extend the dipole-transfer bound in Eq.~\eqref{eq:sm_finite_dipole_transfer_bound} to the half-line and use the resulting bound to establish particle confinement.

\paragraph*{Removing the spatial cutoff.---}
Recall that $\Pi_L$, defined in Eq.~\eqref{eq:sm_spatial_cutoff}, projects onto configurations with all $N$ particles in $\{0,\ldots,L-1\}$.
For any fixed configuration $\boldsymbol{x}\in\mathcal X_N$, we have $\Pi_L|\boldsymbol{x}\rangle=|\boldsymbol{x}\rangle$ once $L>x_N$.
Since the occupation-number basis spans $\mathcal H_N$ and $\|\Pi_L\|\leq1$, it follows that
\begin{equation}
    \Pi_L\xrightarrow[L\to\infty]{\mathrm{s}} \mathbb{I},
    \label{eq:sm_cutoff_strong_convergence}
\end{equation}
where $\mathrm{s}$ denotes convergence in the strong operator topology and $\mathbb{I}$ is now the identity on $\mathcal H_N$.

The boundedness of $K_N$ then implies that $\Pi_LK_N\Pi_L$ converges strongly to $K_N$.
Indeed, for any $|\psi\rangle\in\mathcal H_N$, we have
\begin{align}
    \left\|
        (\Pi_LK_N\Pi_L-K_N)|\psi\rangle
    \right\|
    \leq
    \|K_N\|
    \left\|(\Pi_L-\mathbb{I})|\psi\rangle\right\|
    +
    \left\|(\Pi_L-\mathbb{I})K_N|\psi\rangle\right\|.
    \label{eq:sm_cutoff_interaction_difference}
\end{align}
By Eq.~\eqref{eq:sm_cutoff_strong_convergence}, both terms on the right-hand side tend to zero as $L\to\infty$. Thus,
\begin{equation}
    \Pi_LK_N\Pi_L
    \xrightarrow[L\to\infty]{\mathrm{s}}
    K_N.
    \label{eq:sm_cutoff_interaction_convergence}
\end{equation}

To compare the finite-chain dynamics with the half-line dynamics on the same Hilbert space, we introduce the Hamiltonian
\begin{equation}
    \widehat H_L
    =
    F\mathcal D_N+\Pi_LK_N\Pi_L
    \label{eq:sm_extended_cutoff_hamiltonian}
\end{equation}
on $\mathcal H_N$.
Both $\widehat H_L$ and $H_N$ are self-adjoint on $\operatorname{Dom}(\mathcal D_N)$ and differ only by the bounded operator $\Pi_LK_N\Pi_L-K_N$.

Since $\Pi_L$ commutes with $\mathcal D_N$, it also commutes with $\widehat H_L$.
The restriction of $\widehat H_L$ to the range of $\Pi_L$, therefore, coincides with the finite-chain Hamiltonian $H$ defined in Eq.~\eqref{eq:sm_finite_confinement_hamiltonian}.
Consequently,
\begin{equation}
    e^{-it\widehat H_L}\Pi_L
    =
    e^{-itH}\Pi_L,
    \label{eq:sm_extended_cutoff_evolution}
\end{equation}
where $e^{-itH}\Pi_L$ acts as the finite-chain time evolution on the range of $\Pi_L$ and as zero on its orthogonal complement.

We next show that the time evolution operator $e^{-it\widehat H_L}$ converges strongly to
$e^{-itH_N}$ as $L\to\infty$ for every fixed $t$.
Since $\widehat H_L-H_N=\Pi_LK_N\Pi_L-K_N$ is a bounded operator, we can apply Duhamel's formula to obtain the following identity for any $t\in\mathbb R$:
\begin{align}
    e^{-it\widehat H_L}-e^{-itH_N}
    =
    -it\int_0^1 du\,
    e^{-it(1-u)\widehat H_L}
    (\Pi_LK_N\Pi_L-K_N)
    e^{-ituH_N}.
    \label{eq:sm_cutoff_duhamel}
\end{align}
For any $|\psi\rangle\in\mathcal H_N$, the unitarity of $e^{-it(1-u)\widehat H_L}$ implies that
\begin{align}
    \left\|
        (e^{-it\widehat H_L}-e^{-itH_N})
        |\psi\rangle
    \right\|
    \leq
    |t|\int_0^1 du\,
    \left\|
        (\Pi_LK_N\Pi_L-K_N)
        e^{-ituH_N}|\psi\rangle
    \right\|.
    \label{eq:sm_cutoff_duhamel_bound}
\end{align}
For every fixed $t\in\mathbb R$ and $u\in[0,1]$, Eq.~\eqref{eq:sm_cutoff_interaction_convergence} ensures that the integrand in Eq.~\eqref{eq:sm_cutoff_duhamel_bound} tends to zero as $L\to\infty$.
Moreover, the integrand is bounded by $2\|K_N\|\|\psi\|$, which is independent of $L$
and integrable over $u\in[0,1]$.
We can therefore interchange the limit and the integral by the dominated convergence theorem, obtaining
\begin{equation}
    e^{-it\widehat H_L}
    \xrightarrow[L\to\infty]{\mathrm{s}}
    e^{-itH_N}
    \label{eq:sm_extended_evolution_convergence}
\end{equation}
for every fixed $t\in\mathbb R$.

Combining Eqs.~\eqref{eq:sm_cutoff_strong_convergence}, \eqref{eq:sm_extended_cutoff_evolution}, and \eqref{eq:sm_extended_evolution_convergence}, we obtain
\begin{equation}
    e^{-itH}\Pi_L
    \xrightarrow[L\to\infty]{\mathrm{s}}
    e^{-itH_N}.
    \label{eq:sm_finite_evolution_convergence}
\end{equation}

As discussed in Sec.~\ref{sec:sm_confinement_setup}, the range of $P_{N,\leq M_0}$ is finite dimensional.
Let $\{|\phi_j\rangle\}_{j=1}^{m}$ be an orthonormal basis of this subspace, where $m$ is its dimension.
By the Cauchy--Schwarz inequality,
\begin{align}
    \left\|
        (e^{-itH}\Pi_L-e^{-itH_N})P_{N,\leq M_0}
    \right\|
    \leq
    \sqrt{
        \sum_{j=1}^{m}
        \left\|
            (e^{-itH}\Pi_L-e^{-itH_N})
            |\phi_j\rangle
        \right\|^2
    }.
    \label{eq:sm_projected_evolution_norm_bound}
\end{align}
Each term in the finite sum tends to zero by Eq.~\eqref{eq:sm_finite_evolution_convergence}.
Hence, the convergence on the initial subspace holds in operator norm:
\begin{equation}
    \lim_{L\to\infty}
    \left\|
        (e^{-itH}\Pi_L-e^{-itH_N})P_{N,\leq M_0}
    \right\|
    =
    0.
    \label{eq:sm_projected_evolution_convergence}
\end{equation}

We can now extend the bound on dipole transfer in Eq.~\eqref{eq:sm_finite_dipole_transfer_bound} to the half-line.
Since $\Pi_L$ and $\mathcal D_N$ are diagonal in the same basis, the spectral projectors $P_0$ and $P_1$ in Eq.~\eqref{eq:sm_finite_dipole_projectors} are the restrictions of $P_{N,\leq M_0}$ and $\mathbf 1_{[M_1,\infty)}(\mathcal D_N)$ to the range of $\Pi_L$, respectively.
It follows that
\begin{align}
    \left\|
        \mathbf 1_{[M_1,\infty)}(\mathcal D_N)
        e^{-itH}\Pi_L P_{N,\leq M_0}
    \right\|
    =
    \left\|P_1e^{-itH}P_0\right\|
    \leq
    \min\left\{
        1,\,
        2\Gamma_N(s)e^{-\frac{sF(M_1-M_0)}{2}}
    \right\},
    \label{eq:sm_cutoff_dipole_transfer_bound}
\end{align}
where the inequality follows from Eq.~\eqref{eq:sm_finite_dipole_transfer_bound}.

Taking the limit $L\to\infty$ in Eq.~\eqref{eq:sm_cutoff_dipole_transfer_bound} and using Eq.~\eqref{eq:sm_projected_evolution_convergence}, we obtain
\begin{equation}
    \left\|
        \mathbf 1_{[M_1,\infty)}(\mathcal D_N)
        e^{-itH_N}P_{N,\leq M_0}
    \right\|
    \leq
    \min\left\{
        1,\,
        2\Gamma_N(s)e^{-\frac{sF(M_1-M_0)}{2}}
    \right\}.
    \label{eq:sm_half_line_dipole_transfer_bound}
\end{equation}
Since the right-hand side is independent of $t$ and the inequality holds for every $t\in\mathbb R$, taking the supremum over $t$ proves the dipole-transfer bound
in Eq.~\eqref{eq:sm_dipole_transfer_bound}.

\paragraph*{From dipole control to particle confinement.---}
We finally use the half-line geometry to convert Eq.~\eqref{eq:sm_dipole_transfer_bound} into a bound on the probability of finding a particle far from the left boundary.

Consider an occupation-number configuration $\boldsymbol{x}=(x_1,\ldots,x_N)\in\mathcal X_N$ with at least one particle at or beyond site $R$, so that $x_N\geq R$.
The Pauli exclusion principle requires the remaining $N-1$ particles to satisfy $x_j\geq j-1$ for $j=1,\ldots,N-1$.
The total dipole of this configuration therefore satisfies
\begin{align}
    \sum_{j=1}^{N}x_j
    =
    x_N+\sum_{j=1}^{N-1}x_j
    \geq
    R+\sum_{j=1}^{N-1}(j-1)
    =
    R+\frac{(N-1)(N-2)}{2}.
    \label{eq:sm_leakage_total_dipole}
\end{align}
For $R\geq N-1$, equality is attained when one particle occupies site $R$ and the remaining $N-1$ particles occupy the leftmost sites.

Subtracting the minimum total dipole in Eq.~\eqref{eq:sm_minimum_dipole} from
Eq.~\eqref{eq:sm_leakage_total_dipole}, we find that the excess dipole satisfies
\begin{align}
    \sum_{j=1}^{N}x_j-\frac{N(N-1)}{2}
    &\geq
    R+\frac{(N-1)(N-2)}{2}
    -\frac{N(N-1)}{2}
    \nonumber\\
    &=
    R-(N-1).
    \label{eq:sm_leakage_excess_dipole}
\end{align}
Thus, every configuration in the range of $Q_R$ has excess dipole at least $R-(N-1)$.
This gives the operator inequality
\begin{equation}
    Q_R
    \leq
    \mathbf 1_{[R-(N-1),\infty)}(\mathcal D_N).
    \label{eq:sm_leakage_projector_comparison}
\end{equation}

For $R>N-1+M_0$, we choose $M_1=R-(N-1)>M_0$ in Eq.~\eqref{eq:sm_dipole_transfer_bound}.
Using Eq.~\eqref{eq:sm_leakage_projector_comparison}, we obtain
\begin{align}
    \left\|Q_Re^{-itH_N}P_{N,\leq M_0}\right\|
    &\leq
    \left\|
        \mathbf 1_{[R-(N-1),\infty)}(\mathcal D_N)
        e^{-itH_N}P_{N,\leq M_0}
    \right\|
    \nonumber\\
    &\leq
    \min\left\{
        1,\,
        2\Gamma_N(s)
        e^{-\frac{sF[R-(N-1)-M_0]}{2}}
    \right\}.
    \label{eq:sm_particle_confinement_amplitude}
\end{align}
Squaring both sides of Eq.~\eqref{eq:sm_particle_confinement_amplitude} and taking the supremum over $t\in\mathbb R$ yields
\begin{equation}
    \sup_{t\in\mathbb R}
    \left\|
        Q_Re^{-itH_N}P_{N,\leq M_0}
    \right\|^2
    \leq
    \min\left\{
        1,\,
        4\Gamma_N(s)^2
        e^{-sF[R-(N-1)-M_0]}
    \right\}.
    \label{eq:sm_particle_confinement_final}
\end{equation}
This proves Eq.~\eqref{eq:sm_particle_confinement_bound} and completes the proof of Theorem~2.
\end{markedproof}

Overall, Theorem~2 establishes particle confinement without requiring a strong Stark field.
The key mechanism is the suppression of transitions between sectors with widely separated dipole values, combined with the geometric constraint imposed by the half-line.
For fixed $N$ and $M_0$, Eq.~\eqref{eq:sm_particle_confinement_bound} shows that the probability of finding a particle at or beyond site $R$ is exponentially suppressed with increasing $R$, uniformly in time.

Importantly, this result does not exclude particle rearrangements that preserve the total dipole, nor does it establish the locality of information propagation.
We investigate these aspects of the dynamics in Secs.~\ref{sec:sm_low_density} and \ref{sec:sm_no_go}.

\section{Information locality at low density}
\label{sec:sm_low_density}

The particle confinement established in Sec.~\ref{sec:sm_confinement} does not by itself imply locality of information propagation.
We now investigate information propagation in the low-density regime of the Stark chain with nearest-neighbor hopping and density--density interactions, where the particles are initially well separated.
Using the uniform bound on the free Stark propagator derived in Sec.~\ref{sec:sm_free_propagator}, we show that the expected number of occupied nearest-neighbor bonds under free evolution is exponentially suppressed with increasing initial particle separation at fixed particle number.
This suppression allows us to control the difference between the interacting and noninteracting evolutions (Theorem~3).
Combining this stability estimate with the spatial locality of the noninteracting dynamics, we derive a logarithmic bound on information propagation within the distance range set by the initial particle separation (Corollary~3.1).

\subsection{Model and initial conditions}
\label{sec:sm_low_density_setup}

Following Eq.~(10) of the main text, we consider spinless fermions on a chain $\Lambda_L=\{1,\ldots,L\}$ with open boundaries. The Hamiltonian is given by
\begin{equation}
    H_L=H_{0,L}+V\mathcal B_L,
    \label{eq:sm_low_density_hamiltonian}
\end{equation}
where
\begin{equation}
    H_{0,L}
    =
    -J\sum_{x=1}^{L-1}
    \left(
        c_{x+1}^\dagger c_x+\mathrm{H.c.}
    \right)
    +
    F\sum_{x=1}^{L}xn_x
    \label{eq:sm_free_many_particle_hamiltonian}
\end{equation}
is the noninteracting Stark Hamiltonian, and
\begin{equation}
    \mathcal B_L
    \coloneqq
    \sum_{x=1}^{L-1}n_xn_{x+1}
    \label{eq:sm_neighboring_pair_operator}
\end{equation}
counts the number of particle pairs occupying neighboring sites.
Here, $J,V\in\mathbb R$ are the hopping amplitude and interaction strength, respectively, and $F>0$ is the strength of the Stark field.

Both $H_L$ and $H_{0,L}$ act on the fermionic Fock space and conserve the total particle number $\sum_{x=1}^{L}n_x$.
We denote the $N$-particle sector by $\mathcal H_{N,L}$, where $1\leq N\leq L$.
The Fock basis states $|\boldsymbol{x}\rangle$ in $\mathcal H_{N,L}$ are labeled by the ordered particle positions $\boldsymbol{x}=(x_1,\ldots,x_N)$ satisfying
\begin{equation}
    1\leq x_1<x_2<\cdots<x_N\leq L.
    \label{eq:sm_finite_chain_particle_positions}
\end{equation}
The action of $\mathcal B_L$ on each Fock basis state is given by
\begin{equation}
    \mathcal B_L|\boldsymbol{x}\rangle
    =
    \left(
        \sum_{j=1}^{N-1}
        \delta_{x_{j+1},x_j+1}
    \right)
    |\boldsymbol{x}\rangle.
    \label{eq:sm_neighboring_pair_operator_action}
\end{equation}
Thus, each pair of particles on neighboring sites contributes $V$ to the interaction energy.

We define the interacting and free time evolution operators as
\begin{equation}
    U_L(t)=e^{-itH_L},
    \quad
    U_{0,L}(t)=e^{-itH_{0,L}}.
    \label{eq:sm_low_density_evolution_operators}
\end{equation}
In the single-particle sector, $H_{0,L}$ reduces to the Hamiltonian $h_L$ defined in
Eq.~\eqref{eq:sm_linear_stark_hamiltonian}.
Recall from Sec.~\ref{sec:sm_free_propagator} that the free propagator $u_{xy}^{(L)}(t)=\langle x|e^{-ith_L}|y\rangle$ satisfies
\begin{equation}
    |u_{xy}^{(L)}(t)|
    \leq C_0e^{-\mu|x-y|}
    \label{eq:sm_low_density_free_propagator}
\end{equation}
for all $x,y\in\Lambda_L$ and $t\in\mathbb R$.
The bound holds uniformly in both time $t$ and chain length $L$, with constants $C_0,\mu>0$ depending only on $F$ and $J$.

\begin{figure}[t]
    \centering
    \includegraphics[width=0.86\linewidth]{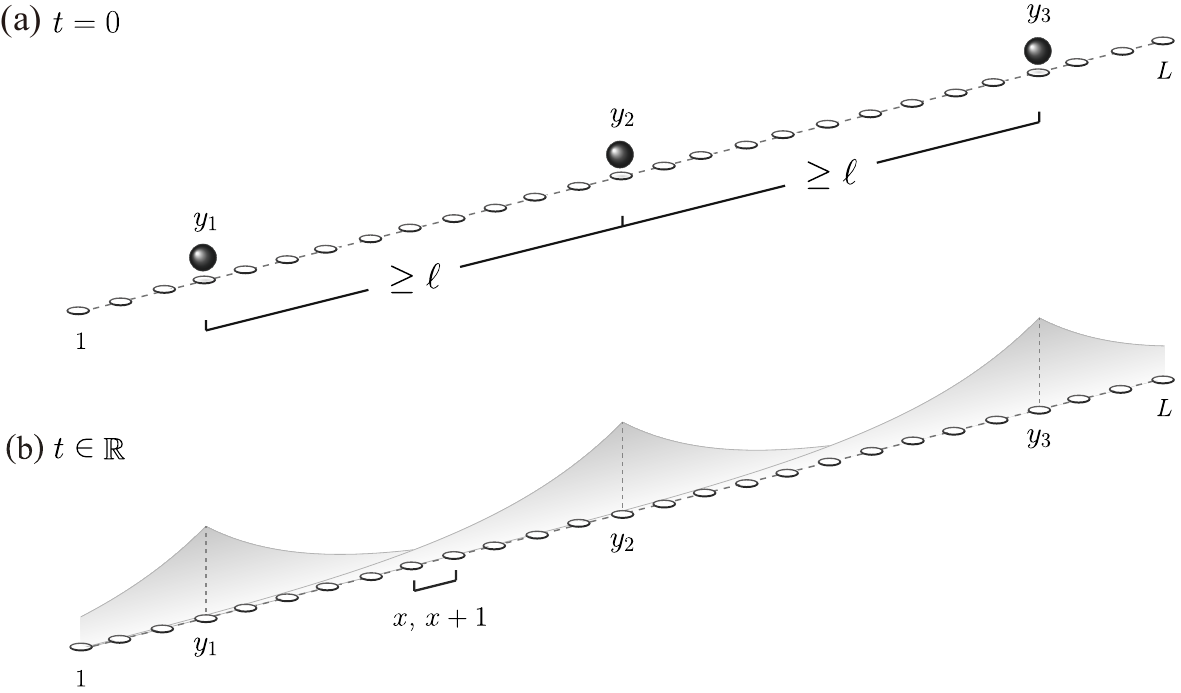}
    \caption{Initial particle separation and free Stark dynamics.
    (a) A representative initial particle configuration with occupied sites $y_j$ satisfying $y_{j+1}-y_j\ge\ell$ (three fermions are shown for illustration).
    (b) Shaded envelopes schematically represent the bound $|u_{x y_j}^{(L)}(t)|\le C_0e^{-\mu|x-y_j|}$, uniform in time and chain length [Eq.~\eqref{eq:sm_low_density_free_propagator}], rather than instantaneous wavepacket profiles. The bracket marks neighboring sites $x$ and $x+1$.
    At fixed particle number, a sufficiently large initial separation suppresses the formation of particle pairs on neighboring sites under free evolution.}
    \label{fig:sm_initial_particle_separation}
\end{figure}

\paragraph*{Initial particle separation.---}
We consider the low-density regime in which the particles are initially well separated, as illustrated in Fig.~\ref{fig:sm_initial_particle_separation}(a).
For an integer $\ell\geq2$, we define the orthogonal projector
\begin{equation}
    P_{N,L}^{(\ell)}
    \coloneqq
    \sum_{\substack{
        1\leq x_1<\cdots<x_N\leq L\\
        x_{j+1}-x_j\geq\ell,\;1\leq j<N
    }}
    |\boldsymbol{x}\rangle\langle\boldsymbol{x}|.
    \label{eq:sm_initial_separation_projector}
\end{equation}
The range of $P_{N,L}^{(\ell)}$ consists of states supported on configurations in which any two particles are separated by at least $\ell$ lattice spacings.
Such configurations exist if and only if $L\geq1+(N-1)\ell$.
Otherwise, $P_{N,L}^{(\ell)}=0$ and the bounds in Theorem~3 and Corollary~3.1 are trivial.

Since $\ell\geq2$, no two particles occupy neighboring sites in any configuration in the initial subspace. Therefore,
\begin{equation}
    \mathcal B_L P_{N,L}^{(\ell)}=0.
    \label{eq:sm_initial_interaction_vanishes}
\end{equation}
Although the interaction energy is initially zero, particle hopping can bring particles onto neighboring sites and thereby activate the interaction.
Note that the separation constraint is imposed only on the initial states, and the subsequent evolution is generated by the full Hamiltonian $H_L$.

The question is therefore how strongly the interaction affects the dynamics of initially well-separated particles.
As illustrated in Fig.~\ref{fig:sm_initial_particle_separation}(b), the spatial decay of the free propagator suppresses the formation of particle pairs on neighboring sites.
Using Eq.~\eqref{eq:sm_low_density_free_propagator}, we first bound the expected number of such pairs under free evolution.
We then use this bound to estimate
\begin{equation}
    \left\|
        \bigl(U_L(t)-U_{0,L}(t)\bigr)
        P_{N,L}^{(\ell)}
    \right\|,
    \label{eq:sm_low_density_evolution_error}
\end{equation}
which measures the maximum difference between the interacting and freely evolved states over all normalized initial states in the range of $P_{N,L}^{(\ell)}$.

\paragraph*{Local observables and information propagation.---}
To study information propagation, we consider local observables $A_X$ and $B_Y$ supported on disjoint nonempty sets $X,Y\subset\Lambda_L$.
Both observables conserve the total particle number.
Their operator norms $\|A_X\|$ and $\|B_Y\|$ are taken on the full Fock space.

\begin{figure}[t]
    \centering
    \includegraphics[width=0.68\linewidth]{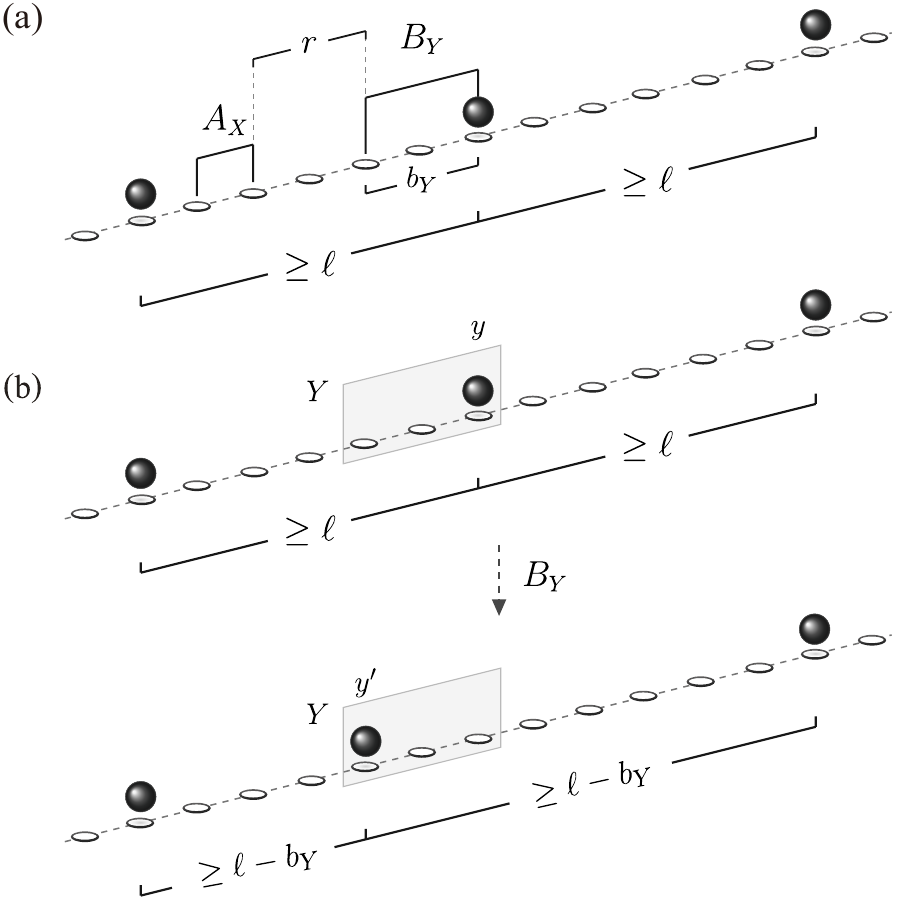}
    \caption{Geometry of local observables and particle separation.
    (a) Particle-number-conserving observables $A_X$ and $B_Y$ are supported on disjoint sets $X$ and $Y$, separated by a distance $r$.
    The diameter of $Y$ is $b_Y$, and the initial particle separation is at least $\ell$.
    (b) The upper row shows an initial configuration; the lower row shows one possible configuration contributing to the state obtained by applying $B_Y$. Shading marks the same support $Y$ in both rows.
    For $\ell-b_Y\geq2$, $Y$ initially contains at most one particle.
    Its position can change from $y$ to $y'\in Y$, with $|y'-y|\leq b_Y$, while occupations outside $Y$ remain unchanged.
    Every contributing configuration therefore has particle separations of at least $\ell-b_Y$.
    The arrow denotes the action of $B_Y$, not time evolution.}
    \label{fig:sm_local_observable_geometry}
\end{figure}

We define the distance between the two supports and the diameter of $Y$ by
\begin{equation}
    r\coloneqq\min_{x\in X,\,y\in Y}|x-y|,
    \quad
    b_Y\coloneqq\max_{y,y'\in Y}|y-y'|,
    \label{eq:sm_observable_support_geometry}
\end{equation}
as illustrated in Fig.~\ref{fig:sm_local_observable_geometry}(a).

The Heisenberg evolutions of an observable $A$ under $H_L$ and $H_{0,L}$ are defined as
\begin{equation}
    \tau_t^L(A)
    \coloneqq U_L(t)^\dagger A U_L(t),
    \quad
    \tau_{0,t}^L(A)
    \coloneqq U_{0,L}(t)^\dagger A U_{0,L}(t).
    \label{eq:sm_low_density_heisenberg_evolutions}
\end{equation}
Following Corollary~3.1 of the main text, we study the norm of the doubly projected commutator
\begin{equation}
    \left\|
        P_{N,L}^{(\ell)}
        [\tau_t^L(A_X),B_Y]
        P_{N,L}^{(\ell)}
    \right\|.
    \label{eq:sm_doubly_projected_commutator}
\end{equation}
The two projectors restrict the matrix elements of the commutator to the subspace of initially well-separated particles, while the time evolution itself is governed by the full Hamiltonian $H_L$.

The distance $r$ controls the spatial decay of the commutator under free evolution, while the initial particle separation $\ell$ controls the effect of interactions.
However, applying $B_Y$ can reduce the separation between particles.
When $\ell>b_Y$, the support $Y$ contains at most one particle in each initial configuration.
Since $B_Y$ acts only within $Y$ and conserves particle number, it preserves the number of particles in $Y$.
The position of a particle within $Y$ can therefore change by at most $b_Y$, as illustrated in Fig.~\ref{fig:sm_local_observable_geometry}(b).
Hence, all configurations contributing to the resulting state have particle separations of at least $\ell-b_Y$.

The proof of Corollary~3.1 therefore requires stability estimates for both separation lengths $\ell$ and $\ell-b_Y$.
By combining these estimates with the spatial decay of the commutator under free evolution, we obtain a Lieb--Robinson-type bound.
At fixed particle number and model parameters, this bound yields a logarithmic light cone for distances $r\leq\ell-b_Y-1$, provided that $\ell-b_Y\geq2$.

\subsection{Proof of Theorem 3}
\label{sec:sm_low_density_proof}

\begin{maintheoremthree}[\textbf{Low-density stability of Stark dynamics}]
There exist constants $C_{\mathrm{st}},c_{\mathrm{st}}>0$, depending only on $F$ and $J$, such that for all $t\in\mathbb R$ and integers $L,N,\ell$ satisfying $L\geq N\geq1$ and $\ell\geq2$, we have
\begin{equation}
    \left\|
        \bigl(U_L(t)-U_{0,L}(t)\bigr)
        P_{N,L}^{(\ell)}
    \right\|
    \leq
    \min\left\{
        2,\,
        C_{\mathrm{st}}|V||t|\sqrt{N(N-1)}
        e^{-c_{\mathrm{st}}\ell}
    \right\}.
    \label{eq:sm_low_density_stability}
\end{equation}
\end{maintheoremthree}

\begin{markedproof}{Theorem~3}
Following Appendix~B of the End Matter, the proof proceeds in two steps.
First, we use the spatial decay of the free propagator to bound the expected number of particle pairs on neighboring sites for initially well-separated particles.
Next, we use this bound together with Duhamel's formula to control the difference between the interacting and free evolutions.

\subsubsection{Adjacent particle pairs under free evolution}
\label{sec:sm_neighboring_pairs}

For notational simplicity, we write $P=P_{N,L}^{(\ell)}$ throughout the proof.
If $P=0$, Eq.~\eqref{eq:sm_low_density_stability} holds trivially.
For $N=1$, the interaction term is zero in the single-particle sector, so the interacting and free evolutions coincide on this sector.
We therefore consider $N\geq2$ and $P\neq0$ in the following.

Let $|\psi\rangle$ be an arbitrary normalized state in the range of $P$.
Our first goal is to bound the expectation value of $\mathcal B_L$ in the freely evolved state $U_{0,L}(t)|\psi\rangle$.
Using the fermionic anticommutation relations,
\begin{equation}
    \{c_x,c_y^\dagger\}=\delta_{xy}\mathbb{I},
    \quad
    \{c_x,c_y\}=0,
    \label{eq:sm_fermionic_anticommutation}
\end{equation}
where $\mathbb{I}$ denotes the identity operator on the full fermionic Fock space, we obtain
\begin{equation}
    n_xn_{x+1}
    =
    c_x^\dagger c_{x+1}^\dagger c_{x+1}c_x.
    \label{eq:sm_neighboring_density_product}
\end{equation}
The expected number of particle pairs on neighboring sites can therefore be expressed as
\begin{align}
    \langle\psi|
    U_{0,L}(t)^\dagger
    \mathcal B_L
    U_{0,L}(t)
    |\psi\rangle
    =
    \sum_{x=1}^{L-1}
    \left\|
        c_{x+1}c_xU_{0,L}(t)|\psi\rangle
    \right\|^2.
    \label{eq:sm_expected_neighboring_pairs}
\end{align}
As illustrated in Fig.~\ref{fig:sm_initial_particle_separation}(b), each term in this sum gives the probability that both sites $x$ and $x+1$ are occupied.

\paragraph*{Time evolution of annihilation operators.---}
We first express Eq.~\eqref{eq:sm_expected_neighboring_pairs} in terms of the Heisenberg evolution of the annihilation operators under $H_{0,L}$.
Since $H_{0,L}$ is quadratic in the fermionic operators, it can be written as
\begin{equation}
    H_{0,L}
    =
    \sum_{y,z\in\Lambda_L}
    \langle y|h_L|z\rangle c_y^\dagger c_z,
    \label{eq:sm_quadratic_free_hamiltonian}
\end{equation}
where $h_L$ is the single-particle Hamiltonian in Eq.~\eqref{eq:sm_linear_stark_hamiltonian}.

We define the time-evolved annihilation operator
\begin{equation}
    c_x(t)
    \coloneqq
    U_{0,L}(t)^\dagger c_x U_{0,L}(t).
    \label{eq:sm_evolved_annihilation_operator}
\end{equation}
Using Eq.~\eqref{eq:sm_fermionic_anticommutation}, we obtain
\begin{equation}
    [H_{0,L},c_x]
    =
    -\sum_{y\in\Lambda_L}
    \langle x|h_L|y\rangle c_y.
    \label{eq:sm_free_annihilator_commutator}
\end{equation}
Thus, the Heisenberg equation takes the form
\begin{equation}
    i\frac{d}{dt}c_x(t)
    =
    \sum_{y\in\Lambda_L}
    \langle x|h_L|y\rangle c_y(t).
    \label{eq:sm_free_annihilator_equation}
\end{equation}
Solving this linear equation with $c_x(0)=c_x$ gives
\begin{equation}
    c_x(t)
    =
    \sum_{y\in\Lambda_L}
    u_{xy}^{(L)}(t)c_y,
    \label{eq:sm_free_annihilator_evolution}
\end{equation}
where $u_{xy}^{(L)}(t)=\langle x|e^{-ith_L}|y\rangle$ is the free propagator.

From Eq.~\eqref{eq:sm_evolved_annihilation_operator}, we have
\begin{equation}
    c_{x+1}c_xU_{0,L}(t)
    =
    U_{0,L}(t)c_{x+1}(t)c_x(t).
    \label{eq:sm_pair_annihilator_evolution}
\end{equation}
Therefore, the unitarity of $U_{0,L}(t)$ allows us to rewrite Eq.~\eqref{eq:sm_expected_neighboring_pairs} as
\begin{align}
    \langle\psi|
    U_{0,L}(t)^\dagger
    \mathcal B_L
    U_{0,L}(t)
    |\psi\rangle
    =
    \sum_{x=1}^{L-1}
    \left\|
        c_{x+1}(t)c_x(t)|\psi\rangle
    \right\|^2.
    \label{eq:sm_expected_neighboring_pairs_heisenberg}
\end{align}

\paragraph*{Spatial truncation of annihilation operators.---}
To exploit the initial particle separation, we introduce the truncation radius
\begin{equation}
    R_\ell
    \coloneqq
    \left\lfloor\frac{\ell-2}{2}\right\rfloor.
    \label{eq:sm_annihilator_truncation_radius}
\end{equation}
For each site $x$, we decompose $c_x(t)$ into two parts:
\begin{equation}
    c_x(t)=\widetilde c_x(t)+d_x(t),
    \label{eq:sm_annihilator_decomposition}
\end{equation}
where
\begin{align}
    \widetilde c_x(t)
    &\coloneqq
    \sum_{\substack{
        y\in\Lambda_L\\
        |x-y|\leq R_\ell
    }}
    u_{xy}^{(L)}(t)c_y,
    \label{eq:sm_truncated_annihilator}\\
    d_x(t)
    &\coloneqq
    \sum_{\substack{
        y\in\Lambda_L\\
        |x-y|>R_\ell
    }}
    u_{xy}^{(L)}(t)c_y.
    \label{eq:sm_annihilator_tail}
\end{align}
The operator $\widetilde c_x(t)$ contains contributions from sites within distance $R_\ell$ of $x$, while $d_x(t)$ contains the remaining contributions.

The combined support of $\widetilde c_x(t)$ and $\widetilde c_{x+1}(t)$ is contained in
\begin{equation}
    [x-R_\ell,x+1+R_\ell]\cap\Lambda_L.
    \label{eq:sm_combined_annihilator_support}
\end{equation}
Its diameter is at most
\begin{equation}
    2R_\ell+1
    \leq\ell-1
    <\ell.
    \label{eq:sm_annihilator_support_diameter}
\end{equation}
Since the initial particle separation is at least $\ell$, as illustrated in Fig.~\ref{fig:sm_initial_particle_separation}(a), every Fock basis state in the range of $P$ contains at most one particle in this combined support.

Consequently, the product of the two truncated annihilation operators annihilates every such basis state.
By linearity, the same relation holds for any state in the range of $P$, giving
\begin{equation}
    \widetilde c_{x+1}(t)\widetilde c_x(t)P=0.
    \label{eq:sm_truncated_pair_annihilation}
\end{equation}
This is the key consequence of the initial particle
separation.
It implies that a nonzero contribution to $c_{x+1}(t)c_x(t)P$ must involve at least one of the terms $d_x(t)$ or $d_{x+1}(t)$.

\paragraph*{Bounding the contribution from distant sites.---}
Before estimating these contributions, we note that the operator norm of any linear combination of fermionic annihilation operators satisfies
\begin{equation}
    \left\|
        \sum_{y\in\Lambda_L}f_yc_y
    \right\|
    \leq
    \sqrt{\sum_{y\in\Lambda_L}|f_y|^2}.
    \label{eq:sm_linear_annihilator_norm}
\end{equation}
Indeed, for $a=\sum_{y\in\Lambda_L}f_yc_y$, Eq.~\eqref{eq:sm_fermionic_anticommutation} gives
\begin{equation}
    a^\dagger a+aa^\dagger
    =
    \left(
        \sum_{y\in\Lambda_L}|f_y|^2
    \right)\mathbb{I}.
    \label{eq:sm_linear_annihilator_anticommutator}
\end{equation}
Since $aa^\dagger\geq0$, we obtain
\begin{equation}
    a^\dagger a
    \leq
    \left(
        \sum_{y\in\Lambda_L}|f_y|^2
    \right)\mathbb{I},
    \label{eq:sm_linear_annihilator_positive_bound}
\end{equation}
which proves Eq.~\eqref{eq:sm_linear_annihilator_norm}.

The matrix $u^{(L)}(t)$ is unitary, so
\begin{equation}
    \sum_{y\in\Lambda_L}
    |u_{xy}^{(L)}(t)|^2=1.
    \label{eq:sm_free_propagator_row_normalization}
\end{equation}
Applying Eq.~\eqref{eq:sm_linear_annihilator_norm} to Eqs.~\eqref{eq:sm_free_annihilator_evolution} and \eqref{eq:sm_truncated_annihilator}, we find
\begin{equation}
    \|c_x(t)\|\leq1,
    \quad
    \|\widetilde c_x(t)\|\leq1.
    \label{eq:sm_annihilator_norm_bounds}
\end{equation}

Using the decomposition in Eq.~\eqref{eq:sm_annihilator_decomposition}, we write
\begin{align}
    c_{x+1}(t)c_x(t)
    =
    \widetilde c_{x+1}(t)\widetilde c_x(t)
    +
    \widetilde c_{x+1}(t)d_x(t)
    +d_{x+1}(t)c_x(t).
    \label{eq:sm_pair_annihilator_decomposition}
\end{align}
Both $d_{x+1}(t)$ and $c_x(t)$ are linear combinations of fermionic annihilation operators.
They therefore anticommute:
\begin{equation}
    d_{x+1}(t)c_x(t)
    =
    -c_x(t)d_{x+1}(t).
    \label{eq:sm_annihilator_tail_anticommutation}
\end{equation}
Combining this relation with Eq.~\eqref{eq:sm_truncated_pair_annihilation}, we obtain
\begin{align}
    c_{x+1}(t)c_x(t)P
    =
    \widetilde c_{x+1}(t)d_x(t)P
    -
    c_x(t)d_{x+1}(t)P.
    \label{eq:sm_pair_annihilator_tail_decomposition}
\end{align}
For any normalized state $|\psi\rangle$ in the range of $P$, Eq.~\eqref{eq:sm_annihilator_norm_bounds} therefore gives
\begin{align}
    \left\|
        c_{x+1}(t)c_x(t)|\psi\rangle
    \right\|
    \leq
    \|d_x(t)|\psi\rangle\|
    +
    \|d_{x+1}(t)|\psi\rangle\|.
    \label{eq:sm_pair_annihilation_norm_bound}
\end{align}
Squaring both sides and using $(a+b)^2\leq2(a^2+b^2)$ for $a,b\geq0$, we find
\begin{align}
    \left\|
        c_{x+1}(t)c_x(t)|\psi\rangle
    \right\|^2
   \leq
    2\|d_x(t)|\psi\rangle\|^2
    +
    2\|d_{x+1}(t)|\psi\rangle\|^2.
    \label{eq:sm_pair_annihilation_squared_bound}
\end{align}
Summing over all nearest-neighbor bonds yields
\begin{align}
    \sum_{x=1}^{L-1}
    \left\|
        c_{x+1}(t)c_x(t)|\psi\rangle
    \right\|^2
    \leq
    4\sum_{x=1}^{L}
    \|d_x(t)|\psi\rangle\|^2.
    \label{eq:sm_pair_count_tail_bound}
\end{align}

It remains to control the sum on the right-hand side of Eq.~\eqref{eq:sm_pair_count_tail_bound}.
To this end, we introduce the matrix
\begin{equation}
    T_{xy}(t)
    \coloneqq
    \begin{cases}
        u_{xy}^{(L)}(t), & |x-y|>R_\ell,\\
        0, & |x-y|\leq R_\ell.
    \end{cases}
    \label{eq:sm_propagator_tail_matrix}
\end{equation}
Equation~\eqref{eq:sm_annihilator_tail} can then be written as
\begin{equation}
    d_x(t)
    =
    \sum_{y\in\Lambda_L}T_{xy}(t)c_y.
    \label{eq:sm_tail_matrix_annihilator}
\end{equation}

Using the exponential decay of the free propagator in Eq.~\eqref{eq:sm_low_density_free_propagator}, we bound the sum of the absolute values of the matrix elements in each row:
\begin{align}
    \sum_{y\in\Lambda_L}|T_{xy}(t)|
    &\leq
    C_0
    \sum_{\substack{
        y\in\Lambda_L\\
        |x-y|>R_\ell
    }}
    e^{-\mu|x-y|}
    \leq
    2C_0\sum_{m=R_\ell+1}^{\infty}e^{-\mu m}
    \nonumber\\
    &=
    \frac{2C_0}{1-e^{-\mu}}
    e^{-\mu(R_\ell+1)}.
    \label{eq:sm_tail_matrix_row_bound}
\end{align}
The same estimate holds for the sum over each column, since the propagator bound depends only on $|x-y|$. Defining
\begin{equation}
    S_\ell
    \coloneqq
    \frac{2C_0}{1-e^{-\mu}}
    e^{-\mu(R_\ell+1)},
    \label{eq:sm_tail_matrix_sum_bound}
\end{equation}
we obtain
\begin{equation}
    \sup_{x\in\Lambda_L}
    \sum_{y\in\Lambda_L}|T_{xy}(t)|
    \leq S_\ell,
    \quad
    \sup_{y\in\Lambda_L}
    \sum_{x\in\Lambda_L}|T_{xy}(t)|
    \leq S_\ell.
    \label{eq:sm_tail_matrix_row_column_bounds}
\end{equation}
Both bounds are uniform in time and chain length.

Using the triangle inequality and the Cauchy--Schwarz inequality in Eq.~\eqref{eq:sm_tail_matrix_annihilator}, we have
\begin{align}
    \|d_x(t)|\psi\rangle\|^2
    &\leq
    \left(
        \sum_{y\in\Lambda_L}
        |T_{xy}(t)|\,\|c_y|\psi\rangle\|
    \right)^2
    \leq
    \left(
        \sum_{y\in\Lambda_L}|T_{xy}(t)|
    \right)
    \times
    \left(
        \sum_{y\in\Lambda_L}
        |T_{xy}(t)|\,\|c_y|\psi\rangle\|^2
    \right)
    \nonumber\\
    &\leq
    S_\ell
    \sum_{y\in\Lambda_L}
    |T_{xy}(t)|\,\|c_y|\psi\rangle\|^2.
    \label{eq:sm_tail_annihilator_weighted_bound}
\end{align}
Summing over $x$ and using the column bound in
Eq.~\eqref{eq:sm_tail_matrix_row_column_bounds},
we obtain
\begin{align}
    \sum_{x\in\Lambda_L}
    \|d_x(t)|\psi\rangle\|^2
    \leq
    S_\ell
    \sum_{y\in\Lambda_L}
    \left(
        \sum_{x\in\Lambda_L}|T_{xy}(t)|
    \right)
    \|c_y|\psi\rangle\|^2
    \leq
    S_\ell^2
    \sum_{y\in\Lambda_L}\|c_y|\psi\rangle\|^2.
    \label{eq:sm_summed_tail_annihilator_bound}
\end{align}
Since $|\psi\rangle$ is a normalized state in the $N$-particle sector,
\begin{equation}
    \sum_{y\in\Lambda_L}\|c_y|\psi\rangle\|^2
    =
    \langle\psi|
    \sum_{y\in\Lambda_L}n_y
    |\psi\rangle
    =
    N.
    \label{eq:sm_annihilation_particle_number}
\end{equation}
Thus,
\begin{equation}
    \sum_{x\in\Lambda_L}\|d_x(t)|\psi\rangle\|^2
    \leq NS_\ell^2.
    \label{eq:sm_summed_tail_particle_number_bound}
\end{equation}

Combining Eqs.~\eqref{eq:sm_expected_neighboring_pairs_heisenberg}, \eqref{eq:sm_pair_count_tail_bound}, and \eqref{eq:sm_summed_tail_particle_number_bound}, we find
\begin{align}
    \langle\psi|
    U_{0,L}(t)^\dagger
    \mathcal B_L
    U_{0,L}(t)
    |\psi\rangle
    \leq
    4NS_\ell^2
    =
    \frac{16C_0^2N}{(1-e^{-\mu})^2}
    e^{-2\mu(R_\ell+1)}.
    \label{eq:sm_neighboring_pairs_radius_bound}
\end{align}
By the definition of $R_\ell$ in Eq.~\eqref{eq:sm_annihilator_truncation_radius}, we have
\begin{equation}
    R_\ell+1\geq\frac{\ell-1}{2}.
    \label{eq:sm_truncation_radius_separation_bound}
\end{equation}
Consequently,
\begin{equation}
    e^{-2\mu(R_\ell+1)}
    \leq
    e^\mu e^{-\mu\ell}.
    \label{eq:sm_tail_exponential_separation}
\end{equation}
Introducing the constants
\begin{equation}
    C_{\mathrm{st}}
    =
    \frac{4C_0e^{\mu/2}}{1-e^{-\mu}},
    \quad
    c_{\mathrm{st}}=\frac{\mu}{2},
    \label{eq:sm_stability_constants}
\end{equation}
we arrive at
\begin{equation}
    \langle\psi|
    U_{0,L}(t)^\dagger
    \mathcal B_L
    U_{0,L}(t)
    |\psi\rangle
    \leq
    C_{\mathrm{st}}^2N e^{-2c_{\mathrm{st}}\ell}.
    \label{eq:sm_expected_neighboring_pairs_bound}
\end{equation}
This bound holds for all $t\in\mathbb R$ and all normalized states in the range of $P$, with constants $C_{\mathrm{st}},c_{\mathrm{st}}>0$ depending only on $F$ and $J$.

At fixed particle number, the expected number of particle pairs on neighboring sites under free evolution is therefore exponentially suppressed with increasing initial particle separation.
This result provides a quantitative explanation of the mechanism illustrated in Fig.~\ref{fig:sm_initial_particle_separation}(b).

\subsubsection{Comparing interacting and free evolutions}
\label{sec:sm_interacting_free_comparison}

We now use Eq.~\eqref{eq:sm_expected_neighboring_pairs_bound} to control the difference between the interacting and free evolutions. 

As shown in Eq.~\eqref{eq:sm_neighboring_pair_operator_action}, $\mathcal B_L$ counts the number of particle pairs on neighboring sites.
Since an $N$-particle configuration contains at most $N-1$ such pairs, the eigenvalues of $\mathcal B_L$ in the $N$-particle sector are integers between $0$ and $N-1$.
Each eigenvalue $k$ therefore satisfies $k^2\leq(N-1)k$, which gives the operator inequality
\begin{equation}
    \mathcal B_L^2
    \leq
    (N-1)\mathcal B_L
    \label{eq:sm_neighboring_pair_operator_square_bound}
\end{equation}
on $\mathcal H_{N,L}$.

Since $H_{0,L}$ conserves particle number, $U_{0,L}(t)|\psi\rangle$ remains in the $N$-particle sector for any initial state $|\psi\rangle$ in the range of $P$.
For any such normalized state, we have
\begin{align}
    \left\|
        \mathcal B_LU_{0,L}(t)|\psi\rangle
    \right\|^2
    &=
    \langle\psi|
    U_{0,L}(t)^\dagger
    \mathcal B_L^2
    U_{0,L}(t)
    |\psi\rangle
    \leq
    (N-1)
    \langle\psi|
    U_{0,L}(t)^\dagger
    \mathcal B_L
    U_{0,L}(t)
    |\psi\rangle
    \nonumber\\
    &\leq
    C_{\mathrm{st}}^2N(N-1)
    e^{-2c_{\mathrm{st}}\ell},
    \label{eq:sm_interaction_action_squared_bound}
\end{align}
where the first inequality follows from Eq.~\eqref{eq:sm_neighboring_pair_operator_square_bound} and the second from Eq.~\eqref{eq:sm_expected_neighboring_pairs_bound}.

Taking the square root and maximizing over all normalized states in the range of $P$, we obtain
\begin{equation}
    \left\|
        \mathcal B_LU_{0,L}(t)P
    \right\|
    \leq
    C_{\mathrm{st}}\sqrt{N(N-1)}
    e^{-c_{\mathrm{st}}\ell}.
    \label{eq:sm_interaction_norm_bound}
\end{equation}
The right-hand side is independent of time $t$ and chain length $L$.

To compare the two evolutions, we recall from Eq.~\eqref{eq:sm_low_density_hamiltonian} that $H_L-H_{0,L}=V\mathcal B_L$.
Duhamel's formula then gives the following identity for any $t\in\mathbb R$:
\begin{align}
    U_L(t)-U_{0,L}(t)
    =
    -itV
    \int_0^1 du\,
    U_L((1-u)t)
    \mathcal B_L
    U_{0,L}(ut).
    \label{eq:sm_low_density_duhamel}
\end{align}
Multiplying both sides by $P$ from the right and using the unitarity of $U_L((1-u)t)$, we obtain
\begin{align}
    \left\|
        \bigl(U_L(t)-U_{0,L}(t)\bigr)P
    \right\|
    \leq
    |V||t|
    \int_0^1 du\,
    \left\|
        \mathcal B_LU_{0,L}(ut)P
    \right\|
    \leq
    |V||t|
    \sup_{s\in\mathbb R}
    \left\|
        \mathcal B_LU_{0,L}(s)P
    \right\|.
    \label{eq:sm_low_density_duhamel_bound}
\end{align}
Substituting Eq.~\eqref{eq:sm_interaction_norm_bound} into Eq.~\eqref{eq:sm_low_density_duhamel_bound} yields
\begin{equation}
    \left\|
        \bigl(U_L(t)-U_{0,L}(t)\bigr)P
    \right\|
    \leq
    C_{\mathrm{st}}|V||t|\sqrt{N(N-1)}
    e^{-c_{\mathrm{st}}\ell}.
    \label{eq:sm_low_density_evolution_exponential_bound}
\end{equation}
Moreover, since both $U_L(t)$ and $U_{0,L}(t)$ are unitary and $\|P\|\leq1$, we have
\begin{equation}
    \left\|
        \bigl(U_L(t)-U_{0,L}(t)\bigr)P
    \right\|
    \leq
    \|U_L(t)P\|+\|U_{0,L}(t)P\|
    \leq2.
\end{equation}
Combining the exponential bound in Eq.~\eqref{eq:sm_low_density_evolution_exponential_bound} with the upper bound of $2$ and substituting $P=P_{N,L}^{(\ell)}$, we obtain Eq.~\eqref{eq:sm_low_density_stability}.
This completes the proof of Theorem~3.
\end{markedproof}

At fixed particle number and model parameters, Theorem~3 shows that the interacting evolution approximates the free evolution to any prescribed accuracy for times that grow exponentially with the initial particle separation $\ell$.
The physical origin of this stability is the suppression of particle pairs on neighboring sites under free evolution, rather than a restriction imposed on the interacting dynamics.
In the next subsection, we combine this stability with the spatial locality of the free dynamics to derive the bound on information propagation stated in Corollary~3.1.

\subsection{Proof of Corollary 3.1}
\label{sec:sm_projected_locality_proof}

\begin{maincorollarythreeone}[\textbf{Projected logarithmic locality}]
There exist constants $C_{\mathrm{loc}},c_{\mathrm{loc}}>0$, depending only on $F$, $J$, and the relative positions of sites within each support.
For $\ell-b_Y\geq2$ and all $t\in\mathbb R$, we have
\begin{align}
    \left\|
        P_{N,L}^{(\ell)}
        [\tau_t^L(A_X),B_Y]
        P_{N,L}^{(\ell)}
    \right\|
    \leq
    C_{\mathrm{loc}}\|A_X\|\|B_Y\|
    \left[
        1+|V||t|\sqrt{N(N-1)}
    \right]
    \times
    e^{-c_{\mathrm{loc}}\min\{r,\ell-b_Y-1\}}.
    \label{eq:sm_projected_logarithmic_locality}
\end{align}
The constants are independent of $L,N,\ell,t$ and the absolute positions of $X$ and $Y$.
\end{maincorollarythreeone}

\begin{markedproof}{Corollary~3.1}
Following Appendix~C of the End Matter, the proof proceeds in three steps.
First, we examine how a local observable affects the minimum separation between particles in the initial state.
Next, we use Theorem~3 to bound the difference between the projected commutators under interacting and free evolutions.
Finally, we combine this bound with the spatial decay of the commutator under free evolution.

\subsubsection{Local observables and particle separation}
\label{sec:sm_local_observable_separation}

For notational simplicity, we write
\begin{equation}
    P=P_{N,L}^{(\ell)},
    \quad
    P'=P_{N,L}^{(\ell-b_Y)}.
    \label{eq:sm_original_reduced_separation_projectors}
\end{equation}
If $P=0$, the bound in Eq.~\eqref{eq:sm_projected_logarithmic_locality} holds trivially.
We therefore assume $P\neq0$ in the following.

Recall that $b_Y$ is the diameter of the support $Y$, as defined in Eq.~\eqref{eq:sm_observable_support_geometry} and illustrated in Fig.~\ref{fig:sm_local_observable_geometry}(a).
Since $\ell-b_Y\geq2$, we have $b_Y<\ell$.
Thus, every Fock basis state in the range of $P$ contains at most one particle in $Y$.

We first show that applying $B_Y$ preserves the number of particles within its support.
Let
\begin{equation}
    N_Y\coloneqq\sum_{y\in Y}n_y
    \label{eq:sm_particle_number_in_Y}
\end{equation}
be the particle number operator on $Y$.
Since $B_Y$ is supported on $Y$,
\begin{equation}
    [B_Y,n_z]=0,
    \quad z\in\Lambda_L\setminus Y.
    \label{eq:sm_outside_occupation_conservation}
\end{equation}
Moreover, $B_Y$ conserves the total particle number, so that
\begin{equation}
    \left[
        B_Y,\sum_{z\in\Lambda_L}n_z
    \right]=0.
    \label{eq:sm_local_observable_number_conservation}
\end{equation}
Combining Eqs.~\eqref{eq:sm_outside_occupation_conservation} and \eqref{eq:sm_local_observable_number_conservation}, we obtain
\begin{equation}
    [B_Y,N_Y]=0.
    \label{eq:sm_local_particle_number_conservation}
\end{equation}
Thus, applying $B_Y$ changes neither the occupations outside $Y$ nor the number of particles within $Y$.

Consider an initial Fock basis state $|\boldsymbol{x}\rangle$ in the range of $P$.
If $Y$ contains no particles, applying $B_Y$ cannot change the particle configuration.
If $Y$ contains one particle at site $y\in Y$, applying $B_Y$ can redistribute its amplitude among sites $y'\in Y$.
The displacement between these sites satisfies
\begin{equation}
    |y'-y|\leq b_Y.
    \label{eq:sm_local_particle_displacement}
\end{equation}
For any other occupied site $z\notin Y$, the initial separation condition gives
$|z-y|\geq\ell$.
By the triangle inequality, we obtain
\begin{equation}
    |z-y'|
    \geq
    |z-y|-|y'-y|
    \geq
    \ell-b_Y.
    \label{eq:sm_remaining_particle_separation}
\end{equation}
The separation between particles outside $Y$ remains unchanged.
Hence, as illustrated in Fig.~\ref{fig:sm_local_observable_geometry}(b), every Fock basis state contributing to $B_Y|\boldsymbol{x}\rangle$ has a minimum particle
separation of at least $\ell-b_Y$.

Since this argument applies to every Fock basis state in the range of $P$, linearity gives
\begin{equation}
    P'B_YP=B_YP.
    \label{eq:sm_local_observable_separation_bound}
\end{equation}
The same argument applies to $B_Y^\dagger$, which is also supported on $Y$ and conserves particle number. Therefore,
\begin{equation}
    P'B_Y^\dagger P=B_Y^\dagger P.
    \label{eq:sm_adjoint_observable_separation_bound}
\end{equation}

Equations~\eqref{eq:sm_local_observable_separation_bound} and \eqref{eq:sm_adjoint_observable_separation_bound} allow us to apply Theorem~3 with the reduced separation $\ell-b_Y$ to states obtained by applying $B_Y$ or $B_Y^\dagger$ to the initial states.

\subsubsection{Comparing projected commutators}
\label{sec:sm_projected_commutator_comparison}

We now use the stability bound in Eq.~\eqref{eq:sm_low_density_stability} to control the difference between the projected commutators under interacting and free evolutions.

For a given time $t$, we write
\begin{equation}
    U=U_L(t),
    \quad
    U_0=U_{0,L}(t),
    \quad
    \Delta U=U-U_0.
    \label{eq:sm_evolution_difference_notation}
\end{equation}
For any integer $a\geq2$, we define
\begin{equation}
    \varepsilon_a(t)
    \coloneqq
    C_{\mathrm{st}}|V||t|\sqrt{N(N-1)}
    e^{-c_{\mathrm{st}}a}.
    \label{eq:sm_separation_dependent_evolution_error}
\end{equation}
Theorem~3 then gives
\begin{equation}
    \left\|\Delta U P_{N,L}^{(a)}\right\|
    \leq
    \varepsilon_a(t).
    \label{eq:sm_general_separation_stability}
\end{equation}

Let $|\phi\rangle$ and $|\psi\rangle$ be arbitrary normalized states in the range of $P$.
By Eq.~\eqref{eq:sm_general_separation_stability}, we have
\begin{equation}
    \|\Delta U|\phi\rangle\|
    \leq\varepsilon_\ell(t),
    \quad
    \|\Delta U|\psi\rangle\|
    \leq\varepsilon_\ell(t).
    \label{eq:sm_original_state_evolution_error}
\end{equation}
Furthermore, Eqs.~\eqref{eq:sm_local_observable_separation_bound} and \eqref{eq:sm_adjoint_observable_separation_bound} ensure that $B_Y|\psi\rangle$ and
$B_Y^\dagger|\phi\rangle$ belong to the range of $P'$.
Applying Eq.~\eqref{eq:sm_general_separation_stability} with $a=\ell-b_Y$, we obtain
\begin{align}
    \|\Delta U B_Y|\psi\rangle\|
    =
    \|\Delta U P'B_Y|\psi\rangle\|
    \leq
    \varepsilon_{\ell-b_Y}(t)
    \|B_Y|\psi\rangle\|
    \leq
    \varepsilon_{\ell-b_Y}(t)\|B_Y\|,
    \label{eq:sm_local_state_evolution_error}
\end{align}
and similarly,
\begin{equation}
    \|\Delta U B_Y^\dagger|\phi\rangle\|
    \leq
    \varepsilon_{\ell-b_Y}(t)\|B_Y\|.
    \label{eq:sm_adjoint_local_state_evolution_error}
\end{equation}
These estimates also hold when the states obtained by applying $B_Y$ or $B_Y^\dagger$ are not normalized.

\paragraph*{Matrix elements of the commutators.---}
Using the definition of the Heisenberg evolution in Eq.~\eqref{eq:sm_low_density_heisenberg_evolutions}, we express the matrix element of the commutator as
\begin{align}
    \langle\phi|
    [\tau_t^L(A_X),B_Y]
    |\psi\rangle
    =
    \langle U\phi|A_X|UB_Y\psi\rangle
    -
    \langle UB_Y^\dagger\phi|A_X|U\psi\rangle.
    \label{eq:sm_interacting_commutator_matrix_element}
\end{align}
The corresponding matrix element under free evolution is given by
\begin{align}
    \langle\phi|
    [\tau_{0,t}^L(A_X),B_Y]
    |\psi\rangle
    =
    \langle U_0\phi|A_X|U_0B_Y\psi\rangle
    -
    \langle U_0B_Y^\dagger\phi|A_X|U_0\psi\rangle.
    \label{eq:sm_free_commutator_matrix_element}
\end{align}

To compare the corresponding terms in Eqs.~\eqref{eq:sm_interacting_commutator_matrix_element} and \eqref{eq:sm_free_commutator_matrix_element}, we consider two arbitrary states
$|\xi\rangle,|\eta\rangle\in\mathcal H_{N,L}$.
Their matrix elements satisfy
\begin{align}
    \langle U\xi|A_X|U\eta\rangle
    -
    \langle U_0\xi|A_X|U_0\eta\rangle
    =
    \langle\Delta U\xi|A_X|U\eta\rangle
    +
    \langle U_0\xi|A_X|\Delta U\eta\rangle.
    \label{eq:sm_matrix_element_difference}
\end{align}
By the Cauchy--Schwarz inequality and the unitarity of $U$ and $U_0$, we obtain
\begin{align}
    \left|
        \langle U\xi|A_X|U\eta\rangle
        -
        \langle U_0\xi|A_X|U_0\eta\rangle
    \right|
    \leq
    \|A_X\|
    \left(
        \|\Delta U|\xi\rangle\|\|\eta\|
        +
        \|\xi\|\|\Delta U|\eta\rangle\|
    \right).
    \label{eq:sm_matrix_element_difference_bound}
\end{align}

Applying Eq.~\eqref{eq:sm_matrix_element_difference_bound} to $|\xi\rangle=|\phi\rangle$ and $|\eta\rangle=B_Y|\psi\rangle$, and using Eqs.~\eqref{eq:sm_original_state_evolution_error} and \eqref{eq:sm_local_state_evolution_error}, we find
\begin{align}
    \left|
        \langle U\phi|A_X|UB_Y\psi\rangle
        -
        \langle U_0\phi|A_X|U_0B_Y\psi\rangle
    \right|
   \leq
    \|A_X\|\|B_Y\|
    \left[
        \varepsilon_\ell(t)
        +
        \varepsilon_{\ell-b_Y}(t)
    \right].
    \label{eq:sm_first_commutator_term_difference}
\end{align}
Similarly, choosing $|\xi\rangle=B_Y^\dagger|\phi\rangle$ and $|\eta\rangle=|\psi\rangle$, and using Eqs.~\eqref{eq:sm_original_state_evolution_error}
and \eqref{eq:sm_adjoint_local_state_evolution_error}, we obtain
\begin{align}
    \left|
        \langle UB_Y^\dagger\phi|A_X|U\psi\rangle
        -
        \langle U_0B_Y^\dagger\phi|A_X|U_0\psi\rangle
    \right|
    \leq
    \|A_X\|\|B_Y\|
    \left[
        \varepsilon_\ell(t)
        +
        \varepsilon_{\ell-b_Y}(t)
    \right].
    \label{eq:sm_second_commutator_term_difference}
\end{align}

Subtracting Eq.~\eqref{eq:sm_free_commutator_matrix_element} from Eq.~\eqref{eq:sm_interacting_commutator_matrix_element} and using Eqs.~\eqref{eq:sm_first_commutator_term_difference} and \eqref{eq:sm_second_commutator_term_difference}, we obtain
\begin{align}
    \left|
        \langle\phi|
        [\tau_t^L(A_X)-\tau_{0,t}^L(A_X),B_Y]
        |\psi\rangle
    \right|
    \leq
    2\|A_X\|\|B_Y\|
    \left[
        \varepsilon_\ell(t)
        +
        \varepsilon_{\ell-b_Y}(t)
    \right].
    \label{eq:sm_commutator_matrix_element_error}
\end{align}
Since $b_Y\geq0$ and $c_{\mathrm{st}}>0$, we have $\varepsilon_\ell(t)\leq\varepsilon_{\ell-b_Y}(t)$.
Substituting the definition of $\varepsilon_{\ell-b_Y}(t)$ in Eq.~\eqref{eq:sm_separation_dependent_evolution_error} therefore gives
\begin{align}
    \left|
        \langle\phi|
        [\tau_t^L(A_X)-\tau_{0,t}^L(A_X),B_Y]
        |\psi\rangle
    \right|
    \leq
    4C_{\mathrm{st}}\|A_X\|\|B_Y\|
    |V||t|\sqrt{N(N-1)}
    \times
    e^{-c_{\mathrm{st}}(\ell-b_Y)}.
    \label{eq:sm_commutator_matrix_element_exponential_bound}
\end{align}

Because $P$ is an orthogonal projector, the operator norm of $P[\tau_t^L(A_X)-\tau_{0,t}^L(A_X),B_Y]P$ is the supremum of the absolute value of the matrix element on the left-hand side of Eq.~\eqref{eq:sm_commutator_matrix_element_exponential_bound} over all normalized states $|\phi\rangle$ and $|\psi\rangle$ in the range of $P$.
Taking this supremum, we obtain
\begin{align}
    \left\|
        P[\tau_t^L(A_X)-\tau_{0,t}^L(A_X),B_Y]P
    \right\|
    \leq
    4C_{\mathrm{st}}\|A_X\|\|B_Y\|
    |V||t|\sqrt{N(N-1)}
    \times
    e^{-c_{\mathrm{st}}(\ell-b_Y)}.
    \label{eq:sm_projected_commutator_comparison}
\end{align}

Equation~\eqref{eq:sm_projected_commutator_comparison} bounds the effect of interactions on the projected commutator.
The projections on both sides are essential because they allow the stability estimate of Theorem~3 to be applied to both the bra and ket states entering each matrix element.

\subsubsection{Combining spatial decay and stability}
\label{sec:sm_combining_decay_and_stability}

We finally combine the comparison bound in Eq.~\eqref{eq:sm_projected_commutator_comparison} with the spatial decay of the commutator under free evolution.

\paragraph*{Spatial truncation of local observables.---}
Recall that $r$ is the distance between the supports $X$ and $Y$.
Since these supports are disjoint, we have $r\geq1$.
We introduce the enlarged support
\begin{equation}
    X_{r-1}
    \coloneqq
    \left\{
        z\in\Lambda_L:
        \min_{x\in X}|z-x|\leq r-1
    \right\}.
    \label{eq:sm_enlarged_observable_support}
\end{equation}
By the definition of $r$, this enlarged support remains disjoint from $Y$:
\begin{equation}
    X_{r-1}\cap Y=\varnothing.
    \label{eq:sm_enlarged_support_disjointness}
\end{equation}

Using Eq.~\eqref{eq:sm_free_annihilator_evolution}, we recall that the annihilation operator at site $x$ under free evolution is given by
\begin{equation}
    c_x(t)
    =
    \sum_{y\in\Lambda_L}
    u_{xy}^{(L)}(t)c_y.
\end{equation}
For each $x\in X$, we define its approximation supported on $X_{r-1}$ by
\begin{equation}
    a_x^{(r)}(t)
    \coloneqq
    \sum_{y\in X_{r-1}}
    u_{xy}^{(L)}(t)c_y.
    \label{eq:sm_free_local_annihilator_approximation}
\end{equation}
The omitted terms contain only sites $y$ outside $X_{r-1}$, for which $|x-y|\geq r$.

Using the norm bound for linear combinations of fermionic annihilation operators in
Eq.~\eqref{eq:sm_linear_annihilator_norm} and the exponential decay of the free propagator in Eq.~\eqref{eq:sm_low_density_free_propagator}, we obtain
\begin{align}
    \left\|c_x(t)-a_x^{(r)}(t)\right\|
    \leq
    \sqrt{
        \sum_{y\in\Lambda_L\setminus X_{r-1}}
        |u_{xy}^{(L)}(t)|^2
    }
    \leq
    C_0
    \sqrt{
        2\sum_{d=r}^{\infty}e^{-2\mu d}
    }
    =
    C_0\sqrt{\frac{2}{1-e^{-2\mu}}}
    e^{-\mu r}.
    \label{eq:sm_free_local_annihilator_error}
\end{align}
For notational simplicity, we define
\begin{equation}
    \delta_r
    \coloneqq
    C_0\sqrt{\frac{2}{1-e^{-2\mu}}}
    e^{-\mu r}.
    \label{eq:sm_free_annihilator_error_constant}
\end{equation}
Since the free-propagator matrix is unitary, Eq.~\eqref{eq:sm_linear_annihilator_norm} also gives
\begin{equation}
    \|c_x(t)\|\leq1,
    \quad
    \|a_x^{(r)}(t)\|\leq1.
    \label{eq:sm_free_local_annihilator_norms}
\end{equation}
The corresponding creation operators satisfy the same norm and error bounds.

\paragraph*{Expansion of a local observable in the Fock basis.---}
To extend Eq.~\eqref{eq:sm_free_local_annihilator_error} to a general local observable $A_X$, we consider the fermionic Fock space on $X$.
Let $m_X=|X|$ be the number of sites in $X$.
Its Fock basis consists of states labeled by subsets $S\subseteq X$, where $S$ specifies the occupied sites.

For $S=\{s_1,\ldots,s_k\}$ with $s_1<\cdots<s_k$, we define
\begin{equation}
    c_S^\dagger
    \coloneqq
    c_{s_1}^\dagger\cdots c_{s_k}^\dagger,
    \quad
    c_S\coloneqq(c_S^\dagger)^\dagger,
    \label{eq:sm_local_creation_annihilation_products}
\end{equation}
with $c_\varnothing^\dagger=c_\varnothing=\mathbb{I}$.
Here, $\mathbb{I}$ denotes the identity operator on the full fermionic Fock space.

The projector onto states with no particles in $X$ is given by
\begin{equation}
    Q_X^{(0)}
    \coloneqq
    \prod_{x\in X}(\mathbb{I}-n_x).
    \label{eq:sm_local_vacuum_projector}
\end{equation}
For any two subsets $S,T\subseteq X$, we define
\begin{equation}
    M_{S,T}
    \coloneqq
    c_S^\dagger Q_X^{(0)}c_T.
    \label{eq:sm_local_fock_transition_operator}
\end{equation}
On the Fock space of $X$, the operator $M_{S,T}$ maps the basis state with occupied sites $T$ to that with occupied sites $S$ and annihilates all other basis states.

These operators span the algebra of operators supported on $X$.
Since $A_X$ conserves particle number, it has nonzero matrix elements only between local Fock states with the same particle number.
Therefore, we can write
\begin{equation}
    A_X
    =
    \sum_{\substack{
        S,T\subseteq X\\
        |S|=|T|
    }}
    \alpha_{S,T}M_{S,T},
    \label{eq:sm_local_observable_fock_expansion}
\end{equation}
where $\alpha_{S,T}$ is the corresponding matrix element of $A_X$ in the local Fock basis. Each coefficient satisfies
\begin{equation}
    |\alpha_{S,T}|\leq\|A_X\|.
    \label{eq:sm_local_observable_coefficient_bound}
\end{equation}
Since the local Fock space has dimension $2^{m_X}$, there are at most $4^{m_X}$ terms in
Eq.~\eqref{eq:sm_local_observable_fock_expansion}. Consequently,
\begin{equation}
    \sum_{\substack{
        S,T\subseteq X\\
        |S|=|T|
    }}
    |\alpha_{S,T}|
    \leq
    4^{m_X}\|A_X\|.
    \label{eq:sm_local_observable_coefficient_sum}
\end{equation}

\paragraph*{Error in the approximation of the evolved observable.---}
The Heisenberg evolution preserves operator products.
Thus, the free evolution of $M_{S,T}$ in
Eq.~\eqref{eq:sm_local_fock_transition_operator} is obtained by replacing every creation and annihilation operator with its freely evolved counterpart.

We construct an approximation $\widetilde M_{S,T}(t)$ by replacing every $c_x(t)$ in $\tau_{0,t}^L(M_{S,T})$ with $a_x^{(r)}(t)$ and every $c_x^\dagger(t)$ with $a_x^{(r)}(t)^\dagger$, while keeping the order of all operator products fixed.
In particular, the factors $\mathbb{I}-n_x(t)$ are replaced by $\mathbb{I}-a_x^{(r)}(t)^\dagger a_x^{(r)}(t)$.

To bound the error arising from these replacements, we first estimate the error in the evolved density operator $n_x(t)=c_x^\dagger(t)c_x(t)$.
Using Eqs.~\eqref{eq:sm_free_local_annihilator_error} and \eqref{eq:sm_free_local_annihilator_norms}, we obtain
\begin{align}
    \left\|
        n_x(t)-a_x^{(r)}(t)^\dagger a_x^{(r)}(t)
    \right\|
    \leq
    \left\|
        c_x^\dagger(t)-a_x^{(r)}(t)^\dagger
    \right\|
    \|c_x(t)\|
   +
    \|a_x^{(r)}(t)^\dagger\|
    \left\|c_x(t)-a_x^{(r)}(t)\right\|
    \leq2\delta_r.
    \label{eq:sm_free_local_density_error}
\end{align}
Furthermore, both $n_x(t)$ and $a_x^{(r)}(t)^\dagger a_x^{(r)}(t)$ are positive operators bounded above by $\mathbb{I}$. It follows that
\begin{equation}
    \|\mathbb{I}-n_x(t)\|\leq1,
\end{equation}
and
\begin{equation}
    \left\|
        \mathbb{I}-a_x^{(r)}(t)^\dagger a_x^{(r)}(t)
    \right\|
    \leq1.
    \label{eq:sm_local_vacuum_factor_norm}
\end{equation}

For two products of operators $O_j$ and $\widetilde O_j$ with $\|O_j\|,\|\widetilde O_j\|\leq1$, replacing one factor at a time gives
\begin{equation}
    \left\|
        \prod_{j=1}^{k}O_j
        -
        \prod_{j=1}^{k}\widetilde O_j
    \right\|
    \leq
    \sum_{j=1}^{k}\|O_j-\widetilde O_j\|.
    \label{eq:sm_operator_product_error}
\end{equation}
This inequality follows from the identity
\begin{align}
    \prod_{j=1}^{k}O_j
    -
    \prod_{j=1}^{k}\widetilde O_j
    =
    \sum_{j=1}^{k}
    \left(\prod_{i=1}^{j-1}\widetilde O_i\right)
    (O_j-\widetilde O_j)
    \left(\prod_{i=j+1}^{k}O_i\right),
    \label{eq:sm_operator_product_difference_identity}
\end{align}
where an empty product denotes $\mathbb{I}$.

Each operator $\tau_{0,t}^L(M_{S,T})$ contains $|S|$ creation operators, $|T|$ annihilation operators, and $m_X$ factors of the form $\mathbb{I}-n_x(t)$.
Applying Eq.~\eqref{eq:sm_operator_product_error} together with the errors in Eqs.~\eqref{eq:sm_free_local_annihilator_error} and \eqref{eq:sm_free_local_density_error}, we obtain
\begin{align}
    \left\|
        \tau_{0,t}^L(M_{S,T})
        -
        \widetilde M_{S,T}(t)
    \right\|
    \leq
    (|S|+|T|)\delta_r+2m_X\delta_r
    \leq
    4m_X\delta_r.
    \label{eq:sm_local_fock_transition_error}
\end{align}

We now define an approximation to the freely evolved observable by
\begin{equation}
    \widetilde A_X(t)
    \coloneqq
    \sum_{\substack{
        S,T\subseteq X\\
        |S|=|T|
    }}
    \alpha_{S,T}\widetilde M_{S,T}(t).
    \label{eq:sm_truncated_free_observable}
\end{equation}
Combining Eqs.~\eqref{eq:sm_local_observable_fock_expansion}, \eqref{eq:sm_local_observable_coefficient_sum}, and \eqref{eq:sm_local_fock_transition_error}, we obtain
\begin{align}
    \left\|
        \tau_{0,t}^L(A_X)-\widetilde A_X(t)
    \right\|
    &\leq
    \sum_{\substack{
        S,T\subseteq X\\
        |S|=|T|
    }}
    |\alpha_{S,T}|
    \left\|
        \tau_{0,t}^L(M_{S,T})-\widetilde M_{S,T}(t)
    \right\|
    \nonumber\\
    &\leq
    4m_X4^{m_X}\|A_X\|\delta_r
    =
    4m_X4^{m_X}C_0
    \sqrt{\frac{2}{1-e^{-2\mu}}}
    \|A_X\|e^{-\mu r}.
    \label{eq:sm_free_observable_truncation_error}
\end{align}
This estimate is uniform in time and chain length.

\paragraph*{Spatial decay of the commutator under free evolution.---}
By construction, $\widetilde A_X(t)$ is supported on $X_{r-1}$.
Moreover, each term in Eq.~\eqref{eq:sm_truncated_free_observable} conserves particle number, since it contains equal numbers of creation and annihilation operators after
expanding the products.
Thus, both $\widetilde A_X(t)$ and $B_Y$ are even fermionic operators.

Since even fermionic operators with disjoint supports commute, Eq.~\eqref{eq:sm_enlarged_support_disjointness} implies that
\begin{equation}
    [\widetilde A_X(t),B_Y]=0.
    \label{eq:sm_truncated_observable_commutativity}
\end{equation}
Consequently,
\begin{equation}
    [\tau_{0,t}^L(A_X),B_Y]
    =
    [\tau_{0,t}^L(A_X)-\widetilde A_X(t),B_Y].
    \label{eq:sm_free_commutator_truncation_identity}
\end{equation}
Using the operator norm inequality $\|[A,B]\|\leq2\|A\|\|B\|$ together with Eq.~\eqref{eq:sm_free_observable_truncation_error}, we obtain
\begin{align}
    \left\|[\tau_{0,t}^L(A_X),B_Y]\right\|
    \leq
    2\|B_Y\|
    \left\|
        \tau_{0,t}^L(A_X)-\widetilde A_X(t)
    \right\|
    \leq
    C_{\mathrm f}\|A_X\|\|B_Y\|
    e^{-c_{\mathrm f}r},
    \label{eq:sm_free_commutator_decay_bound}
\end{align}
where we choose
\begin{equation}
    C_{\mathrm f}
    =
    8m_X4^{m_X}C_0
    \sqrt{\frac{2}{1-e^{-2\mu}}},
    \quad
    c_{\mathrm f}=\mu.
    \label{eq:sm_free_commutator_constants}
\end{equation}
The constants depend only on $F$, $J$, and the number of sites in $X$, and are independent of time, chain length, particle number, and the absolute positions of the supports.

Equation~\eqref{eq:sm_free_commutator_decay_bound} shows that under free Stark dynamics, the commutator between spatially separated local observables remains exponentially small in their separation at all times.

\paragraph*{Combining the free and interacting contributions.---}
We return to the projected commutator under the interacting evolution.
Adding and subtracting the corresponding projected commutator under free evolution, we obtain
\begin{align}
    P[\tau_t^L(A_X),B_Y]P
    =
    P[\tau_{0,t}^L(A_X),B_Y]P
    +
    P[\tau_t^L(A_X)-\tau_{0,t}^L(A_X),B_Y]P.
    \label{eq:sm_projected_commutator_decomposition}
\end{align}
Taking the operator norm and using $\|P\|\leq1$, we find
\begin{align}
    \left\|P[\tau_t^L(A_X),B_Y]P\right\|
    \leq
    \left\|[\tau_{0,t}^L(A_X),B_Y]\right\|
    +
    \left\|
        P[\tau_t^L(A_X)-\tau_{0,t}^L(A_X),B_Y]P
    \right\|.
    \label{eq:sm_projected_commutator_total_bound}
\end{align}
Substituting the bounds in Eqs.~\eqref{eq:sm_free_commutator_decay_bound} and \eqref{eq:sm_projected_commutator_comparison} into Eq.~\eqref{eq:sm_projected_commutator_total_bound}, we obtain
\begin{align}
    \left\|P[\tau_t^L(A_X),B_Y]P\right\|
    \leq
    \|A_X\|\|B_Y\|
    \bigg[
        C_{\mathrm f}e^{-c_{\mathrm f}r}
        +
        4C_{\mathrm{st}}|V||t|
        \sqrt{N(N-1)}
        e^{-c_{\mathrm{st}}(\ell-b_Y)}
    \bigg].
    \label{eq:sm_projected_commutator_two_contributions}
\end{align}

We choose
\begin{equation}
    c_{\mathrm{loc}}
    =
    \min\{c_{\mathrm f},c_{\mathrm{st}}\},
    \quad
    C_{\mathrm{loc}}
    =
    \max\{C_{\mathrm f},4C_{\mathrm{st}}\}.
    \label{eq:sm_projected_locality_constants}
\end{equation}
Since $\ell-b_Y\geq2$, both exponential factors in Eq.~\eqref{eq:sm_projected_commutator_two_contributions} are bounded above by
\begin{equation}
    e^{-c_{\mathrm{loc}}\min\{r,\ell-b_Y-1\}}.
\end{equation}
Therefore, we obtain
\begin{align}
    \left\|P[\tau_t^L(A_X),B_Y]P\right\|
    \leq
    C_{\mathrm{loc}}\|A_X\|\|B_Y\|
    \left[
        1+|V||t|\sqrt{N(N-1)}
    \right]
    \times
    e^{-c_{\mathrm{loc}}\min\{r,\ell-b_Y-1\}}.
    \label{eq:sm_projected_commutator_final_bound}
\end{align}
Substituting $P=P_{N,L}^{(\ell)}$ into Eq.~\eqref{eq:sm_projected_commutator_final_bound} gives Eq.~\eqref{eq:sm_projected_logarithmic_locality}, which completes the proof of Corollary~3.1.
\end{markedproof}

Equation~\eqref{eq:sm_projected_commutator_two_contributions} reveals two distinct mechanisms governing information propagation.
The first contribution originates from the spatial localization of the free Stark dynamics and decays exponentially with the distance $r$.
The second contribution arises from the interaction and is suppressed by the remaining particle separation $\ell-b_Y$.

For $r\leq\ell-b_Y-1$, Eq.~\eqref{eq:sm_projected_logarithmic_locality} reduces to
\begin{align}
    \left\|
        P_{N,L}^{(\ell)}
        [\tau_t^L(A_X),B_Y]
        P_{N,L}^{(\ell)}
    \right\|
    \leq
    C_{\mathrm{loc}}\|A_X\|\|B_Y\|
    \left[
        1+|V||t|\sqrt{N(N-1)}
    \right]
    e^{-c_{\mathrm{loc}}r}.
    \label{eq:sm_logarithmic_light_cone_regime}
\end{align}
At fixed particle number and model parameters, the prefactor grows at most linearly with $|t|$.
Hence, the projected commutator obeys a Lieb--Robinson-type bound with a logarithmic light cone within this distance range.

For larger distances, the exponent in Eq.~\eqref{eq:sm_projected_logarithmic_locality}
is determined by $\ell-b_Y-1$ rather than $r$.
Thus, the present estimate does not establish further spatial decay beyond the distance range set by the initial particle separation.

\subsection{Pairwise stability bound (Remark~3.1)}
\label{sec:sm_pairwise_stability}

The proof of Theorem~3 controls the effect of interactions by estimating the expected number of particle pairs on neighboring sites under free evolution.

As discussed in Remark~3.1 of the main text, an alternative approach is to estimate the contribution of each particle pair separately.
Using the same bound on the free propagator in Eq.~\eqref{eq:sm_low_density_free_propagator}, we show that
\begin{equation}
    \left\|
        \bigl(U_L(t)-U_{0,L}(t)\bigr)
        P_{N,L}^{(\ell)}
    \right\|
    \leq
    \min\left\{
        2,\,
        C_{\mathrm{pw}}|V||t|
        \binom{N}{2}e^{-c_{\mathrm{pw}}\ell}
    \right\},
    \label{eq:sm_pairwise_stability_bound}
\end{equation}
where $C_{\mathrm{pw}}>0$ depends only on $F$ and $J$, and $c_{\mathrm{pw}}=3\mu/4$.
Compared with the choice $c_{\mathrm{st}}=\mu/2$ in Eq.~\eqref{eq:sm_stability_constants}, the pairwise estimate gives a faster exponential decay with the initial particle separation $\ell$ at the expense of a larger prefactor in the particle number $N$.

\begin{markedproof}{Remark~3.1}

For $N=1$, the interacting and free evolutions coincide, and Eq.~\eqref{eq:sm_pairwise_stability_bound} holds trivially.
The bound also holds trivially when $P_{N,L}^{(\ell)}=0$.
We therefore consider $N\geq2$ and $P_{N,L}^{(\ell)}\neq0$ in the following.

\paragraph*{Interaction between individual particle pairs.---}
To estimate the contribution of each particle pair, we use the first-quantized representation.
The fermionic $N$-particle sector $\mathcal H_{N,L}$ is identified with the antisymmetric subspace of the tensor-product Hilbert space
\begin{equation}
    \widetilde{\mathcal H}_{N,L}
    \coloneqq
    \bigotimes_{j=1}^{N}\ell^2(\Lambda_L).
    \label{eq:sm_pairwise_tensor_space}
\end{equation}
In this representation, the free evolution $U_{0,L}(t)$ is the restriction of
\begin{equation}
    \widetilde U_{0,L}(t)
    =
    \bigotimes_{j=1}^{N}e^{-ith_L}
    \label{eq:sm_pairwise_free_evolution}
\end{equation}
to the antisymmetric subspace.

For each pair of particle labels $i<j$, we define the orthogonal projector $\mathsf Q_{ij}$ by its action on the position basis states $|z_1,\ldots,z_N\rangle$ of $\widetilde{\mathcal H}_{N,L}$:
\begin{equation}
    \mathsf Q_{ij}|z_1,\ldots,z_N\rangle
    =
    \mathbf{1}_{\{|z_i-z_j|=1\}}
    |z_1,\ldots,z_N\rangle.
    \label{eq:sm_pairwise_adjacent_projector}
\end{equation}
Thus, $\mathsf Q_{ij}$ projects onto configurations in which particles with labels $i$ and $j$ occupy neighboring sites.

The interaction operator $\mathcal B_L$ defined in Eq.~\eqref{eq:sm_neighboring_pair_operator} is the restriction of
\begin{equation}
    \widetilde{\mathcal B}_L
    =
    \sum_{1\leq i<j\leq N}\mathsf Q_{ij}
    \label{eq:sm_pairwise_interaction_decomposition}
\end{equation}
to the antisymmetric subspace.
Although an individual projector $\mathsf Q_{ij}$ does not necessarily preserve this subspace, the sum $\widetilde{\mathcal B}_L$ is invariant under particle permutations and therefore preserves it.

Similarly, we define $\mathsf P^{(\ell)}$ as the orthogonal projector in $\widetilde{\mathcal H}_{N,L}$ onto configurations satisfying
\begin{equation}
    |z_i-z_j|\geq\ell,
    \quad
    1\leq i<j\leq N.
    \label{eq:sm_pairwise_initial_separation}
\end{equation}
Its restriction to the antisymmetric subspace is precisely the projector $P_{N,L}^{(\ell)}$ defined in Eq.~\eqref{eq:sm_initial_separation_projector}.

For each pair $i<j$, we also define the projector $\mathsf P_{ij}^{(\ell)}$ onto configurations satisfying only the separation condition $|z_i-z_j|\geq\ell$.
Since every configuration in the range of $\mathsf P^{(\ell)}$ satisfies this condition, we have
\begin{equation}
    \mathsf P_{ij}^{(\ell)}\mathsf P^{(\ell)}
    =
    \mathsf P^{(\ell)}.
    \label{eq:sm_pairwise_projector_inclusion}
\end{equation}
Using this relation and $\|\mathsf P^{(\ell)}\|\leq1$, we obtain
\begin{align}
    \left\|
        \mathsf Q_{ij}\widetilde U_{0,L}(t)
        \mathsf P^{(\ell)}
    \right\|
    =
    \left\|
        \mathsf Q_{ij}\widetilde U_{0,L}(t)
        \mathsf P_{ij}^{(\ell)}
        \mathsf P^{(\ell)}
    \right\|
    \leq
    \left\|
        \mathsf Q_{ij}\widetilde U_{0,L}(t)
        \mathsf P_{ij}^{(\ell)}
    \right\|.
    \label{eq:sm_pairwise_reduction_bound}
\end{align}

Both $\mathsf Q_{ij}$ and $\mathsf P_{ij}^{(\ell)}$ act nontrivially only on the coordinates of particles $i$ and $j$.
Since the free evolution in Eq.~\eqref{eq:sm_pairwise_free_evolution} factorizes
into single-particle evolutions, the remaining $N-2$ particles contribute only unitary factors.
The right-hand side of Eq.~\eqref{eq:sm_pairwise_reduction_bound} therefore reduces to the norm of a two-particle operator.

\paragraph*{Propagation from separated to neighboring sites.---}
On the two-particle Hilbert space $\ell^2(\Lambda_L)\otimes\ell^2(\Lambda_L)$, we introduce the orthogonal projectors $p_\ell$ and $q_{\mathrm{adj}}$ defined by
\begin{align}
    p_\ell|y_1,y_2\rangle
    &=
    \mathbf{1}_{\{|y_1-y_2|\geq\ell\}}
    |y_1,y_2\rangle,
    \label{eq:sm_two_particle_initial_projector}\\
    q_{\mathrm{adj}}|x_1,x_2\rangle
    &=
    \mathbf{1}_{\{|x_1-x_2|=1\}}
    |x_1,x_2\rangle.
    \label{eq:sm_two_particle_adjacent_projector}
\end{align}
The former imposes the initial particle separation, while the latter selects configurations in which the two particles occupy neighboring sites.

We define the projected two-particle evolution
\begin{equation}
    T_\ell(t)
    \coloneqq
    q_{\mathrm{adj}}
    \left(e^{-ith_L}\otimes e^{-ith_L}\right)
    p_\ell.
    \label{eq:sm_pairwise_propagation_operator}
\end{equation}
The factorization of the free evolution gives
\begin{equation}
    \left\|
        \mathsf Q_{ij}\widetilde U_{0,L}(t)
        \mathsf P_{ij}^{(\ell)}
    \right\|
    =
    \|T_\ell(t)\|.
    \label{eq:sm_pairwise_factorized_norm}
\end{equation}
Combining this equality with Eq.~\eqref{eq:sm_pairwise_reduction_bound}, we obtain
\begin{equation}
    \left\|
        \mathsf Q_{ij}\widetilde U_{0,L}(t)
        \mathsf P^{(\ell)}
    \right\|
    \leq
    \|T_\ell(t)\|
    \label{eq:sm_pairwise_two_particle_reduction}
\end{equation}
for every pair $i<j$.

Using the definition of the single-particle propagator $u_{xy}^{(L)}(t)$, the matrix elements of $T_\ell(t)$ are given by
\begin{align}
    \langle x_1,x_2|T_\ell(t)|y_1,y_2\rangle
    =
    \mathbf{1}_{\{|x_1-x_2|=1\}}
    \mathbf{1}_{\{|y_1-y_2|\geq\ell\}}
    u_{x_1y_1}^{(L)}(t)
    u_{x_2y_2}^{(L)}(t).
    \label{eq:sm_pairwise_propagation_kernel}
\end{align}
A nonzero matrix element therefore connects an initial configuration with particle separation at least $\ell$ to a configuration with two particles on neighboring sites.

As illustrated in Fig.~\ref{fig:sm_initial_particle_separation}(b), the sum of the displacements of the two particles must be at least $\ell-1$ for them to occupy neighboring sites.
Indeed, the triangle inequality gives
\begin{align}
    |y_1-y_2|
    \leq
    |y_1-x_1|+|x_1-x_2|+|x_2-y_2|
    =
    |x_1-y_1|+1+|x_2-y_2|.
    \label{eq:sm_pairwise_distance_triangle}
\end{align}
Since $|y_1-y_2|\geq\ell$, we obtain
\begin{equation}
    |x_1-y_1|+|x_2-y_2|
    \geq
    \ell-1.
    \label{eq:sm_pairwise_minimum_total_distance}
\end{equation}
This relation is the key to obtaining a faster exponential decay with the initial particle separation.

Applying the bound on the free propagator in Eq.~\eqref{eq:sm_low_density_free_propagator} to Eq.~\eqref{eq:sm_pairwise_propagation_kernel}, we have
\begin{align}
    \left|
        \langle x_1,x_2|T_\ell(t)|y_1,y_2\rangle
    \right|
    \leq
    C_0^2
    e^{-\mu(|x_1-y_1|+|x_2-y_2|)}.
    \label{eq:sm_pairwise_kernel_free_bound}
\end{align}
For a fixed parameter $0<\nu<\mu$, we split the exponential factor into two parts and use
Eq.~\eqref{eq:sm_pairwise_minimum_total_distance} to obtain
\begin{align}
    \left|
        \langle x_1,x_2|T_\ell(t)|y_1,y_2\rangle
    \right|
    \leq
    C_0^2e^{-\nu(\ell-1)}
    e^{-(\mu-\nu)(|x_1-y_1|+|x_2-y_2|)}.
    \label{eq:sm_pairwise_kernel_exponential_bound}
\end{align}
Here, the first exponential factor captures the
suppression due to the initial particle separation,
while the second allows us to sum over particle
positions independently of the chain length.
Equation~\eqref{eq:sm_pairwise_kernel_exponential_bound}
also holds when the matrix element is zero.

\paragraph*{Bounding the two-particle propagation operator.---}
Using Eq.~\eqref{eq:sm_pairwise_kernel_exponential_bound}, we estimate the sum of the absolute values of the matrix elements in each row of $T_\ell(t)$:
\begin{align}
    \sum_{y_1,y_2\in\Lambda_L}
    \left|
        \langle x_1,x_2|T_\ell(t)|y_1,y_2\rangle
    \right|
    \leq
    C_0^2e^{-\nu(\ell-1)}
    \left(
        \sum_{y_1\in\Lambda_L}
        e^{-(\mu-\nu)|x_1-y_1|}
    \right)
    \left(
        \sum_{y_2\in\Lambda_L}
        e^{-(\mu-\nu)|x_2-y_2|}
    \right).
    \label{eq:sm_pairwise_row_sum_bound}
\end{align}
For any $x\in\Lambda_L$, the sum over lattice sites satisfies
\begin{align}
    \sum_{y\in\Lambda_L}
    e^{-(\mu-\nu)|x-y|}
    \leq
    \sum_{m\in\mathbb Z}
    e^{-(\mu-\nu)|m|}
    =
    1+2\sum_{m=1}^{\infty}e^{-(\mu-\nu)m}
    =
    \frac{1+e^{-(\mu-\nu)}}
         {1-e^{-(\mu-\nu)}}.
    \label{eq:sm_pairwise_geometric_series}
\end{align}
The geometric series converges because $\nu<\mu$.
Substituting Eq.~\eqref{eq:sm_pairwise_geometric_series} into Eq.~\eqref{eq:sm_pairwise_row_sum_bound}, we obtain
\begin{align}
    \sup_{x_1,x_2\in\Lambda_L}
    \sum_{y_1,y_2\in\Lambda_L}
    \left|
        \langle x_1,x_2|T_\ell(t)|y_1,y_2\rangle
    \right|
    \leq
    C_0^2e^{-\nu(\ell-1)}
    \left(
        \frac{1+e^{-(\mu-\nu)}}
             {1-e^{-(\mu-\nu)}}
    \right)^2.
    \label{eq:sm_pairwise_uniform_row_bound}
\end{align}
Since the right-hand side of Eq.~\eqref{eq:sm_pairwise_kernel_exponential_bound} depends only on $|x_1-y_1|$ and $|x_2-y_2|$, the same estimate holds for the sum of the absolute
values of the matrix elements in each column:
\begin{align}
    \sup_{y_1,y_2\in\Lambda_L}
    \sum_{x_1,x_2\in\Lambda_L}
    \left|
        \langle x_1,x_2|T_\ell(t)|y_1,y_2\rangle
    \right|
    \leq
    C_0^2e^{-\nu(\ell-1)}
    \left(
        \frac{1+e^{-(\mu-\nu)}}
             {1-e^{-(\mu-\nu)}}
    \right)^2.
    \label{eq:sm_pairwise_uniform_column_bound}
\end{align}

Applying the Schur test to the row and column bounds in Eqs.~\eqref{eq:sm_pairwise_uniform_row_bound} and \eqref{eq:sm_pairwise_uniform_column_bound}, we obtain
\begin{equation}
    \|T_\ell(t)\|
    \leq
    C_0^2e^{-\nu(\ell-1)}
    \left(
        \frac{1+e^{-(\mu-\nu)}}
             {1-e^{-(\mu-\nu)}}
    \right)^2.
    \label{eq:sm_pairwise_operator_norm_bound}
\end{equation}
This bound holds uniformly in time and chain length for any fixed $0<\nu<\mu$.

To obtain a faster exponential decay than that in Theorem~3, we choose $\nu=3\mu/4$ and introduce the constants
\begin{equation}
    C_{\mathrm{pw}}
    =
    C_0^2e^{3\mu/4}
    \left(
        \frac{1+e^{-\mu/4}}
             {1-e^{-\mu/4}}
    \right)^2,
    \quad
    c_{\mathrm{pw}}=\frac{3\mu}{4}.
    \label{eq:sm_pairwise_stability_constants}
\end{equation}
Equation~\eqref{eq:sm_pairwise_operator_norm_bound} then reduces to
\begin{equation}
    \|T_\ell(t)\|
    \leq
    C_{\mathrm{pw}}e^{-c_{\mathrm{pw}}\ell}.
    \label{eq:sm_two_particle_propagation_bound}
\end{equation}
The constants $C_{\mathrm{pw}}$ and $c_{\mathrm{pw}}$ depend only on $F$ and $J$ through $C_0$ and $\mu$.

\paragraph*{Summing over all particle pairs.---}
We now return to the fermionic $N$-particle sector.
Since $\mathcal B_L U_{0,L}(t)P_{N,L}^{(\ell)}$ is the restriction of $\widetilde{\mathcal B}_L\widetilde U_{0,L}(t)\mathsf P^{(\ell)}$ to the antisymmetric subspace, we have
\begin{align}
    \left\|
        \mathcal B_L U_{0,L}(t)P_{N,L}^{(\ell)}
    \right\|
    \leq
    \left\|
        \widetilde{\mathcal B}_L
        \widetilde U_{0,L}(t)
        \mathsf P^{(\ell)}
    \right\|
    \leq
    \sum_{1\leq i<j\leq N}
    \left\|
        \mathsf Q_{ij}
        \widetilde U_{0,L}(t)
        \mathsf P^{(\ell)}
    \right\|,
    \label{eq:sm_pairwise_interaction_sum}
\end{align}
where the second inequality follows from the interaction decomposition in Eq.~\eqref{eq:sm_pairwise_interaction_decomposition} and the triangle inequality.

Combining Eqs.~\eqref{eq:sm_pairwise_two_particle_reduction}, \eqref{eq:sm_two_particle_propagation_bound}, and \eqref{eq:sm_pairwise_interaction_sum}, we obtain
\begin{equation}
    \left\|
        \mathcal B_L U_{0,L}(t)P_{N,L}^{(\ell)}
    \right\|
    \leq
    C_{\mathrm{pw}}
    \binom{N}{2}
    e^{-c_{\mathrm{pw}}\ell}.
    \label{eq:sm_pairwise_interaction_norm_bound}
\end{equation}
The factor $\binom{N}{2}$ arises from the number of distinct particle pairs.

Using Duhamel's formula as in Eq.~\eqref{eq:sm_low_density_duhamel_bound}, we obtain
\begin{align}
    \left\|
        \bigl(U_L(t)-U_{0,L}(t)\bigr)
        P_{N,L}^{(\ell)}
    \right\|
    \leq
    |V||t|
    \sup_{s\in\mathbb R}
    \left\|
        \mathcal B_L U_{0,L}(s)P_{N,L}^{(\ell)}
    \right\|
    \leq
    C_{\mathrm{pw}}|V||t|
    \binom{N}{2}
    e^{-c_{\mathrm{pw}}\ell},
    \label{eq:sm_pairwise_evolution_error}
\end{align}
where the second inequality follows from Eq.~\eqref{eq:sm_pairwise_interaction_norm_bound}.

Combining the exponential bound in Eq.~\eqref{eq:sm_pairwise_evolution_error} with the upper bound of $2$ from unitarity gives Eq.~\eqref{eq:sm_pairwise_stability_bound}.
This completes the proof of the bound stated in Remark~3.1.

\end{markedproof}

\paragraph*{Comparison of the two stability bounds.---}
The bounds in Eqs.~\eqref{eq:sm_low_density_stability} and \eqref{eq:sm_pairwise_stability_bound} exhibit different dependences on the particle number $N$ and the initial particle separation $\ell$.
The estimate in Theorem~3 has a prefactor that grows at most linearly with $N$, whereas the pairwise estimate has a quadratic prefactor but a faster exponential decay with $\ell$.

To quantify the competition between these two effects, we compare the exponential bounds before taking the minimum with $2$.
For $N\geq2$ and $|V||t|>0$, their ratio is
\begin{align}
    \frac{
        C_{\mathrm{pw}}|V||t|
        \binom{N}{2}e^{-c_{\mathrm{pw}}\ell}
    }{
        C_{\mathrm{st}}|V||t|
        \sqrt{N(N-1)}e^{-c_{\mathrm{st}}\ell}
    }
    =
    \frac{C_{\mathrm{pw}}}{2C_{\mathrm{st}}}
    \sqrt{N(N-1)}
    e^{-(c_{\mathrm{pw}}-c_{\mathrm{st}})\ell}.
    \label{eq:sm_stability_bounds_ratio}
\end{align}
Since $c_{\mathrm{pw}}>c_{\mathrm{st}}$ for the choices in Eqs.~\eqref{eq:sm_stability_constants} and \eqref{eq:sm_pairwise_stability_constants}, the ratio decreases exponentially with $\ell$.

Equating the right-hand side of Eq.~\eqref{eq:sm_stability_bounds_ratio} to unity defines the crossover separation
\begin{equation}
    \ell_\times(N)
    \coloneqq
    \frac{1}{c_{\mathrm{pw}}-c_{\mathrm{st}}}
    \ln\left[
        \frac{C_{\mathrm{pw}}}{2C_{\mathrm{st}}}
        \sqrt{N(N-1)}
    \right].
    \label{eq:sm_stability_crossover}
\end{equation}
The pairwise estimate gives a smaller exponential bound for $\ell>\ell_\times(N)$, whereas the estimate in Theorem~3 gives a smaller one for $\ell<\ell_\times(N)$.

At fixed model parameters, the crossover separation grows logarithmically with the particle number:
\begin{align}
    \ell_\times(N)
    =
    \frac{\ln N}{c_{\mathrm{pw}}-c_{\mathrm{st}}}
    +O(1)
   =
    \frac{4}{\mu}\ln N+O(1),
    \quad N\to\infty,
    \label{eq:sm_stability_crossover_scaling}
\end{align}
where the second equality follows from $c_{\mathrm{st}}=\mu/2$ and $c_{\mathrm{pw}}=3\mu/4$.
Thus, an initial separation that grows sufficiently rapidly with $\ln N$ allows the faster exponential decay of the pairwise estimate to overcome its quadratic dependence on $N$.

Note that $\ell_\times(N)$ characterizes the relative strength of the two exponential estimates rather than a transition in the actual dynamics.
When both exponential bounds exceed $2$, their corresponding stability bounds coincide.

The two estimates are therefore complementary.
Combining Eqs.~\eqref{eq:sm_low_density_stability} and \eqref{eq:sm_pairwise_stability_bound}, we obtain
\begin{align}
    \left\|
        \bigl(U_L(t)-U_{0,L}(t)\bigr)
        P_{N,L}^{(\ell)}
    \right\|
    \leq
    \min\Bigl\{
        2,\,
        C_{\mathrm{st}}|V||t|
        \sqrt{N(N-1)}e^{-c_{\mathrm{st}}\ell},
        C_{\mathrm{pw}}|V||t|
        \binom{N}{2}e^{-c_{\mathrm{pw}}\ell}
    \Bigr\}.
    \label{eq:sm_combined_stability_bound}
\end{align}
Neither estimate is claimed to be optimal.

\section{Information propagation under particle confinement}
\label{sec:sm_no_go}

In Sec.~\ref{sec:sm_low_density}, we established a doubly projected commutator bound with a logarithmic light cone for initially well-separated particles at fixed particle
number, valid over distances limited by the initial particle separation.
We now show that information can propagate even when particle motion is strictly confined.
To this end, we consider the pair-hopping model introduced in Theorem~4 of the main text, which conserves the total dipole and admits an invariant subspace with exactly one fermion per dimer.
Although no particles are transferred between dimers within this subspace, their positions within the dimers can change.
These local rearrangements allow information to propagate without changing the Stark energy.

We first derive the exact mapping of the pair-hopping model onto an XX chain in the singly occupied dimer sector.
We then establish an algebraic lower bound on the commutator norm at times proportional to the distance between local observables, ruling out a logarithmic LR bound uniform in
chain length.
Numerical simulations further illustrate this propagation mechanism.
Finally, we discuss the alternative model introduced in Remark~4.1 of the main text, in which hopping occurs only within individual dimers.

\subsection{Pair hopping and XX dynamics in the singly occupied dimer sector}
\label{sec:sm_pair_hopping_setup}

Following Eq.~(13) of the main text, we consider spinless fermions on the open chain $\Lambda_M^{\mathrm p}=\{-2M,\ldots,2M+1\}$ with an integer $M\geq1$.
The Hamiltonian is given by
\begin{equation}
    H_M^{\mathrm p}
    =
    FD_M
    +
    J_{\mathrm p}
    \sum_{x=-2M}^{2M-2}
    \left(
        c_x^\dagger c_{x+3}^\dagger
        c_{x+2}c_{x+1}
        +
        \mathrm{H.c.}
    \right),
    \label{eq:sm_pair_hopping_hamiltonian}
\end{equation}
where
\begin{equation}
    D_M
    =
    \sum_{x\in\Lambda_M^{\mathrm p}}xn_x
    \label{eq:sm_pair_hopping_total_dipole}
\end{equation}
is the total dipole.
Here, $F>0$ is the strength of the Stark field and $J_{\mathrm p}\in\mathbb R\setminus\{0\}$ is the pair-hopping amplitude.

\paragraph*{Conservation of the total dipole.---}
To understand the action of the pair-hopping term, we define
\begin{equation}
    T_x
    \coloneqq
    c_x^\dagger c_{x+3}^\dagger
    c_{x+2}c_{x+1}.
    \label{eq:sm_local_pair_hopping_operator}
\end{equation}
The operator $T_x$ annihilates two fermions at sites $x+1$ and $x+2$ and creates two fermions at sites $x$ and $x+3$.
Together with its Hermitian conjugate, it connects the two local configurations
\begin{equation}
    |0110\rangle
    \longleftrightarrow
    |1001\rangle,
    \label{eq:sm_pair_hopping_configurations}
\end{equation}
where the occupation numbers are ordered from site $x$ to site $x+3$.

\begin{figure}[t]
    \centering
    \includegraphics[width=0.64\linewidth]{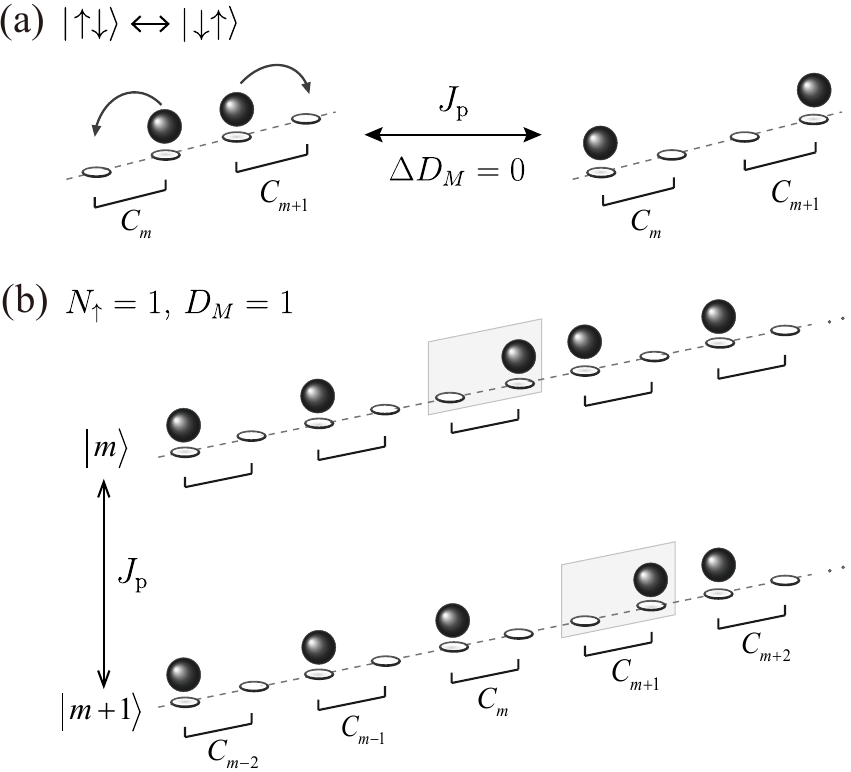}
    \caption{Information propagation through polarization exchange between singly occupied dimers.
    (a) Pair hopping with amplitude $J_{\mathrm p}$ exchanges the configurations $\lvert0110\rangle$ and $\lvert1001\rangle$ on neighboring dimers $C_m$ and $C_{m+1}$, corresponding to $\lvert\uparrow\downarrow\rangle\leftrightarrow\lvert\downarrow\uparrow\rangle$ in the polarization basis.
    The two particles move in opposite directions by one lattice spacing each, preserving the total dipole ($\Delta D_M=0$) and the single occupancy of each dimer.
    (b) Two neighboring basis states $\lvert m\rangle$ and $\lvert m+1\rangle$ in the sector with one polarization excitation, coupled with amplitude $J_{\mathrm p}$.
    The shaded dimers indicate the position of the excitation.
    Only a representative segment of the chain is shown.
    Both states have $N_\uparrow=1$ and $D_M=1$ and therefore the same Stark energy.
    Polarization exchange allows information to propagate along the chain while each dimer remains singly occupied.}
    \label{fig:sm_pair_hopping_polarization}
\end{figure}

This process moves two particles in opposite directions by one lattice spacing each, as illustrated for $x=2m$ in Fig.~\ref{fig:sm_pair_hopping_polarization}(a).
The total dipole is unchanged ($\Delta D_M=0$), since
\begin{equation}
    (x+1)+(x+2)=x+(x+3).
    \label{eq:sm_pair_hopping_dipole_balance}
\end{equation}

At the operator level, the conservation of the total dipole follows from the commutation relations
\begin{equation}
    [D_M,c_x^\dagger]=xc_x^\dagger,
    \quad
    [D_M,c_x]=-xc_x.
    \label{eq:sm_dipole_fermion_commutators}
\end{equation}
Applying these relations to Eq.~\eqref{eq:sm_local_pair_hopping_operator}, we obtain
\begin{align}
    [D_M,T_x]
    =
    \left[x+(x+3)-(x+2)-(x+1)\right]T_x
    =0.
    \label{eq:sm_pair_hopping_dipole_commutator}
\end{align}
The same relation holds for $T_x^\dagger$.
Consequently,
\begin{equation}
    [H_M^{\mathrm p},D_M]=0.
    \label{eq:sm_pair_hopping_dipole_conservation}
\end{equation}
Thus, every eigenspace of $D_M$ is invariant under the time evolution generated by $H_M^{\mathrm p}$.
Within a fixed-dipole sector, the Stark term is proportional to the identity operator and contributes only a global phase to the time evolution.

\paragraph*{Invariant subspace with one fermion per dimer.---}
We partition the chain into $2M+1$ dimers,
\begin{equation}
    C_m=\{2m,2m+1\},
    \quad
    m=-M,\ldots,M.
    \label{eq:sm_dimer_definition}
\end{equation}
Let $\mathcal K_M$ denote the subspace of the fermionic Fock space in which each dimer contains exactly one fermion:
\begin{equation}
    \mathcal K_M
    =
    \left\{
        |\psi\rangle:
        (n_{2m}+n_{2m+1})|\psi\rangle=|\psi\rangle
        \text{ for all }m=-M,\ldots,M
    \right\}.
    \label{eq:sm_singly_occupied_dimer_subspace}
\end{equation}
Since the chain contains $4M+2$ sites and $2M+1$ particles in this subspace, the average particle density is exactly $1/2$.
Unlike the low-density analysis in Sec.~\ref{sec:sm_low_density}, the present construction does not rely on large initial particle separations.

Within each singly occupied dimer, we introduce two local polarization states,
\begin{equation}
    \lvert\uparrow\rangle_m=\lvert01\rangle_{C_m},
    \quad
    \lvert\downarrow\rangle_m=\lvert10\rangle_{C_m},
    \label{eq:sm_dimer_polarization_states}
\end{equation}
corresponding to a particle occupying the right or left site of the dimer, respectively.
The Fock basis states in $\mathcal K_M$ can then be labeled by the polarization of each dimer.
This identifies $\mathcal K_M$ with the Hilbert space of a spin-$1/2$ chain containing $2M+1$ spins.

We now show that $\mathcal K_M$ is invariant under $H_M^{\mathrm p}$.
For a pair-hopping term starting at an even site $x=2m$, the four sites involved are precisely the two neighboring dimers $C_m$ and $C_{m+1}$.
In terms of the polarization states defined in Eq.~\eqref{eq:sm_dimer_polarization_states},
the process in Eq.~\eqref{eq:sm_pair_hopping_configurations} becomes
\begin{equation}
    \lvert\uparrow\rangle_m\lvert\downarrow\rangle_{m+1}
    \longleftrightarrow
    \lvert\downarrow\rangle_m\lvert\uparrow\rangle_{m+1},
    \label{eq:sm_neighboring_polarization_exchange}
\end{equation}
as illustrated in Fig.~\ref{fig:sm_pair_hopping_polarization}(a).
Both dimers remain singly occupied after this process.

In contrast, for a pair-hopping term starting at an odd site $x=2m+1$, the two middle sites belong to the same dimer $C_{m+1}$.
The action of $T_x$ requires both of these sites to be occupied, whereas the action of $T_x^\dagger$ requires both to be empty.
Neither condition is possible in $\mathcal K_M$.
Therefore,
\begin{equation}
    T_{2m+1}|\psi\rangle
    =
    T_{2m+1}^\dagger|\psi\rangle
    =
    0,
    \quad
    |\psi\rangle\in\mathcal K_M,
    \label{eq:sm_odd_pair_hopping_blocked}
\end{equation}
for all odd starting sites included in Eq.~\eqref{eq:sm_pair_hopping_hamiltonian}.

Since the Stark term is diagonal in the Fock basis, it also preserves $\mathcal K_M$.
It follows that
\begin{equation}
    H_M^{\mathrm p}\mathcal K_M
    \subseteq
    \mathcal K_M.
    \label{eq:sm_dimer_subspace_invariance}
\end{equation}
Hence, for any initial state in $\mathcal K_M$, each dimer contains exactly one fermion at all times.
This confinement is exact and does not require a strong Stark field.

\paragraph*{Exact mapping onto an XX chain.---}
We define the local spin raising and lowering operators in the polarization basis as
\begin{equation}
    \tau_m^+
    =
    \lvert\uparrow\rangle_m\langle\downarrow\rvert,
    \quad
    \tau_m^-=(\tau_m^+)^\dagger.
    \label{eq:sm_dimer_spin_operators}
\end{equation}
The operator counting the number of up-polarized dimers is given by
\begin{equation}
    N_\uparrow
    \coloneqq
    \sum_{m=-M}^{M}
    \lvert\uparrow\rangle_m\langle\uparrow\rvert.
    \label{eq:sm_up_polarization_number}
\end{equation}

Within $\mathcal K_M$, the restriction of the local occupation operator to the right site of each dimer is
\begin{equation}
    n_{2m+1}\big|_{\mathcal K_M}
    =
    \lvert\uparrow\rangle_m\langle\uparrow\rvert.
    \label{eq:sm_right_site_polarization_projector}
\end{equation}
Using the single-occupancy condition $n_{2m}+n_{2m+1}=\mathbb{I}$ on $\mathcal K_M$, we obtain
\begin{align}
    D_M\big|_{\mathcal K_M}
    =
    \sum_{m=-M}^{M}
    \left[
        2m(n_{2m}+n_{2m+1})+n_{2m+1}
    \right]\bigg|_{\mathcal K_M}
    =
    \sum_{m=-M}^{M}
    \left(
        2m\mathbb{I}
        +
        \lvert\uparrow\rangle_m\langle\uparrow\rvert
    \right)
    =
    N_\uparrow,
    \label{eq:sm_total_dipole_spin_mapping}
\end{align}
where $\mathbb{I}$ denotes the identity operator on $\mathcal K_M$ and the last equality follows from $\sum_{m=-M}^{M}2m=0$.

To determine the matrix elements of the pair-hopping term, we use the Fock basis with creation operators ordered by increasing site positions.
With this convention, the fermionic anticommutation relations give
\begin{equation}
    T_{2m}|0110\rangle
    =
    |1001\rangle,
    \quad
    T_{2m}^\dagger|1001\rangle
    =
    |0110\rangle
    \label{eq:sm_pair_hopping_matrix_elements}
\end{equation}
on the four sites belonging to $C_m$ and $C_{m+1}$.
Since $T_{2m}$ contains an even number of fermionic operators acting on four consecutive sites, the fermionic signs arising from occupations outside these sites cancel.
Thus,
\begin{equation}
    (T_{2m}+T_{2m}^\dagger)\big|_{\mathcal K_M}
    =
    \tau_m^+\tau_{m+1}^-
    +
    \tau_m^-\tau_{m+1}^+.
    \label{eq:sm_pair_hopping_spin_mapping}
\end{equation}

Combining Eqs.~\eqref{eq:sm_odd_pair_hopping_blocked}, \eqref{eq:sm_total_dipole_spin_mapping}, and \eqref{eq:sm_pair_hopping_spin_mapping}, we obtain the exact XX Hamiltonian
\begin{equation}
    H_M^{\mathrm p}\big|_{\mathcal K_M}
    =
    FN_\uparrow
    +
    J_{\mathrm p}
    \sum_{m=-M}^{M-1}
    \left(
        \tau_m^+\tau_{m+1}^-
        +
        \mathrm{H.c.}
    \right),
    \label{eq:sm_pair_hopping_xx_hamiltonian}
\end{equation}
which is precisely Eq.~(14) of the main text.

The exchange term preserves the number of up-polarized dimers but changes their spatial arrangement.
Accordingly, we have
\begin{equation}
    \left[
        H_M^{\mathrm p}\big|_{\mathcal K_M},
        N_\uparrow
    \right]=0.
    \label{eq:sm_up_polarization_conservation}
\end{equation}
Equation~\eqref{eq:sm_total_dipole_spin_mapping} shows that conservation of the total dipole within $\mathcal K_M$ is equivalent to conservation of
$N_\uparrow$.
It therefore constrains the number of up-polarized dimers, but not their positions along the chain.
The Stark field does not introduce an energy mismatch between configurations related by the exchange process in Eq.~\eqref{eq:sm_neighboring_polarization_exchange}.

\paragraph*{Dynamics in the sector with one polarization excitation.---}
To study the propagation of polarization, we restrict the XX Hamiltonian to the invariant subspace
\begin{equation}
    \mathcal K_{M,1}
    =
    \left\{
        |\psi\rangle\in\mathcal K_M:
        N_\uparrow|\psi\rangle=|\psi\rangle
    \right\}.
    \label{eq:sm_single_polarization_sector}
\end{equation}
Every Fock basis state in this subspace contains exactly one up-polarized dimer, while all other dimers are down-polarized.

We denote the basis state in which the only up-polarized dimer is located at $m$ by
\begin{equation}
    |m\rangle
    =
    \tau_m^+
    \bigotimes_{j=-M}^{M}\lvert\downarrow\rangle_j,
    \quad
    m=-M,\ldots,M.
    \label{eq:sm_single_polarization_basis}
\end{equation}
These states form an orthonormal basis of $\mathcal K_{M,1}$, whose dimension is $2M+1$.

By Eq.~\eqref{eq:sm_total_dipole_spin_mapping}, the condition $N_\uparrow=1$ in $\mathcal K_{M,1}$ fixes the total dipole at $D_M=1$.
The Stark term therefore reduces to $F\mathbb{I}$.
The exchange term moves the polarization excitation between neighboring dimers.
Consequently, Eq.~\eqref{eq:sm_pair_hopping_xx_hamiltonian} reduces to
\begin{equation}
    H_M^{\mathrm p}\big|_{\mathcal K_{M,1}}
    =
    F\mathbb{I}
    +
    h_M^{\mathrm{pol}},
    \label{eq:sm_single_polarization_hamiltonian}
\end{equation}
where $\mathbb{I}$ now denotes the identity operator on $\mathcal K_{M,1}$ and
\begin{equation}
    h_M^{\mathrm{pol}}
    =
    J_{\mathrm p}
    \sum_{m=-M}^{M-1}
    \left(
        |m+1\rangle\langle m|
        +
        |m\rangle\langle m+1|
    \right)
    \label{eq:sm_polarization_hopping_hamiltonian}
\end{equation}
is the effective tight-binding Hamiltonian describing the propagation of the polarization excitation.

Figure~\ref{fig:sm_pair_hopping_polarization}(b) illustrates the coupling between the basis states $\lvert m\rangle$ and $\lvert m+1\rangle$ with matrix element $J_{\mathrm p}$.
Through such local polarization exchanges, the excitation can propagate along the chain without transferring particles between dimers.

The time evolution within this subspace is therefore given by
\begin{equation}
    e^{-itH_M^{\mathrm p}}\big|_{\mathcal K_{M,1}}
    =
    e^{-itF}e^{-ith_M^{\mathrm{pol}}}.
    \label{eq:sm_single_polarization_evolution}
\end{equation}
Unlike the single-particle Stark Hamiltonian in Eq.~\eqref{eq:sm_linear_stark_hamiltonian}, the effective Hamiltonian $h_M^{\mathrm{pol}}$ contains no position-dependent potential.
The Stark field enters only through the global phase $e^{-itF}$, which does not affect polarization propagation.

\paragraph*{Local polarization projectors.---}
To quantify information propagation between dimers, we introduce the local observable
\begin{equation}
    A_m
    \coloneqq
    ({\mathbb{I}}-n_{2m})n_{2m+1}.
    \label{eq:sm_local_polarization_projector}
\end{equation}
The operator $A_m$ is an orthogonal projector supported on $C_m$ and satisfies $\|A_m\|=1$.
It detects whether the dimer is in the configuration $|01\rangle_{C_m}$.

Within the singly occupied dimer sector, we have
\begin{equation}
    A_m\big|_{\mathcal K_M}
    =
    \lvert\uparrow\rangle_m\langle\uparrow\rvert.
    \label{eq:sm_polarization_projector_spin_mapping}
\end{equation}
Restricting further to $\mathcal K_{M,1}$ gives
\begin{equation}
    A_m\big|_{\mathcal K_{M,1}}
    =
    |m\rangle\langle m|.
    \label{eq:sm_polarization_projector_rank_one}
\end{equation}
Thus, within the sector with one polarization excitation, $A_m$ detects the excitation at dimer $m$.

We consider the commutator between the time-evolved observable $A_0$ and the observable $A_r$,
\begin{equation}
    \left[
        e^{itH_M^{\mathrm p}}A_0e^{-itH_M^{\mathrm p}},
        A_r
    \right],
    \quad
    1\leq r\leq M.
    \label{eq:sm_pair_hopping_commutator}
\end{equation}
Here, $r$ measures the separation between the two observables in dimer spacings.
Since their supports are $C_0=\{0,1\}$ and $C_r=\{2r,2r+1\}$, the distance between their supports in lattice spacings is
\begin{equation}
    \min_{x\in C_0,\,y\in C_r}|x-y|
    =
    2r-1.
    \label{eq:sm_polarization_observable_distance}
\end{equation}

Both the Hamiltonian and the local polarization projectors preserve $\mathcal K_{M,1}$.
The norm of the commutator restricted to this subspace therefore provides a lower bound on its norm in the full fermionic Fock space.
In the following subsection, we use this observation and the effective hopping Hamiltonian in Eq.~\eqref{eq:sm_polarization_hopping_hamiltonian} to prove Theorem~4.

\subsection{Proof of Theorem 4}
\label{sec:sm_no_go_proof}

\begin{maintheoremfour}[\textbf{No-go for logarithmic LR bounds}]
For fixed $J_{\mathrm p}\neq0$, set $M=2r$ and $t_r=r/(2|J_{\mathrm p}|)$.
There exist $c>0$ and $r_0\geq1$, both independent of $F$, such that the following bound holds for all $F>0$ and integers $r\geq r_0$:
\begin{equation}
    \left\|
        \left[
            e^{it_rH_{2r}^{\mathrm p}}
            A_0
            e^{-it_rH_{2r}^{\mathrm p}},
            A_r
        \right]
    \right\|
    \geq
    cr^{-1/3}.
    \label{eq:sm_no_go_commutator_lower_bound}
\end{equation}
Consequently, no LR bound with a logarithmic light cone holds uniformly in $M$ for the family $\{H_M^{\mathrm p}\}_{M\geq1}$.
\end{maintheoremfour}

\begin{markedproof}{Theorem~4}

Following Appendix~D of the End Matter, the proof proceeds in three steps.
First, we express the commutator norm within $\mathcal K_{M,1}$ in terms of the propagation amplitude of a single polarization excitation.
Next, we estimate this amplitude at times proportional to the distance between the observables, taking into account the open boundaries of the finite chain.
Finally, we show that the resulting algebraic lower bound is incompatible with a logarithmic LR bound uniform in chain length.

\subsubsection{Commutator norm for local polarization projectors}
\label{sec:sm_polarization_commutator_norm}

We first consider an arbitrary integer $M\geq1$.
For $-M\leq r\leq M$, we define the propagation amplitude of a polarization excitation from dimer $0$ to dimer $r$ by
\begin{equation}
    u_M(r,t)
    \coloneqq
    \langle r\rvert
    e^{-ith_M^{\mathrm{pol}}}
    \lvert0\rangle,
    \label{eq:sm_polarization_propagator}
\end{equation}
where $h_M^{\mathrm{pol}}$ is the effective Hamiltonian in Eq.~\eqref{eq:sm_polarization_hopping_hamiltonian}.
We also define its magnitude as
\begin{equation}
    a_M(r,t)\coloneqq|u_M(r,t)|.
    \label{eq:sm_polarization_propagation_magnitude}
\end{equation}
Since the time evolution is unitary, $0\leq a_M(r,t)\leq1$.

Recall from Eq.~\eqref{eq:sm_polarization_projector_rank_one} that the local observable $A_m$ reduces to the rank-one projector $\lvert m\rangle\langle m\rvert$ within $\mathcal K_{M,1}$.
We write the Heisenberg evolution of $A_0$ as
\begin{equation}
    A_0(t)
    \coloneqq
    e^{itH_M^{\mathrm p}}A_0e^{-itH_M^{\mathrm p}}.
    \label{eq:sm_evolved_polarization_projector}
\end{equation}
Using Eq.~\eqref{eq:sm_single_polarization_evolution}, we obtain
\begin{align}
    A_0(t)\big|_{\mathcal K_{M,1}}
    =
    e^{ith_M^{\mathrm{pol}}}
    \lvert0\rangle\langle0\rvert
    e^{-ith_M^{\mathrm{pol}}}
    =
    \lvert\chi_M(t)\rangle
    \langle\chi_M(t)\rvert,
    \label{eq:sm_evolved_rank_one_projector}
\end{align}
where
\begin{equation}
    \lvert\chi_M(t)\rangle
    \coloneqq
    e^{ith_M^{\mathrm{pol}}}\lvert0\rangle.
    \label{eq:sm_evolved_projector_state}
\end{equation}
The global Stark phase cancels in the Heisenberg evolution, so the restricted observable is independent of $F$.

Thus, within $\mathcal K_{M,1}$, the commutator becomes
\begin{equation}
    [A_0(t),A_r]\big|_{\mathcal K_{M,1}}
    =
    \left[
        \lvert\chi_M(t)\rangle
        \langle\chi_M(t)\rvert,
        \lvert r\rangle\langle r\rvert
    \right].
    \label{eq:sm_rank_one_commutator_reduction}
\end{equation}
The norm of this commutator is determined entirely by the overlap between $\lvert\chi_M(t)\rangle$ and $\lvert r\rangle$.

For notational simplicity, we write
\begin{equation}
    \alpha\coloneqq
    \langle r|\chi_M(t)\rangle,
    \quad
    a\coloneqq|\alpha|.
    \label{eq:sm_rank_one_overlap}
\end{equation}
The Hamiltonian $h_M^{\mathrm{pol}}$ is real and symmetric in the basis $\{\lvert m\rangle\}$.
Consequently,
\begin{equation}
    \alpha
    =
    \langle r\rvert
    e^{ith_M^{\mathrm{pol}}}
    \lvert0\rangle
    =
    u_M(r,t)^*,
    \label{eq:sm_rank_one_overlap_propagator}
\end{equation}
which implies $a=a_M(r,t)$.

If $a=0$, the two states are orthogonal and their projectors commute.
If $a=1$, the two states differ only by a global phase and their projectors coincide.
In both cases, the commutator is zero.

For $0<a<1$, we introduce the normalized state
\begin{equation}
    \lvert w\rangle
    \coloneqq
    \frac{
        \lvert\chi_M(t)\rangle-\alpha\lvert r\rangle
    }{\sqrt{1-a^2}}.
    \label{eq:sm_orthogonal_projector_state}
\end{equation}
By construction, $\langle r|w\rangle=0$ and $\langle w|w\rangle=1$.
The state $\lvert\chi_M(t)\rangle$ can therefore be written as
\begin{equation}
    \lvert\chi_M(t)\rangle
    =
    \alpha\lvert r\rangle
    +
    \sqrt{1-a^2}\lvert w\rangle.
    \label{eq:sm_projector_state_decomposition}
\end{equation}

In the orthonormal basis $\{\lvert r\rangle,\lvert w\rangle\}$, the two projectors in Eq.~\eqref{eq:sm_rank_one_commutator_reduction} are represented by
\begin{equation}
    \lvert r\rangle\langle r\rvert
    =
    \begin{pmatrix}
        1&0\\
        0&0
    \end{pmatrix},
    \quad
    \lvert\chi_M(t)\rangle\langle\chi_M(t)\rvert
    =
    \begin{pmatrix}
        a^2&\alpha\sqrt{1-a^2}\\
        \alpha^*\sqrt{1-a^2}&1-a^2
    \end{pmatrix}.
    \label{eq:sm_rank_one_projector_matrices}
\end{equation}
Both projectors act as zero on the orthogonal complement of this two-dimensional subspace.

Computing their commutator gives
\begin{equation}
    [A_0(t),A_r]\big|_{\operatorname{span}
    \{\lvert r\rangle,\lvert w\rangle\}}
    =
    \begin{pmatrix}
        0&-\alpha\sqrt{1-a^2}\\
        \alpha^*\sqrt{1-a^2}&0
    \end{pmatrix}.
    \label{eq:sm_rank_one_commutator_matrix}
\end{equation}
Denoting this matrix by $K$, we find
\begin{equation}
    K^\dagger K
    =
    a^2(1-a^2)
    \begin{pmatrix}
        1&0\\
        0&1
    \end{pmatrix}.
    \label{eq:sm_rank_one_commutator_squared}
\end{equation}
Therefore, the operator norm is
\begin{equation}
    \|K\|
    =
    a\sqrt{1-a^2}.
    \label{eq:sm_rank_one_commutator_norm}
\end{equation}
This expression also holds for $a=0$ and $a=1$.

Restoring $a=a_M(r,t)$, we define
\begin{align}
    \mathcal C_M(r,t)
    \coloneqq
    \left\|
        [A_0(t),A_r]\big|_{\mathcal K_{M,1}}
    \right\|
    =
    a_M(r,t)\sqrt{1-a_M(r,t)^2}.
    \label{eq:sm_restricted_commutator_norm}
\end{align}
Equation~\eqref{eq:sm_restricted_commutator_norm} gives the exact commutator norm within the sector with one polarization excitation.

Since both $A_0(t)$ and $A_r$ preserve $\mathcal K_{M,1}$, the norm of their commutator
in the full fermionic Fock space satisfies
\begin{equation}
    \|[A_0(t),A_r]\|
    \geq
    \mathcal C_M(r,t)
    =
    a_M(r,t)\sqrt{1-a_M(r,t)^2}.
    \label{eq:sm_full_commutator_lower_bound}
\end{equation}
It is therefore sufficient to establish a suitable lower bound on $\mathcal C_M(r,t)$ to rule out a logarithmic LR bound for the original fermionic model.

\subsubsection{Propagation amplitude on a finite chain}
\label{sec:sm_finite_chain_polarization_propagation}

We now estimate the propagation amplitude in Eq.~\eqref{eq:sm_polarization_propagator} at the time
\begin{equation}
    t_r=\frac{r}{2|J_{\mathrm p}|},
    \quad
    M=2r,
    \label{eq:sm_ballistic_time_chain_size}
\end{equation}
as specified in Theorem~4.
To this end, we first compute the corresponding propagation amplitude on an infinite chain and then bound the error arising from the finite chain boundaries.

\paragraph*{Propagation on an infinite chain.---}
We consider the tight-binding Hamiltonian on
$\ell^2(\mathbb Z)$,
\begin{equation}
    h_\infty^{\mathrm{pol}}
    =
    J_{\mathrm p}
    \sum_{m\in\mathbb Z}
    \left(
        \lvert m+1\rangle\langle m\rvert
        +
        \lvert m\rangle\langle m+1\rvert
    \right).
    \label{eq:sm_infinite_polarization_hamiltonian}
\end{equation}
Equivalently, $h_\infty^{\mathrm{pol}}=J_{\mathrm p}(S+S^\dagger)$, where $S$ is the bilateral shift operator defined by $S\lvert m\rangle=\lvert m+1\rangle$.
The dispersion relation of $h_\infty^{\mathrm{pol}}$ is
\begin{equation}
    \epsilon(k)=2J_{\mathrm p}\cos k,
    \quad
    k\in[-\pi,\pi].
    \label{eq:sm_polarization_dispersion}
\end{equation}
The corresponding group velocity is
\begin{equation}
    v(k)
    =
    \frac{d\epsilon(k)}{dk}
    =
    -2J_{\mathrm p}\sin k.
    \label{eq:sm_polarization_group_velocity}
\end{equation}
Thus, the maximum magnitude of the group velocity is $2|J_{\mathrm p}|$ in units of dimer spacings.
The time $t_r$ in Eq.~\eqref{eq:sm_ballistic_time_chain_size} therefore corresponds to the ballistic front of the infinite-chain dynamics.

We define the infinite-chain propagation amplitude by
\begin{equation}
    u_\infty(r,t)
    \coloneqq
    \langle r\rvert
    e^{-ith_\infty^{\mathrm{pol}}}
    \lvert0\rangle.
    \label{eq:sm_infinite_polarization_propagator}
\end{equation}
Fourier transformation gives
\begin{equation}
    u_\infty(r,t)
    =
    \frac{1}{2\pi}
    \int_{-\pi}^{\pi}dk\,
    e^{ikr}e^{-2iJ_{\mathrm p}t\cos k}.
    \label{eq:sm_infinite_propagator_fourier}
\end{equation}
Using the standard expansion
\begin{equation}
    e^{-iz\cos k}
    =
    \sum_{n\in\mathbb Z}
    (-i)^n\mathrm J_n(z)e^{ink},
    \label{eq:sm_bessel_fourier_expansion}
\end{equation}
where $\mathrm J_n(z)$ denotes the Bessel function of the first kind, one finds
\begin{align}
    u_\infty(r,t)
    =
    (-i)^{-r}\mathrm J_{-r}(2J_{\mathrm p}t)
    =
    (-i)^r\mathrm J_r(2J_{\mathrm p}t).
    \label{eq:sm_infinite_propagator_bessel}
\end{align}
The second equality follows from $\mathrm J_{-r}(z)=(-1)^r\mathrm J_r(z)$ for integer $r$.

At the time $t_r$, we have
$2J_{\mathrm p}t_r=\operatorname{sgn}(J_{\mathrm p})r$.
Since $\mathrm J_r(-z)=(-1)^r\mathrm J_r(z)$, it follows
that
\begin{equation}
    |u_\infty(r,t_r)|
    =
    |\mathrm J_r(r)|.
    \label{eq:sm_infinite_ballistic_amplitude}
\end{equation}

\paragraph*{Controlling the finite-chain boundary error.---}
The infinite-chain result in Eq.~\eqref{eq:sm_infinite_ballistic_amplitude} does not directly establish a bound for the finite chain.
We therefore compare the two propagation amplitudes by expanding their time evolution operators in powers of the corresponding Hamiltonians.

For $M=2r$, the finite-chain Hamiltonian $h_{2r}^{\mathrm{pol}}$ acts on the dimer labels
$-2r,\ldots,2r$.
Its matrix elements agree with those of $h_\infty^{\mathrm{pol}}$ on this interval, except that hopping beyond either boundary is absent.

The propagation amplitude on the finite chain is
\begin{equation}
    u_{2r}(r,t)
    =
    \sum_{n=0}^{\infty}
    \frac{(-it)^n}{n!}
    \langle r\rvert
    (h_{2r}^{\mathrm{pol}})^n
    \lvert0\rangle,
    \label{eq:sm_finite_propagator_series}
\end{equation}
while the infinite-chain amplitude is
\begin{equation}
    u_\infty(r,t)
    =
    \sum_{n=0}^{\infty}
    \frac{(-it)^n}{n!}
    \langle r\rvert
    (h_\infty^{\mathrm{pol}})^n
    \lvert0\rangle.
    \label{eq:sm_infinite_propagator_series}
\end{equation}
Both series converge absolutely because the hopping Hamiltonians are bounded.

Each matrix element $\langle r\rvert(h_\infty^{\mathrm{pol}})^n\lvert0\rangle$ is a sum over paths of $n$ nearest-neighbor hops from dimer $0$ to dimer $r$.
Each path contributes a factor $J_{\mathrm p}^n$.
The corresponding finite-chain matrix element contains only paths that remain within the interval $\{-2r,\ldots,2r\}$.

The two matrix elements differ only if a path from $0$ to $r$ visits a site outside this interval.
A path that leaves through the right boundary must first reach dimer $2r+1$ and then return to dimer $r$.
It requires at least
\begin{equation}
    |2r+1|+|2r+1-r|
    =
    3r+2
    \label{eq:sm_right_boundary_path_length}
\end{equation}
hops.
Similarly, a path that leaves through the left boundary must visit dimer $-2r-1$ and requires at least
\begin{equation}
    |-2r-1|+|-2r-1-r|
    =
    5r+2
    \label{eq:sm_left_boundary_path_length}
\end{equation}
hops.
Hence, the shortest path from $0$ to $r$ that leaves the finite chain contains $3r+2$ hops.
It follows that
\begin{equation}
    \langle r\rvert
    (h_{2r}^{\mathrm{pol}})^n
    \lvert0\rangle
    =
    \langle r\rvert
    (h_\infty^{\mathrm{pol}})^n
    \lvert0\rangle
    \label{eq:sm_finite_infinite_moment_equality}
\end{equation}
for every integer $0\leq n\leq3r+1$.
Consequently, the series in Eqs.~\eqref{eq:sm_finite_propagator_series} and \eqref{eq:sm_infinite_propagator_series} agree through order $3r+1$.

Both hopping Hamiltonians satisfy
\begin{equation}
    \|h_{2r}^{\mathrm{pol}}\|\leq2|J_{\mathrm p}|,
    \quad
    \|h_\infty^{\mathrm{pol}}\|\leq2|J_{\mathrm p}|.
    \label{eq:sm_polarization_hamiltonian_norms}
\end{equation}
Indeed, each Hamiltonian is the sum of a right-shift operator and its adjoint, multiplied by $J_{\mathrm p}$, and the norm of each shift operator is at most one.

Subtracting Eq.~\eqref{eq:sm_infinite_propagator_series} from Eq.~\eqref{eq:sm_finite_propagator_series} and using Eqs.~\eqref{eq:sm_finite_infinite_moment_equality} and \eqref{eq:sm_polarization_hamiltonian_norms}, we obtain
\begin{align}
    |u_{2r}(r,t)-u_\infty(r,t)|
    &\leq
    \sum_{n=3r+2}^{\infty}
    \frac{|t|^n}{n!}
    \left(
        \|h_{2r}^{\mathrm{pol}}\|^n
        +
        \|h_\infty^{\mathrm{pol}}\|^n
    \right)
    \nonumber\\
    &\leq
    2\sum_{n=3r+2}^{\infty}
    \frac{(2|J_{\mathrm p}||t|)^n}{n!}.
    \label{eq:sm_finite_chain_boundary_error_general}
\end{align}
At the ballistic time $t_r$, the relation $2|J_{\mathrm p}|t_r=r$ gives
\begin{equation}
    |u_{2r}(r,t_r)-u_\infty(r,t_r)|
    \leq
    2\sum_{n=3r+2}^{\infty}
    \frac{r^n}{n!}.
    \label{eq:sm_ballistic_boundary_error_series}
\end{equation}

To estimate this series, we set $n_0=3r+2$.
For every $n\geq n_0$, the ratio of consecutive terms satisfies
\begin{equation}
    \frac{r^{n+1}/(n+1)!}{r^n/n!}
    =
    \frac{r}{n+1}
    \leq
    \frac{r}{3r+3}
    <
    \frac{1}{3}.
    \label{eq:sm_boundary_error_series_ratio}
\end{equation}
Thus, the series is bounded by a geometric series:
\begin{align}
    2\sum_{n=n_0}^{\infty}\frac{r^n}{n!}
    \leq
    2\frac{r^{n_0}}{n_0!}
    \sum_{j=0}^{\infty}
    \left(\frac{1}{3}\right)^j
    =
    3\frac{r^{n_0}}{n_0!}.
    \label{eq:sm_boundary_error_geometric_bound}
\end{align}
Using the factorial inequality $n!\geq(n/e)^n$, we further obtain
\begin{align}
    3\frac{r^{n_0}}{n_0!}
    \leq
    3\left(\frac{er}{n_0}\right)^{n_0}
    \leq
    3\left(\frac{e}{3}\right)^{3r+2},
    \label{eq:sm_boundary_error_factorial_bound}
\end{align}
where the last inequality follows from $n_0\geq3r$.

Combining Eqs.~\eqref{eq:sm_ballistic_boundary_error_series}, \eqref{eq:sm_boundary_error_geometric_bound}, and \eqref{eq:sm_boundary_error_factorial_bound}, we obtain
\begin{equation}
    |u_{2r}(r,t_r)-u_\infty(r,t_r)|
    \leq
    3\left(\frac{e}{3}\right)^{3r+2}.
    \label{eq:sm_finite_infinite_ballistic_error}
\end{equation}
Since $e/3<1$, the boundary correction is exponentially small in $r$.

We now write
\begin{equation}
    a_r\coloneqq a_{2r}(r,t_r)
    =
    |u_{2r}(r,t_r)|.
    \label{eq:sm_ballistic_finite_amplitude}
\end{equation}
Using the reverse triangle inequality and Eq.~\eqref{eq:sm_infinite_ballistic_amplitude}, we obtain
\begin{equation}
    \left|a_r-|\mathrm J_r(r)|\right|
    \leq
    3\left(\frac{e}{3}\right)^{3r+2}.
    \label{eq:sm_finite_bessel_amplitude_comparison}
\end{equation}
This estimate shows that the finite-chain propagation amplitude retains the leading asymptotic behavior of the infinite-chain amplitude at the ballistic time.

\paragraph*{Algebraic decay at the ballistic front.---}
The large-order asymptotic expansion of the Bessel function at equal order and argument gives
\begin{equation}
    \mathrm J_r(r)
    =
    c_{\mathrm B}r^{-1/3}
    +
    o(r^{-1/3}),
    \quad
    r\to\infty,
    \label{eq:sm_bessel_ballistic_asymptotics}
\end{equation}
where
\begin{equation}
    c_{\mathrm B}
    \coloneqq
    2^{1/3}\operatorname{Ai}(0)>0,
    \label{eq:sm_bessel_airy_coefficient}
\end{equation}
and $\operatorname{Ai}$ denotes the Airy function.

Because the boundary correction in Eq.~\eqref{eq:sm_finite_bessel_amplitude_comparison} decays exponentially with $r$, it is asymptotically smaller than $r^{-1/3}$.
Combining Eqs.~\eqref{eq:sm_finite_bessel_amplitude_comparison} and \eqref{eq:sm_bessel_ballistic_asymptotics}, we obtain
\begin{equation}
    a_r
    =
    c_{\mathrm B}r^{-1/3}
    +
    o(r^{-1/3}).
    \label{eq:sm_finite_ballistic_amplitude_asymptotics}
\end{equation}
In particular, $a_r\to0$ as $r\to\infty$.

Substituting Eq.~\eqref{eq:sm_finite_ballistic_amplitude_asymptotics} into the exact expression for the restricted commutator norm in Eq.~\eqref{eq:sm_restricted_commutator_norm}, we obtain
\begin{align}
    \mathcal C_{2r}(r,t_r)
    =
    a_r\sqrt{1-a_r^2}
    =
    c_{\mathrm B}r^{-1/3}
    +
    o(r^{-1/3}),
    \quad
    r\to\infty.
    \label{eq:sm_ballistic_commutator_asymptotics}
\end{align}
Thus, the commutator norm within the sector with one polarization excitation decays algebraically, rather than exponentially, along the ballistic front.

More explicitly, there exists an integer $r_0\geq1$ such that for all $r\geq r_0$,
\begin{equation}
    a_r\geq\frac{c_{\mathrm B}}{2}r^{-1/3},
    \quad
    \sqrt{1-a_r^2}\geq\frac{1}{2}.
    \label{eq:sm_ballistic_amplitude_explicit_lower_bounds}
\end{equation}
Consequently,
\begin{equation}
    \mathcal C_{2r}(r,t_r)
    \geq
    \frac{c_{\mathrm B}}{4}r^{-1/3},
    \quad
    r\geq r_0.
    \label{eq:sm_restricted_ballistic_lower_bound}
\end{equation}
Using the lower bound on the full commutator norm in Eq.~\eqref{eq:sm_full_commutator_lower_bound}, we finally obtain
\begin{equation}
    \left\|
        \left[
            e^{it_rH_{2r}^{\mathrm p}}
            A_0
            e^{-it_rH_{2r}^{\mathrm p}},
            A_r
        \right]
    \right\|
    \geq
    cr^{-1/3},
    \quad
    r\geq r_0,
    \label{eq:sm_full_ballistic_commutator_lower_bound}
\end{equation}
with $c=c_{\mathrm B}/4$.
Both $c$ and $r_0$ are independent of the Stark field strength $F$, since the restricted commutator norm is exactly independent of $F$.

\subsubsection{Excluding a logarithmic LR bound uniform in chain length}
\label{sec:sm_excluding_logarithmic_light_cone}

We now show that the algebraic lower bound in Eq.~\eqref{eq:sm_full_ballistic_commutator_lower_bound} is incompatible with a logarithmic LR bound.
Recall from Eq.~\eqref{eq:sm_polarization_observable_distance} that the distance between the supports of $A_0$ and $A_r$ is $2r-1$ in units of physical lattice spacings.
The two observables satisfy $\|A_0\|=\|A_r\|=1$.

Suppose that for fixed $F>0$ and $J_{\mathrm p}\neq0$, the family of Hamiltonians
$\{H_M^{\mathrm p}\}_{M\geq1}$ obeys an LR bound with a logarithmic light cone uniform in chain length.
In particular, suppose that there exist constants $C,\lambda,t_0>0$ and a finite exponent $p\geq0$, all independent of the chain size $M$, the dimer separation $r$, and time $t$, such that
\begin{equation}
    \left\|
        \left[
            e^{itH_M^{\mathrm p}}
            A_0
            e^{-itH_M^{\mathrm p}},
            A_r
        \right]
    \right\|
    \leq
    C
    \left(1+\frac{|t|}{t_0}\right)^p
    e^{-\lambda(2r-1)}
    \label{eq:sm_assumed_logarithmic_lr_bound}
\end{equation}
for all $t\in\mathbb R$ and integers $M\geq r\geq1$.
The constants are allowed to depend on $F$ and $J_{\mathrm p}$.

This form includes the usual LR bound with a logarithmic light cone, since
\begin{align}
    \exp\left[
        -\lambda\left(
            2r-1
            -
            v\ln\left(1+\frac{|t|}{t_0}\right)
        \right)
    \right]
    =
    \left(1+\frac{|t|}{t_0}\right)^{\lambda v}
    e^{-\lambda(2r-1)}.
    \label{eq:sm_logarithmic_cone_polynomial_time}
\end{align}

By assumption, Eq.~\eqref{eq:sm_assumed_logarithmic_lr_bound} must also hold for the sequence of chain sizes $M=2r$ and times $t_r=r/(2|J_{\mathrm p}|)$.
Therefore,
\begin{align}
    \left\|
        \left[
            e^{it_rH_{2r}^{\mathrm p}}
            A_0
            e^{-it_rH_{2r}^{\mathrm p}},
            A_r
        \right]
    \right\|
   \leq
    C
    \left(
        1+\frac{r}{2|J_{\mathrm p}|t_0}
    \right)^p
    e^{-\lambda(2r-1)}.
    \label{eq:sm_assumed_lr_at_ballistic_time}
\end{align}

Combining this inequality with Eq.~\eqref{eq:sm_full_ballistic_commutator_lower_bound}, we obtain
\begin{equation}
    cr^{-1/3}
    \leq
    C
    \left(
        1+\frac{r}{2|J_{\mathrm p}|t_0}
    \right)^p
    e^{-\lambda(2r-1)}
    \label{eq:sm_logarithmic_lr_contradiction}
\end{equation}
for all sufficiently large integers $r$. Multiplying both sides by $r^{1/3}$ and taking
$r\to\infty$, we find
\begin{equation}
    c
    \leq
    \lim_{r\to\infty}
    Cr^{1/3}
    \left(
        1+\frac{r}{2|J_{\mathrm p}|t_0}
    \right)^p
    e^{-\lambda(2r-1)}
    =
    0.
    \label{eq:sm_logarithmic_lr_limiting_contradiction}
\end{equation}
The limit is zero because an exponential decay in $r$ dominates any finite power of $r$.
This contradicts $c>0$.

Therefore, no LR bound of the form Eq.~\eqref{eq:sm_assumed_logarithmic_lr_bound} can hold uniformly in chain length for the family $\{H_M^{\mathrm p}\}_{M\geq1}$, even when the Stark field strength is arbitrarily large.
This completes the proof of Theorem~4.

\end{markedproof}

Theorem~4 demonstrates that particle confinement does not necessarily imply a logarithmic light cone for information propagation.
As illustrated in Fig.~\ref{fig:sm_pair_hopping_polarization}, each fermion remains confined to its own dimer within $\mathcal K_M$, but polarization can be exchanged between neighboring dimers.
Since these exchanges conserve the total dipole, the Stark field cannot suppress them through an energy mismatch.
The resulting algebraic commutator lower bound at the ballistic time provides a rigorous example of information propagation under exact particle confinement.

\subsection{Numerical results for ballistic commutator propagation}
\label{sec:sm_ballistic_numerics}

To illustrate the information propagation established in Theorem~4, we numerically evaluate the commutator norm $\mathcal C_M(r,t)$ within the sector with one polarization excitation.
According to Eq.~\eqref{eq:sm_restricted_commutator_norm}, this quantity is determined exactly by the propagation amplitude $u_M(r,t)$ defined in Eq.~\eqref{eq:sm_polarization_propagator}.
Recall that $\mathcal C_M(r,t)$ provides a lower bound on the commutator norm in the full fermionic Fock space and is independent of the Stark field strength $F$.

\paragraph*{Exact propagator on a finite open chain.---}
To evaluate $u_M(r,t)$, we use the spectral decomposition of the effective Hamiltonian $h_M^{\mathrm{pol}}$ in Eq.~\eqref{eq:sm_polarization_hopping_hamiltonian}.
For a chain of $2M+1$ dimers with open boundaries, the normalized eigenstates are
\begin{equation}
    \lvert\varphi_k\rangle
    =
    \frac{1}{\sqrt{M+1}}
    \sum_{m=-M}^{M}
    \sin[(m+M+1)\theta_k]\lvert m\rangle,
    \label{eq:sm_finite_polarization_eigenstates}
\end{equation}
where
\begin{equation}
    \theta_k=\frac{\pi k}{2M+2},
    \quad
    k=1,\ldots,2M+1.
    \label{eq:sm_finite_polarization_wave_numbers}
\end{equation}
The corresponding eigenvalues are
\begin{equation}
    \epsilon_k=2J_{\mathrm p}\cos\theta_k.
    \label{eq:sm_finite_polarization_eigenvalues}
\end{equation}

Using these eigenstates and eigenvalues, we obtain
\begin{align}
    u_M(r,t)
    &=
    \sum_{k=1}^{2M+1}
    e^{-it\epsilon_k}
    \langle r|\varphi_k\rangle
    \langle\varphi_k|0\rangle
    \nonumber\\
    &=
    \frac{1}{M+1}
    \sum_{k=1}^{2M+1}
    \sin[(r+M+1)\theta_k]
    \sin\left(\frac{\pi k}{2}\right)
    e^{-2iJ_{\mathrm p}t\cos\theta_k}.
    \label{eq:sm_finite_polarization_spectral_sum}
\end{align}
Since the initial polarization excitation is located at the central dimer, only eigenstates with odd $k$ contribute to the propagation amplitude.
For odd $k$, the product of the two sine functions in Eq.~\eqref{eq:sm_finite_polarization_spectral_sum} reduces to $\cos(r\theta_k)$.
Consequently,
\begin{equation}
    u_M(r,t)
    =
    \frac{1}{M+1}
    \sum_{j=0}^{M}
    \cos(r\theta_{2j+1})
    e^{-2iJ_{\mathrm p}t\cos\theta_{2j+1}}.
    \label{eq:sm_exact_finite_polarization_propagator}
\end{equation}

The commutator norm is then obtained from Eq.~\eqref{eq:sm_restricted_commutator_norm} as
\begin{equation}
    \mathcal C_M(r,t)
    =
    |u_M(r,t)|
    \sqrt{1-|u_M(r,t)|^2}.
    \label{eq:sm_numerical_commutator_norm}
\end{equation}
We evaluate Eq.~\eqref{eq:sm_exact_finite_polarization_propagator} directly in double precision.
Since the spectral sum is complete within $\mathcal K_{M,1}$, the calculation requires neither time integration nor any further truncation of this invariant subspace.

\begin{figure}[t]
    \centering
    \includegraphics[width=0.95\linewidth]{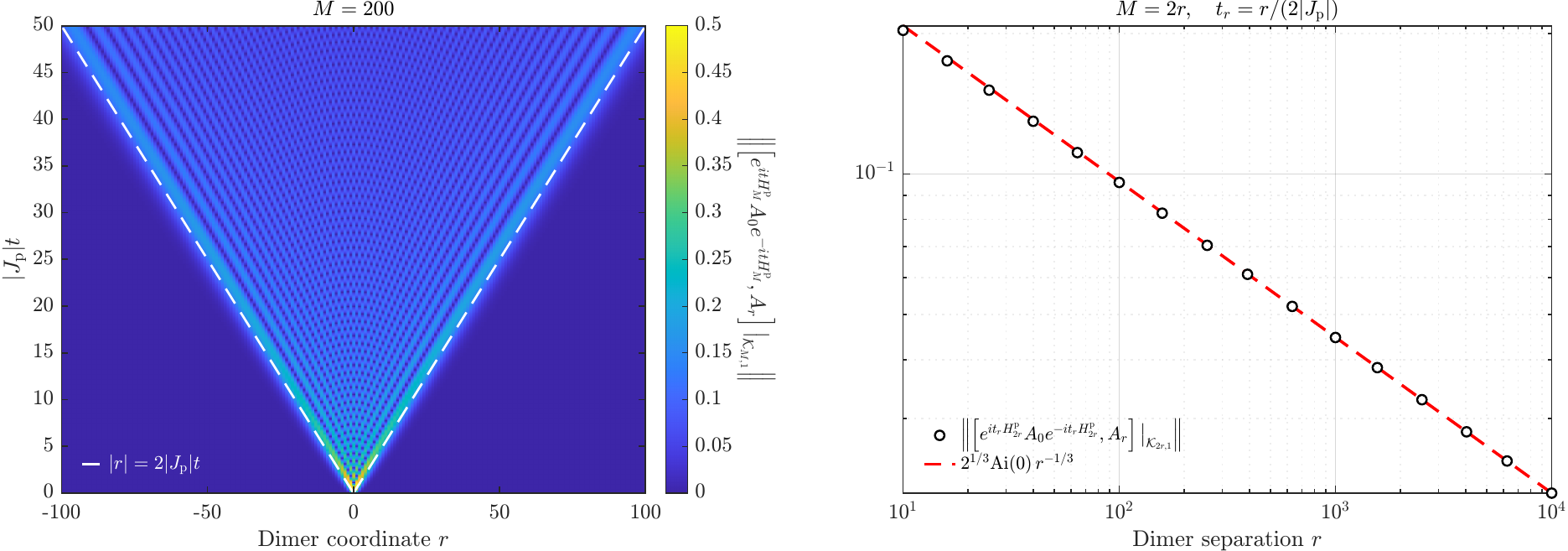}
    \caption{Ballistic commutator propagation in the model with pair hopping that conserves the total dipole.
    (Left) Spatiotemporal profile of the commutator norm $\mathcal C_M(r,t)$ for $M=200$.
    The white dashed lines indicate the ballistic fronts $|r|=2|J_{\mathrm p}|t$.
    (Right) Distance dependence of $\mathcal C_{2r}(r,t_r)$ at the ballistic time $t_r=r/(2|J_{\mathrm p}|)$, with the chain size chosen as $M=2r$ for each $r$.
    The open circles represent numerical results obtained from the exact propagator on a finite open chain.
    The red dashed line represents the analytical asymptotic behavior $2^{1/3}\operatorname{Ai}(0)r^{-1/3}$.
    Both panels show the commutator norm within the invariant sector $\mathcal K_{M,1}$, which provides a lower bound on the full many-body commutator norm.
    The results are independent of $F$.}
    \label{fig:sm_ballistic_commutator}
\end{figure}

\paragraph*{Ballistic commutator propagation.---}
The left panel of Fig.~\ref{fig:sm_ballistic_commutator} shows the spatiotemporal profile of $\mathcal{C}_M(r,t)$ for $M=200$, corresponding to a chain of $802$ physical lattice sites with $401$ fermions.
We consider dimer coordinates $-100\leq r\leq100$ and dimensionless times $0\leq|J_{\mathrm p}|t\leq50$.

The propagation fronts are well described by the linear relation
\begin{equation}
    |r|=2|J_{\mathrm p}|t,
    \label{eq:sm_ballistic_front}
\end{equation}
as indicated by the white dashed lines in the left panel of Fig.~\ref{fig:sm_ballistic_commutator}.
The propagation velocity agrees with the maximum magnitude of the group velocity obtained from Eq.~\eqref{eq:sm_polarization_group_velocity}.

Despite the strict confinement of each fermion to its own dimer, the commutator spreads ballistically through polarization exchange between neighboring dimers.
This behavior is independent of the Stark field strength, since the exchange process leaves the total dipole unchanged.

\paragraph*{Algebraic decay along the ballistic front.---}
To examine the algebraic decay derived in the proof of Theorem~4, we evaluate $\mathcal C_{2r}(r,t_r)$ for logarithmically spaced integer separations in the range $10\leq r\leq10^4$.
For each separation $r$, we choose $M=2r$ and $t_r=r/(2|J_{\mathrm p}|)$, following the prescription of Theorem~4.
Thus, the chain size increases with the separation, reaching $80002$ physical lattice sites at $r=10^4$.

As shown in the right panel of Fig.~\ref{fig:sm_ballistic_commutator}, the numerical results closely follow the asymptotic scaling derived in Eq.~\eqref{eq:sm_ballistic_commutator_asymptotics},
\begin{equation}
    \mathcal C_{2r}(r,t_r)
    \sim
    c_{\mathrm B}r^{-1/3},
    \quad
    c_{\mathrm B}
    =
    2^{1/3}\operatorname{Ai}(0)
    \simeq0.447307.
    \label{eq:sm_numerical_ballistic_scaling}
\end{equation}
In particular, at the largest separation $r=10^4$, we obtain
\begin{equation}
    r^{1/3}\mathcal C_{2r}(r,t_r)
    \simeq0.447211,
    \label{eq:sm_numerical_scaled_commutator}
\end{equation}
in close agreement with the analytical coefficient $c_{\mathrm B}$.
The red dashed line in the right panel of Fig.~\ref{fig:sm_ballistic_commutator} represents the leading asymptotic behavior rather than a lower bound valid at every finite $r$.

Together, the two panels of Fig.~\ref{fig:sm_ballistic_commutator} illustrate that information can propagate on a ballistic time scale even when particle motion is strictly confined.
The algebraic decay of the commutator norm along the ballistic front is consistent with the exclusion of a logarithmic LR bound uniform in chain length established in Theorem~4.

\subsection{Hopping within dimers (Remark 4.1)}
\label{sec:sm_hopping_within_dimers}

In Secs.~\ref{sec:sm_pair_hopping_setup} and \ref{sec:sm_no_go_proof}, we showed that pair hopping can transfer polarization between neighboring dimers without changing the total dipole.
We now consider the alternative model introduced in Remark~4.1 of the main text, in which particles hop only within individual dimers, while neighboring dimers are coupled through density--density interactions.

Although particle motion is strictly confined to each dimer, the interaction energy depends on the relative positions of particles in neighboring dimers.
We show below that the dynamics within the singly occupied dimer sector are exactly described by an Ising chain with transverse and longitudinal fields.
We also establish an LR bound with a linear light cone whose constants are independent of the chain length and the Stark field strength.

\subsubsection{Exact Ising mapping and an LR bound with a linear light cone}
\label{sec:sm_ising_mapping}

\paragraph*{Model and particle confinement.---}
We consider spinless fermions on the open chain $\Lambda_L^{\mathrm d}=\{1,\ldots,2L\}$,
where $L\geq1$ denotes the number of dimers in this subsection.
The Hamiltonian is given by
\begin{equation}
    H_L^{\mathrm d}
    =
    -J_{\mathrm d}
    \sum_{j=1}^{L}
    \left(
        c_{2j}^\dagger c_{2j-1}
        +
        \mathrm{H.c.}
    \right)
    +
    FD_L^{\mathrm d}
    +
    U_{\mathrm d}
    \sum_{x=1}^{2L-1}n_xn_{x+1},
    \label{eq:sm_dimer_hopping_hamiltonian}
\end{equation}
where $J_{\mathrm d}\in\mathbb R$ is the hopping amplitude within each dimer, $U_{\mathrm d}\in\mathbb R$ is the nearest-neighbor interaction strength, and
\begin{equation}
    D_L^{\mathrm d}
    =
    \sum_{x=1}^{2L}xn_x
    \label{eq:sm_dimer_hopping_total_dipole}
\end{equation}
is the total dipole.
As before, $F>0$ denotes the strength of the Stark field.

We partition the chain into $L$ dimers,
\begin{equation}
    C_j^{\mathrm d}
    =
    \{2j-1,2j\},
    \quad
    j=1,\ldots,L.
    \label{eq:sm_dimer_hopping_partition}
\end{equation}
The particle number within dimer $C_j^{\mathrm d}$ is described by the operator
\begin{equation}
    N_j^{\mathrm d}
    \coloneqq
    n_{2j-1}+n_{2j}.
    \label{eq:sm_dimer_hopping_local_particle_number}
\end{equation}

The hopping term in Eq.~\eqref{eq:sm_dimer_hopping_hamiltonian} transfers a particle between the two sites of the same dimer and therefore preserves its total occupation.
Both the Stark term and the density--density interaction are diagonal in the Fock basis and commute with every $N_j^{\mathrm d}$.
Consequently,
\begin{equation}
    [H_L^{\mathrm d},N_j^{\mathrm d}]=0,
    \quad
    j=1,\ldots,L.
    \label{eq:sm_dimer_hopping_number_conservation}
\end{equation}
Thus, the particle number within each dimer is strictly conserved throughout the time evolution, irrespective of the initial state.

We focus on the subspace in which every dimer contains exactly one fermion,
\begin{equation}
    \mathcal K_L^{\mathrm d}
    =
    \left\{
        \lvert\psi\rangle:
        N_j^{\mathrm d}\lvert\psi\rangle
        =
        \lvert\psi\rangle
        \text{ for all }j=1,\ldots,L
    \right\}.
    \label{eq:sm_dimer_hopping_invariant_subspace}
\end{equation}
By Eq.~\eqref{eq:sm_dimer_hopping_number_conservation}, this subspace is invariant under $H_L^{\mathrm d}$.
Since there are $L$ fermions on $2L$ lattice sites, the particle density is exactly $1/2$.

In contrast to the pair-hopping model considered in Sec.~\ref{sec:sm_pair_hopping_setup}, the Hamiltonian in Eq.~\eqref{eq:sm_dimer_hopping_hamiltonian} does not generally conserve the total dipole.
Indeed,
\begin{align}
    [D_L^{\mathrm d},c_{2j}^\dagger c_{2j-1}]
    =
    c_{2j}^\dagger c_{2j-1},
    \quad
    [D_L^{\mathrm d},c_{2j-1}^\dagger c_{2j}]
    =
    -c_{2j-1}^\dagger c_{2j}.
    \label{eq:sm_dimer_hopping_dipole_commutators}
\end{align}
These relations reflect the fact that moving a particle from the left site to the right site of a dimer increases the total dipole by one, whereas the reverse process decreases it by one.
For $J_{\mathrm d}\neq0$, we therefore have
\begin{equation}
    [H_L^{\mathrm d},D_L^{\mathrm d}]
    \neq0.
    \label{eq:sm_dimer_hopping_dipole_nonconservation}
\end{equation}

\begin{figure}[t]
    \centering
        \includegraphics[width=0.65\linewidth]{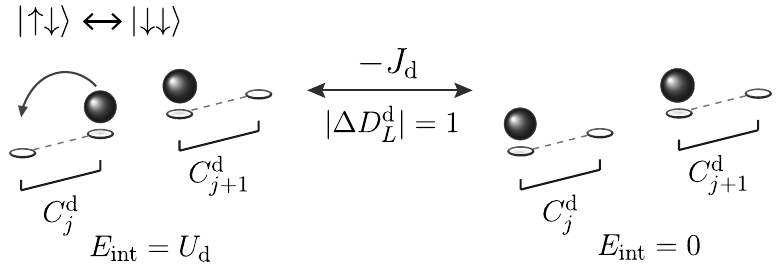}
    \caption{Hopping within dimers and density--density coupling between neighboring dimers. Each dimer $C_j^{\mathrm d}=\{2j-1,2j\}$ contains one fermion, with $\lvert\uparrow\rangle=\lvert01\rangle$ and $\lvert\downarrow\rangle=\lvert10\rangle$.
    Hopping is only allowed within each dimer.
    The two configurations are connected by a single hop within $C_j^{\mathrm d}$ with matrix element $-J_{\mathrm d}$, leaving the particle in $C_{j+1}^{\mathrm d}$ unchanged. In the left configuration, sites $2j$ and $2j+1$ are both occupied, giving an inter-dimer interaction energy $E_{\mathrm{int}}=U_{\mathrm d}$. In the right configuration, site $2j$ is empty, so $E_{\mathrm{int}}=0$.
    Unlike the pair-hopping process in Fig.~\ref{fig:sm_pair_hopping_polarization}, this hop changes the total dipole, with $|\Delta D_L^{\mathrm d}|=1$.}
    \label{fig:sm_hopping_within_dimers}
\end{figure}

The conservation of each $N_j^{\mathrm d}$ nevertheless ensures exact particle confinement within individual dimers.
Figure~\ref{fig:sm_hopping_within_dimers} illustrates how a single hop within one dimer can change the interaction energy between neighboring dimers without transferring particles between them.

\paragraph*{Exact mapping onto an Ising chain.---}
Within $\mathcal K_L^{\mathrm d}$, we use the same polarization convention as in Eq.~\eqref{eq:sm_dimer_polarization_states},
\begin{equation}
    \lvert\uparrow\rangle_j
    =
    \lvert01\rangle_{C_j^{\mathrm d}},
    \quad
    \lvert\downarrow\rangle_j
    =
    \lvert10\rangle_{C_j^{\mathrm d}}.
    \label{eq:sm_ising_polarization_basis}
\end{equation}
Thus, $\mathcal K_L^{\mathrm d}$ is identified with the Hilbert space of a spin-$1/2$ chain containing $L$ spins.

We introduce the Pauli operators
\begin{align}
    \sigma_j^z
    =
    \lvert\uparrow\rangle_j\langle\uparrow\rvert
    -
    \lvert\downarrow\rangle_j\langle\downarrow\rvert,
    \quad
    \sigma_j^x
    =
    \lvert\uparrow\rangle_j\langle\downarrow\rvert
    +
    \lvert\downarrow\rangle_j\langle\uparrow\rvert.
    \label{eq:sm_ising_pauli_operators}
\end{align}
Within $\mathcal K_L^{\mathrm d}$, the two occupation operators of dimer $j$ are represented by
\begin{equation}
    n_{2j-1}\big|_{\mathcal K_L^{\mathrm d}}
    =
    \frac{\mathbb I-\sigma_j^z}{2},
    \quad
    n_{2j}\big|_{\mathcal K_L^{\mathrm d}}
    =
    \frac{\mathbb I+\sigma_j^z}{2}.
    \label{eq:sm_ising_occupation_mapping}
\end{equation}
Similarly, the hopping operator within a dimer exchanges its two polarization states,
\begin{equation}
    \left(
        c_{2j}^\dagger c_{2j-1}
        +
        c_{2j-1}^\dagger c_{2j}
    \right)\big|_{\mathcal K_L^{\mathrm d}}
    =
    \sigma_j^x.
    \label{eq:sm_ising_hopping_mapping}
\end{equation}
Here, we use the same ordering convention for fermionic creation operators as in
Sec.~\ref{sec:sm_pair_hopping_setup}.
Since the hopping connects adjacent sites, the fermionic matrix element between
$\lvert10\rangle_{C_j^{\mathrm d}}$ and $\lvert01\rangle_{C_j^{\mathrm d}}$ is positive.

Equation~\eqref{eq:sm_ising_hopping_mapping} immediately gives the spin representation of the hopping term,
\begin{equation}
    -J_{\mathrm d}
    \sum_{j=1}^{L}
    \left(
        c_{2j}^\dagger c_{2j-1}
        +
        \mathrm{H.c.}
    \right)\big|_{\mathcal K_L^{\mathrm d}}
    =
    -J_{\mathrm d}\sum_{j=1}^{L}\sigma_j^x.
    \label{eq:sm_ising_transverse_field}
\end{equation}
Thus, hopping within dimers produces a transverse field in the effective spin chain.

We next consider the Stark term.
Using Eq.~\eqref{eq:sm_ising_occupation_mapping}, the dipole contribution from dimer $j$ becomes
\begin{align}
    \left[
        (2j-1)n_{2j-1}+2jn_{2j}
    \right]\big|_{\mathcal K_L^{\mathrm d}}
    =
    \frac{2j-1}{2}
    \left(\mathbb I-\sigma_j^z\right)
    +
    j\left(\mathbb I+\sigma_j^z\right)
    =
    \frac{4j-1}{2}\mathbb I
    +
    \frac{1}{2}\sigma_j^z.
    \label{eq:sm_ising_local_stark_mapping}
\end{align}
Summing over all dimers, we obtain
\begin{equation}
    FD_L^{\mathrm d}\big|_{\mathcal K_L^{\mathrm d}}
    =
    \frac{FL(2L+1)}{2}\mathbb I
    +
    \frac{F}{2}\sum_{j=1}^{L}\sigma_j^z.
    \label{eq:sm_ising_longitudinal_field}
\end{equation}
Hence, apart from a scalar energy shift, the position-dependent Stark potential becomes a uniform longitudinal field of strength $F/2$.

This uniformity follows from the linearity of the Stark potential: the potential difference between the two sites of a dimer is the same for every dimer.

Finally, we consider the density--density interaction.
We separate the interaction into contributions within and between dimers:
\begin{equation}
    \sum_{x=1}^{2L-1}n_xn_{x+1}
    =
    \sum_{j=1}^{L}n_{2j-1}n_{2j}
    +
    \sum_{j=1}^{L-1}n_{2j}n_{2j+1}.
    \label{eq:sm_ising_interaction_decomposition}
\end{equation}
Since each dimer contains exactly one fermion,
\begin{equation}
    n_{2j-1}n_{2j}\big|_{\mathcal K_L^{\mathrm d}}
    =
    0.
    \label{eq:sm_ising_intradimer_interaction}
\end{equation}
Only the interaction between neighboring dimers contributes within $\mathcal K_L^{\mathrm d}$.

Using Eq.~\eqref{eq:sm_ising_occupation_mapping}, we obtain
\begin{align}
    n_{2j}n_{2j+1}\big|_{\mathcal K_L^{\mathrm d}}
    =
    \frac{1}{4}
    \left(\mathbb I+\sigma_j^z\right)
    \left(\mathbb I-\sigma_{j+1}^z\right)
    =
    \frac{1}{4}
    \left(
        \mathbb I
        -
        \sigma_j^z\sigma_{j+1}^z
        +
        \sigma_j^z
        -
        \sigma_{j+1}^z
    \right).
    \label{eq:sm_ising_interdimer_interaction}
\end{align}
Summing over neighboring dimers gives
\begin{align}
    U_{\mathrm d}
    \sum_{j=1}^{L-1}
    n_{2j}n_{2j+1}
    \big|_{\mathcal K_L^{\mathrm d}}
    =
    \frac{U_{\mathrm d}(L-1)}{4}\mathbb I
    -
    \frac{U_{\mathrm d}}{4}
    \sum_{j=1}^{L-1}
    \sigma_j^z\sigma_{j+1}^z
    +
    \frac{U_{\mathrm d}}{4}
    \left(\sigma_1^z-\sigma_L^z\right),
    \label{eq:sm_ising_interaction_mapping}
\end{align}
where we have used the telescoping identity
\begin{equation}
    \sum_{j=1}^{L-1}
    \left(\sigma_j^z-\sigma_{j+1}^z\right)
    =
    \sigma_1^z-\sigma_L^z.
    \label{eq:sm_ising_boundary_field_identity}
\end{equation}

Combining
Eqs.~\eqref{eq:sm_ising_transverse_field},
\eqref{eq:sm_ising_longitudinal_field}, and
\eqref{eq:sm_ising_interaction_mapping},
we obtain the exact effective Hamiltonian
\begin{align}
    H_{L,\mathrm{eff}}^{\mathrm d}
    \coloneqq
    H_L^{\mathrm d}\big|_{\mathcal K_L^{\mathrm d}}
    =
    E_{0,L}\mathbb I
    -
    J_{\mathrm d}\sum_{j=1}^{L}\sigma_j^x
    +
    \frac{F}{2}\sum_{j=1}^{L}\sigma_j^z
    -
    \frac{U_{\mathrm d}}{4}
    \sum_{j=1}^{L-1}\sigma_j^z\sigma_{j+1}^z
    +
    \frac{U_{\mathrm d}}{4}
    \left(\sigma_1^z-\sigma_L^z\right),
    \label{eq:sm_exact_ising_hamiltonian}
\end{align}
where
\begin{equation}
    E_{0,L}
    =
    \frac{FL(2L+1)}{2}
    +
    \frac{U_{\mathrm d}(L-1)}{4}.
    \label{eq:sm_ising_scalar_energy}
\end{equation}

Equation~\eqref{eq:sm_exact_ising_hamiltonian} describes an Ising chain with a transverse field $-J_{\mathrm d}$, a uniform longitudinal field $F/2$, and additional longitudinal fields at the two boundaries.
The scalar term $E_{0,L}\mathbb I$ contributes only a global phase and does not affect the
Heisenberg evolution.

\paragraph*{Physical origin of the coupling between dimers.---}
The Ising interaction in Eq.~\eqref{eq:sm_exact_ising_hamiltonian} originates from the density--density interaction between adjacent sites belonging to different dimers.

In particular, Eq.~\eqref{eq:sm_ising_interdimer_interaction} shows that the interaction energy between dimers $j$ and $j+1$ is $U_{\mathrm d}$ when their polarization states are
$\lvert\uparrow\downarrow\rangle$, and zero for the other three polarization configurations. The two configurations in Fig.~\ref{fig:sm_hopping_within_dimers} correspond to $\lvert\uparrow\downarrow\rangle$ and $\lvert\downarrow\downarrow\rangle$, respectively.
A single hop within dimer $C_j^{\mathrm d}$ connects these configurations and changes the interaction energy between the two dimers from $U_{\mathrm d}$ to zero.

Consequently, changing the polarization of one dimer modifies the energy cost of a polarization flip in its neighboring dimers.
To see this explicitly, consider a bulk dimer $j$ with $2\leq j\leq L-1$.
For fixed neighboring polarizations $\sigma_{j-1}^z=s_{j-1}$ and $\sigma_{j+1}^z=s_{j+1}$,
where $s_{j-1},s_{j+1}\in\{-1,1\}$, the change in the diagonal energy associated with flipping dimer $j$ from down to up is
\begin{equation}
    \Delta E_j
    =
    F
    -
    \frac{U_{\mathrm d}}{2}
    \left(s_{j-1}+s_{j+1}\right).
    \label{eq:sm_ising_polarization_flip_energy}
\end{equation}
The energy difference between the two polarization states of a dimer therefore depends on the polarizations of its neighbors.

While the transverse field induces local polarization flips, the Ising interaction couples
the dynamics of neighboring dimers.
This coupling does not require any particle transfer between dimers.

\paragraph*{An LR bound with a linear light cone.---}
After removing the scalar term $E_{0,L}\mathbb I$, the effective Hamiltonian in Eq.~\eqref{eq:sm_exact_ising_hamiltonian} is, for any fixed $F$, a finite-range spin Hamiltonian with uniformly bounded local terms.
Its dynamics therefore obey a standard LR bound with a linear light cone.

We now show that a linear LR bound also holds for the fermionic Hamiltonian $H_L^{\mathrm d}$ in Eq.~\eqref{eq:sm_dimer_hopping_hamiltonian}, with constants independent of both $L$ and $F$.
The position-dependent Stark term can be removed by passing to an interaction picture.

To this end, we write
\begin{equation}
    H_L^{\mathrm d}
    =
    FD_L^{\mathrm d}+K_L^{\mathrm d},
    \quad
    K_L^{\mathrm d}
    \coloneqq
    H_L^{\mathrm d}-FD_L^{\mathrm d}.
    \label{eq:sm_ising_hamiltonian_decomposition}
\end{equation}
We define the interaction-picture evolution operator by
\begin{equation}
    U_{\mathrm I}(t)
    =
    e^{itFD_L^{\mathrm d}}
    e^{-itH_L^{\mathrm d}}.
    \label{eq:sm_ising_interaction_picture_evolution}
\end{equation}
Differentiating with respect to time gives
\begin{equation}
    i\frac{d}{dt}U_{\mathrm I}(t)
    =
    \widetilde K_L^{\mathrm d}(t)
    U_{\mathrm I}(t),
    \quad
    U_{\mathrm I}(0)=\mathbb I,
    \label{eq:sm_ising_interaction_picture_equation}
\end{equation}
where
\begin{equation}
    \widetilde K_L^{\mathrm d}(t)
    =
    e^{itFD_L^{\mathrm d}}
    K_L^{\mathrm d}
    e^{-itFD_L^{\mathrm d}}.
    \label{eq:sm_ising_interaction_picture_generator}
\end{equation}

Using Eq.~\eqref{eq:sm_dimer_hopping_dipole_commutators}, we obtain
\begin{align}
    \widetilde K_L^{\mathrm d}(t)
    =
    -J_{\mathrm d}
    \sum_{j=1}^{L}
    \left(
        e^{iFt}c_{2j}^\dagger c_{2j-1}
        +
        e^{-iFt}c_{2j-1}^\dagger c_{2j}
    \right)
    +
    U_{\mathrm d}
    \sum_{x=1}^{2L-1}n_xn_{x+1}.
    \label{eq:sm_ising_transformed_hamiltonian}
\end{align}
The interaction-picture transformation introduces time-dependent phases into the hopping terms but does not change their supports or operator norms.
The density--density interaction remains unchanged.

We express the transformed Hamiltonian as
\begin{equation}
    \widetilde K_L^{\mathrm d}(t)
    =
    \sum_{Z\subseteq\Lambda_L^{\mathrm d}}
    \Phi_t(Z),
    \label{eq:sm_ising_local_interaction_terms}
\end{equation}
where the nonzero terms $\Phi_t(Z)$ are supported on nearest-neighbor bonds and are parity even.

For any $\mu>0$, define the exponentially weighted interaction norm
\begin{equation}
    g_\mu
    \coloneqq
    \sup_{L\geq1}\sup_{F>0}
    \sup_{x\in\Lambda_L^{\mathrm d}}
    \sum_{Z\ni x}
    |Z|e^{\mu\operatorname{diam}(Z)}
    \sup_{s\in\mathbb R}\|\Phi_s(Z)\|.
    \label{eq:sm_ising_weighted_interaction_norm}
\end{equation}
Each site belongs to one bond carrying a hopping term and at most two bonds carrying density--density interactions.
Furthermore,
\begin{equation}
    \left\|
        e^{iFs}c_{2j}^\dagger c_{2j-1}
        +
        e^{-iFs}c_{2j-1}^\dagger c_{2j}
    \right\|
    =
    1,
    \quad
    \|n_xn_{x+1}\|=1.
    \label{eq:sm_ising_local_term_norms}
\end{equation}
Since every interaction bond contains two sites and has diameter one, it follows that
\begin{equation}
    g_\mu
    \leq
    2e^\mu
    \left(
        |J_{\mathrm d}|+2|U_{\mathrm d}|
    \right).
    \label{eq:sm_ising_uniform_interaction_norm}
\end{equation}
In particular, $g_\mu$ is bounded independently of $L$ and $F$.

For completeness, we briefly recall the LR argument for the time-dependent Hamiltonian
in Eq.~\eqref{eq:sm_ising_transformed_hamiltonian}. Let
\begin{equation}
    \gamma_t(A)
    \coloneqq
    U_{\mathrm I}(t)^\dagger A U_{\mathrm I}(t)
    \label{eq:sm_ising_interaction_picture_automorphism}
\end{equation}
denote the corresponding Heisenberg evolution.
For a fixed parity-even observable $B_Y$ supported on $Y$, define
\begin{equation}
    f_{B_Y}(X,t)
    \coloneqq
    \sup_{\substack{
        A_X\in\mathcal A_X^{\mathrm{even}}\\
        \|A_X\|=1
    }}
    \|[\gamma_t(A_X),B_Y]\|,
    \label{eq:sm_ising_lr_commutator_function}
\end{equation}
where $\mathcal A_X^{\mathrm{even}}$ denotes the algebra of parity-even fermionic observables supported on $X$.

Since parity-even observables with disjoint
supports commute,
\begin{equation}
    f_{B_Y}(X,0)
    \leq
    2\|B_Y\|
    \mathbf 1_{X\cap Y\neq\varnothing}.
    \label{eq:sm_ising_lr_initial_condition}
\end{equation}
Differentiating the commutator, applying the Jacobi identity, and separating the terms that generate a unitary conjugation of the commutator give, for $t\geq0$,
\begin{align}
    f_{B_Y}(X,t)
    \leq
    f_{B_Y}(X,0)
    +
    2
    \sum_{Z:\,Z\cap X\neq\varnothing}
    \int_0^t ds\,
    \|\Phi_s(Z)\|f_{B_Y}(Z,s).
    \label{eq:sm_ising_lr_recursive_inequality}
\end{align}
Only interaction terms whose supports intersect $X$ enter this inequality, because all other terms commute with $A_X$.

Iterating Eq.~\eqref{eq:sm_ising_lr_recursive_inequality} produces sequences of overlapping interaction supports connecting $X$ to $Y$.
For any such sequence $Z_1,\ldots,Z_n$,
\begin{equation}
    d(X,Y)
    \leq
    \sum_{j=1}^{n}\operatorname{diam}(Z_j),
    \label{eq:sm_ising_lr_path_distance}
\end{equation}
where $d(X,Y)=\min_{x\in X,\,y\in Y}|x-y|$ is the physical distance between the two supports.

The definition of $g_\mu$ in Eq.~\eqref{eq:sm_ising_weighted_interaction_norm} then bounds the sum of the exponentially weighted products of interaction norms at order $n$ by
$|X|g_\mu^n$.
Indeed, at each step, the factor $|Z|$ in the definition of $g_\mu$ accounts for the possible sites through which the next interaction support can overlap with $Z$.
The ordered time integrals contribute a factor $t^n/n!$.
Using the trivial bound $f_{B_Y}(Z,s)\leq2\|B_Y\|$, the remainder after $n$ iterations is bounded by $2\|B_Y\||X|(2g_\mu t)^n/n!$, which vanishes as $n\to\infty$ for any fixed $t$.

For disjoint nonempty supports $X$ and $Y$, these estimates yield
\begin{align}
    f_{B_Y}(X,t)
    &\leq
    2\|B_Y\||X|e^{-\mu d(X,Y)}
    \sum_{n=1}^{\infty}
    \frac{(2g_\mu t)^n}{n!}
    =
    2\|B_Y\||X|e^{-\mu d(X,Y)}
    \left(e^{2g_\mu t}-1\right)
    \nonumber\\
    &\leq
    2\|B_Y\||X|
    e^{-\mu d(X,Y)+2g_\mu t}.
    \label{eq:sm_ising_interaction_picture_lr_bound}
\end{align}
The same estimate holds for negative times after replacing $t$ by $|t|$.
For overlapping supports, the last inequality also follows directly from the trivial commutator bound.

We now return to the original Heisenberg evolution.
Define the on-site evolution generated by the Stark term as
\begin{equation}
    \alpha_t(A_X)
    =
    e^{itFD_L^{\mathrm d}}
    A_X
    e^{-itFD_L^{\mathrm d}}.
    \label{eq:sm_ising_onsite_evolution}
\end{equation}
Since $D_L^{\mathrm d}$ is a sum of commuting on-site occupation operators, $\alpha_t$ preserves the support, parity, and norm of $A_X$.
In particular,
\begin{equation}
    \|\alpha_t(A_X)\|=\|A_X\|,
    \quad
    \alpha_t(A_X)\in\mathcal A_X^{\mathrm{even}}.
    \label{eq:sm_ising_onsite_support_preservation}
\end{equation}
Using Eq.~\eqref{eq:sm_ising_interaction_picture_evolution}, we obtain
\begin{equation}
    e^{itH_L^{\mathrm d}}
    A_X
    e^{-itH_L^{\mathrm d}}
    =
    U_{\mathrm I}(t)^\dagger
    \alpha_t(A_X)
    U_{\mathrm I}(t)
    =
    \gamma_t(\alpha_t(A_X)).
    \label{eq:sm_ising_original_heisenberg_evolution}
\end{equation}

Applying Eq.~\eqref{eq:sm_ising_interaction_picture_lr_bound} to $\alpha_t(A_X)$ at each fixed time $t$, we obtain
\begin{align}
    \left\|
        \left[
            e^{itH_L^{\mathrm d}}
            A_X
            e^{-itH_L^{\mathrm d}},
            B_Y
        \right]
    \right\|
    \leq
    2\|A_X\|\|B_Y\||X||Y|
    \exp\left[
        -\mu\left(d(X,Y)-v_\mu|t|\right)
    \right],
    \label{eq:sm_ising_linear_lr_bound}
\end{align}
where one may choose
\begin{equation}
    v_\mu
    =
    \frac{4e^\mu}{\mu}
    \left(
        |J_{\mathrm d}|+2|U_{\mathrm d}|
    \right).
    \label{eq:sm_ising_lr_velocity}
\end{equation}
Here, we have used $|Y|\geq1$ and the bound on $g_\mu$ in Eq.~\eqref{eq:sm_ising_uniform_interaction_norm}.

Both the prefactor and $v_\mu$ are independent of the chain length $L$ and the Stark field
strength $F$.
Equation~\eqref{eq:sm_ising_linear_lr_bound} therefore establishes an LR bound with a linear light cone that holds uniformly in $L$ and $F$.

\paragraph*{Restriction to the singly occupied dimer sector.---}
Let $P_L^{\mathrm d}$ denote the orthogonal projector onto $\mathcal K_L^{\mathrm d}$.
The conservation law in Eq.~\eqref{eq:sm_dimer_hopping_number_conservation} implies that
\begin{equation}
    [H_L^{\mathrm d},P_L^{\mathrm d}]=0.
    \label{eq:sm_ising_projector_conservation}
\end{equation}

Consider parity-even local observables $A_X$ and $B_Y$ that preserve $\mathcal K_L^{\mathrm d}$.
Their restrictions to this subspace are denoted by
\begin{equation}
    A_{X,\mathrm{eff}}
    =
    A_X\big|_{\mathcal K_L^{\mathrm d}},
    \quad
    B_{Y,\mathrm{eff}}
    =
    B_Y\big|_{\mathcal K_L^{\mathrm d}}.
    \label{eq:sm_ising_restricted_observables}
\end{equation}
Since the Hamiltonian and both observables preserve $\mathcal K_L^{\mathrm d}$, we have
\begin{align}
    \left[
        e^{itH_L^{\mathrm d}}
        A_X
        e^{-itH_L^{\mathrm d}},
        B_Y
    \right]\big|_{\mathcal K_L^{\mathrm d}}
    =
    \left[
        e^{itH_{L,\mathrm{eff}}^{\mathrm d}}
        A_{X,\mathrm{eff}}
        e^{-itH_{L,\mathrm{eff}}^{\mathrm d}},
        B_{Y,\mathrm{eff}}
    \right].
    \label{eq:sm_ising_restricted_commutator}
\end{align}
Restriction to an invariant subspace cannot increase the operator norm. Consequently,
\begin{align}
    \left\|
        \left[
            e^{itH_{L,\mathrm{eff}}^{\mathrm d}}
            A_{X,\mathrm{eff}}
            e^{-itH_{L,\mathrm{eff}}^{\mathrm d}},
            B_{Y,\mathrm{eff}}
        \right]
    \right\|
    \leq
    2\|A_X\|\|B_Y\||X||Y|
    e^{-\mu(d(X,Y)-v_\mu|t|)}.
    \label{eq:sm_ising_restricted_lr_bound}
\end{align}
Thus, the same linear LR bound applies to the effective Ising dynamics for these observables.

Any local spin observable has a parity-even fermionic representative supported on the
corresponding dimers.
Such a representative can be constructed by acting as the spin observable on the subspace
with one fermion in each of those dimers and as zero on its orthogonal complement.
This construction preserves the operator norm and the subspace $\mathcal K_L^{\mathrm d}$.
The resulting bound therefore also applies to arbitrary local observables in the effective
Ising chain.
For two disjoint sets of dimers, the distance between the corresponding unions of physical lattice sites is twice the distance in dimer spacings minus one.

\paragraph*{Comparison with the pair-hopping model.---}
In the singly occupied dimer sector, the pair-hopping model produces an XX interaction that exchanges neighboring polarizations while conserving the total dipole.
Theorem~4 establishes an algebraic lower bound on the commutator norm at times proportional to the distance between observables, ruling out a logarithmic LR bound uniform in chain length.

For hopping within dimers, the total dipole is generally not conserved, and the Ising coupling makes the energy cost of a polarization flip depend on neighboring polarizations.
Equation~\eqref{eq:sm_ising_linear_lr_bound} provides a linear LR upper bound, which does not establish ballistic propagation or exclude sharper logarithmic or zero-velocity bounds.